\documentclass[longauth]{aa}
\usepackage{natbib}
\usepackage{cu8_macros}
\usepackage{cu8_validation}
\usepackage{wasysym}
\usepackage[breaklinks=true]{hyperref} 
\usepackage{graphicx}
\usepackage{txfonts}
\hypersetup{colorlinks=true,linkcolor=blue,citecolor=blue,urlcolor=blue}

\usepackage[normalem]{ulem}

\usepackage{cleveref}
\crefformat{footnote}{#2\footnotemark[#1]#3}

\providecommand{\addlink}[1]{{\color{red} [INSERT LINK URL]}}

\providecommand{\mdot}{\ensuremath{\dot{{\cal M}}}}

\begin{document}

\title{\gaia\ Data Release 4: Scientific validation of the astrophysical parameters\thanks{This paper contains tables that are made available only through the \gaia\ archive.
}}

\titlerunning{Apsis II}
\authorrunning{Heiter et al.}

\author{
U. Heiter\inst{1}
\and
A. Lobel\inst{2}
\and
R. Carballo\inst{3}
\and
C. Soubiran\inst{4}
\and
G. Kordopatis\inst{5}
\and
N. Brouillet\inst{4}
\and
M. Fouesneau\inst{6}
\and
A.J. Korn\inst{1}
\and
C.P. Marcellino\inst{7}
\and
D.J. Marshall\inst{8}
\and
A. Vallenari\inst{9}
\and
J. Zorec\inst{10}
\and
R. Andrae\inst{6,11}
\and
I. Bellas-Velidis\inst{12}
\and
O.L. Creevey\inst{5}
\and
L. Delchambre\inst{13}
\and
R. Drimmel\inst{14}
\and
Y. Fr\'{e}mat\inst{2}
\and
D. Garabato\inst{15,16}
\and
D. Hatzidimitriou\inst{17}
\and
S. Jamal\inst{6}
\and
A.C. Lanzafame\inst{7,18}
\and
A. Lorca\inst{19}
\and
C. Navarrete\inst{5,20}
\and
I. Oreshina-Slezak\inst{5}
\and
P.A. Palicio\inst{5,21,22}
\and
L. Pallas-Quintela\inst{15,16}
\and
A. Recio-Blanco\inst{5}
\and
L.M. Sarro\inst{23}
\and
H. Zhao\inst{24}
\and
A. Abreu Aramburu\inst{25}
\and
M.A. \'{A}lvarez\inst{15,16}
\and
S. Baig\inst{26}
\and
C.A.L. Bailer-Jones\inst{6}
\and
J. Bakker\inst{27}
\and
A.  Barbier\inst{28}
\and
N. Baudeau\inst{29}
\and
J. Bland-Hawthorn\inst{30}
\and
L. Casamiquela\inst{31}
\and
A. Chiavassa\inst{5}
\and
W.J. Cooper\inst{26,14}
\and
N. Cristi-Cambiaso\inst{5,32}
\and
C. Dafonte\inst{15,16}
\and
P. de Laverny\inst{5}
\and
E. Denis\inst{5}
\and
F. Di Giacomo\inst{9}
\and
M. Dirk\inst{33,14}
\and
A. Gomez\inst{15}
\and
Y. Lebreton\inst{31,34}
\and
E. Licata\inst{14}
\and
M. Manteiga\inst{15,16}
\and
Sz. M\'{e}sz\'{a}ros\inst{35,36}
\and
N. Nardetto\inst{5}
\and
C. Ordenovic\inst{5}
\and
F. Pailler\inst{28}
\and
X. P\'{e}rez-Couto\inst{15,16}
\and
E. Poggio\inst{14}
\and
C. Robin\inst{37}
\and
M. Schultheis\inst{5}
\and
A. Silvelo\inst{16}
\and
R.L. Smart\inst{14,26}
\and
R. Sordo\inst{9}
\and
E. Spitoni\inst{38}
\and
T. Tepper-García\inst{30}
\and
F. Th\'{e}venin\inst{5}
\and
G. Torralba Elipe\inst{15,39,16}
\and
E. Trentin\inst{40}
\and
A. Ulla\inst{41,42}
\and
E. Utrilla\inst{43}
}
\institute{
Observational Astrophysics, Division of Astronomy and Space Physics, Department of Physics and Astronomy, Uppsala University, Box 524, 751 20 Uppsala, Sweden
\and
Royal Observatory of Belgium, Ringlaan 3, 1180 Brussels, Belgium
\and
Dpto. de Matem\'{a}tica Aplicada y Ciencias de la Computaci\'{o}n, Univ. de Cantabria, ETS Ingenieros de Caminos, Canales y Puertos, Avda. de los Castros s/n, 39005 Santander, Spain
\and
Laboratoire d'astrophysique de Bordeaux, Univ. Bordeaux, CNRS, B18N, all{\'e}e Geoffroy Saint-Hilaire, 33615 Pessac, France
\and
Universit\'{e} C\^{o}te d'Azur, Observatoire de la C\^{o}te d'Azur, CNRS, Laboratoire Lagrange, Bd de l'Observatoire, CS 34229, 06304 Nice Cedex 4, France
\and
Max Planck Institute for Astronomy, K\"{o}nigstuhl 17, 69117 Heidelberg, Germany
\and
INAF - Osservatorio Astrofisico di Catania, via S. Sofia 78, 95123 Catania, Italy
\and
Institut de Recherche en Astrophysique et Plan\'{e}tologie (IRAP), CNRS, CNES, Universit\'{e} de Toulouse, France
\and
INAF - Osservatorio astronomico di Padova, Vicolo Osservatorio 5, 35122 Padova, Italy
\and
Sorbonne Universit\'{e}, CNRS, UMR7095, Institut d'Astrophysique de Paris, 98bis bd. Arago, 75014 Paris, France
\and
Deutsches Zentrum f\"{u}r Astrophysik, Postplatz 1, 02826 G\"{o}rlitz, Germany
\and
National Observatory of Athens, I. Metaxa and Vas. Pavlou, Palaia Penteli, 15236 Athens, Greece
\and
Institut d'Astrophysique et de G\'{e}ophysique, Universit\'{e} de Li\`{e}ge, 19c, All\'{e}e du 6 Ao\^{u}t, B-4000 Li\`{e}ge, Belgium
\and
INAF - Osservatorio Astrofisico di Torino, via Osservatorio 20, 10025 Pino Torinese (TO), Italy
\and
Universidade da Coru\~{n}a (UDC), Department of Computer Science and Information Technologies, Campus de Elvi\~{n}a s/n, 15071, A Coru\~{n}a, Galicia, Spain
\and
CIGUS CITIC, Centre for Information and Communications Technologies Research, Universidade da Coru\~{n}a, Campus de Elvi\~{n}a s/n, 15071 A Coru\~{n}a, Galicia, Spain
\and
Department of Physics, Section of Astrophysics, Astronomy and Mechanics, National and Kapodistrian University of Athens, University Campus Zografos, GR 15784, Athens, Greece
\and
Dipartimento di Fisica e Astronomia "Ettore Majorana", Universit\`{a} di Catania, Via S. Sofia 64, 95123 Catania, Italy 
\and
Aurora Technology for European Space Agency (ESA), European Space Astronomy Centre (ESAC), Camino bajo del Castillo, s/n, 28692 Villanueva de la Ca\~{n}ada, 28692 Madrid, Spain
\and
Departamento de F\'{i}sica, Universidad T\'{e}cnica Federico Santa Mar\'{i}a, Vicu\~{n}a Mackenna 3939, San Joaqu\'{i}n, Santiago de Chile, Chile
\and
IAC - Instituto de Astrofisica de Canarias, Via L\'{a}ctea s/n, 38200 La Laguna S.C., Tenerife, Spain
\and
Department of Astrophysics, University of La Laguna, Via L\'{a}ctea s/n, 38200 La Laguna S.C., Tenerife, Spain
\and
Dpto. de Inteligencia Artificial, UNED, c/ Juan del Rosal 16, 28040 Madrid, Spain
\and
Institute of Astronomy and Physics, Inner Mongolia University, Hohhot 010021, People's Republic of China
\and
Universidad Complutense de Madrid, Av. Complutense, s/n, Moncloa - Aravaca, 28040 Madrid, Spain
\and
Centre for Astrophysics Research, University of Hertfordshire, College Lane, AL10 9AB, Hatfield, United Kingdom
\and
European Space Agency (ESA), European Space Astronomy Centre (ESAC), Camino bajo del Castillo, s/n, 28692 Villanueva de la Ca\~{n}ada, 28692 Madrid, Spain
\and
CNES Centre Spatial de Toulouse, 18 avenue Edouard Belin, 31401 Toulouse Cedex 9, France
\and
Telespazio for CNES Centre Spatial de Toulouse, 18 avenue Edouard Belin, 31401 Toulouse Cedex 9, France
\and
Sydney Institute for Astronomy, School of Physics, University of Sydney, NSW 2006, Australia
\and
LIRA, Observatoire de Paris, Universit\'{e} PSL, Sorbonne Universit\'{e}, Universit\'{e} Paris Cit\'{e}, CY Cergy Paris Universit\'{e}, CNRS, 5 Place Jules Janssen, 92190 Meudon, France
\and
Centre d’Etudes et de Recherche de Grasse (CERGA), ACRI-ST, Avenue Nicolas Copernic, Grasse, 06130, Provence-Alpes-C\^{o}te-d’Azur, France
\and
University of Hertfordshire
\and
Universit\'{e} Rennes, CNRS, IPR (Institut de Physique de Rennes) - UMR 6251, 35000 Rennes, France
\and
Konkoly Observatory, HUN-REN Research Centre for Astronomy and Earth Sciences, MTA Centre of Excellence, H-1121, Konkoly Thege Mikl\'os \'ut 15-17, Budapest, Hungary
\and
ELTE E\"{o}tv\"{o}s Lor\'and University, Gothard Astrophysical Observatory, 9700, Szombathely, Szent Imre H. st. 112, Hungary
\and
Thales Services for CNES Centre Spatial de Toulouse, 18 avenue Edouard Belin, 31401 Toulouse Cedex 9, France
\and
INAF - Osservatorio Astronomico di Trieste, via G.B. Tiepolo 11, 34143, Trieste, Italy
\and
Escuela Superior de Ingenier\'{i}a y Tecnolog\'{i}a - Universidad Internacional de la Rioja, Spain
\and
INAF - Osservatorio Astronomico di Capodimonte, Via Moiariello 16, 80131, Napoli, Italy
\and
Applied Physics Department, Universidade de Vigo, 36310 Vigo, Spain
\and
Centro de Investigaci\~{o}n Mari\~{n}a, Universidade de Vigo, CIM/GEOMA, 36310 Vigo, Galicia, Spain
\and
Aurora Technology for European Space Agency (ESA), European Space Astronomy Centre (ESAC), Camino bajo del Castillo, s/n, 28692 Villanueva de la Ca\~{n}ada, 28692 Madrid, Spain 
}

\date{Received ; accepted }

\abstract
{In \gaia\ Data Release 4 (GDR4), astrophysical parameters are derived by the Apsis processing system, which delivers classifications for almost two billion sources, and redshifts, stellar atmospheric and evolutionary parameters, and interstellar extinction estimates for hundreds of millions of sources. The increasing complexity and volume of these products require comprehensive validation.}
{We present the scientific validation of the Apsis results published in GDR4, focussing on new and improved products, assessing their quality and consistency, identifying limitations and systematic effects, and providing guidance for the scientific use.}
{Validation was carried out both for individual Apsis modules and through cross-validation of astrophysical parameters derived by different modules for common sources. Results were compared with external catalogues, benchmark samples, and between independent Apsis products. Special attention was given to object classes targeted by specialised modules, including extragalactic sources, hot stars, cool stars, ultracool dwarfs, and emission-line objects.}
{Extragalactic classifications and redshifts show improved purity and accuracy, and expanded coverage relative to previous releases. New products, including spectroscopic extinction measurements, hot-star metallicities, accretion diagnostics, and ultracool-dwarf youth indicators, provide scientifically meaningful results. Stellar atmospheric parameters from different modules are consistent in the general case, with typical offsets of about 100~K in effective temperature, less than 0.1~dex in surface gravity, and about 0.1~dex in metallicity. Extinction estimates agree closely between specialised and general-purpose modules except for accreting young stars, where specialised modelling is required. Stellar masses, radii, and ages are broadly consistent with external constraints and cluster properties. Well-defined limitations in specific regions of parameter space are identified.}
{GDR4 provides significantly improved astrophysical parameters with good accuracy, precision, and internal consistency. Remaining systematic effects are generally well characterised and can be mitigated by applying the recommended quality indicators and using calibrated products. The scientific validation thus confirms that the Apsis catalogue is a valuable resource for stellar, Galactic, and extragalactic studies.}

\maketitle
\nolinenumbers

\section{Introduction}
\label{sec:introduction}

%
%

%
%
Since its first data release in 2016 the European Space Agency (ESA)'s \gaia mission has provided the most precise three-dimensional map of the Milky Way ever created.
By repeatedly scanning the entire sky between 2014 and 2025, \gaia observed around two billion sources, including stars, galaxies, and quasars, measuring their positions, distances, motions, and brightnesses with an unprecedented volume and precision.
A key feature of the mission is the integrated determination of astrophysical parameters (APs) enabled by the dispersed optical light spectra from on-board spectrophotometry, integrated photometry in three bands, and medium-resolution spectroscopy\footnote{blue and red photometer (\bporrp), radial velocity spectrometer (RVS)} complementing the astrometric instrument.
Thus, the \gaia catalogue provides homogeneous estimates of properties such as effective temperature, luminosity, surface gravity, chemical composition, age, interstellar extinction, and redshifts for hundreds of millions of stellar and extragalactic sources.
These observations have transformed our understanding of the structure, formation, and evolution of the Milky Way and beyond by combining detailed astrometric information with the physical and chemical characterisation of celestial sources.

%
%
The APs published in all of the \gaia data releases are produced by \apsis (Astrophysical ParameterS Inference System, \citealt{Apsis2013,DR2-DPACP-43,DR3-DPACP-157,DR3-DPACP-158,DR3-DPACP-160}), a processing system developed by Coordination Unit~8 (CU8) in the \gaia\ Data Processing and Analysis Consortium (DPAC).
In \gaia DR4 (\gdr{4}) \apsis consists of 14 different modules publishing class probabilities, labels, and redshifts for emission line stars and extragalactic objects, and spectral types, atmospheric, and evolution parameters for stars, as well as a characterisation of Galactic interstellar extinction. Stellar atmospheric parameters include effective temperature \teff, surface gravity \logg\footnote{The units of surface gravity used in the \gaia archive and in this article are $\mathrm{cm\,s^{-2}}$. However, throughout the text we use the unit dex when specifying values of $\logg$.}, global metallicity \mh, and abundances of chemical elements, while examples for evolution parameters are luminosity \lum, mass \mass, radius \radius, and age \age.
An overview of the \gdr{4} \apsis modules and auxiliary data sets they use, the structure and contents of the AP tables, as well as guidelines for their usage, limitations, complementary tools, and applications is given in the accompanying article \citet{DR4-DPACP-237}. 
We refer to \citet{DR4-DPACP-192} 
for an in-depth description focussing specifically on the synthetic stellar libraries which have been used by the \apsis modules producing stellar APs.

The number of sources processed by the \apsis modules has been steadily increasing between the successive \gaia data releases, presently reaching classifications for up to 1.8 billion sources, redshifts for about 6 million galaxies and 6 million quasars\footnote{Quasistellar objects are interchangeably referred to as quasars or QSOs in this article.}, and stellar APs for up to 1 billion sources \citep[see Table~2 in][]{DR4-DPACP-237}.  
The \href{https://www.cosmos.esa.int/web/gaia-users/archive/}{\gdr{4} on-line documentation} \citep{2026gdr4.reptE....V} provides complementary material on individual modules and detailed descriptions of the AP table fields in Chapter~16 \citep{2026gdr4.reptE..16U} and Chapter~25 \citep{2026gdr4.reptE..25H}, respectively.
Specifically, an exhaustive list of the published parameters can be found in \linktosect{sec_cu8par_intro/ssec_cu8par_intro_what.html}{Sect.~16.1.1} in the on-line documentation.

%
%
The APs published by \apsis in \gdr{4} were subjected to extensive scientific validation within CU8. Validation was performed both at the individual module level and across modules through cross-validation, which involves APs derived by different modules for similar sets of sources.
The top part of Table~\ref{tab:modules} lists the \apsis modules which have been active in the production of \gdr{4}. The on-line documentation provides detailed discussions of the quality assessment relevant to each of the AP tables published in the \gaia archive, from the perspective of each of the individual modules. In the present article we provide a representative selection and complementary examples for module validation tests.
In addition, several suites of cross-validation tests were conducted, which are listed in the bottom part of Table~\ref{tab:modules} with short designations and an indication of the modules which contributed APs examined within each of these test suites. These are described in-depth in the present article.
We note that results of an alternative approach to AP validation can be found in Sect.~14 of \citet{DR4-DPACP-215}, 
who studied the properties of accuracy and precision of the \gdr{4} data from a broader perspective of the data processing within the DPAC as a whole.

\begin{table}
    \caption{\apsis\ modules validated individually and cross-module validation (x-val) test suites conducted in \gdr{4}.}
    \label{tab:modules}
    {\centering
    \begin{tabular}{ll}
        \hline
        Abbreviation    & Description                                        \\
        \hline\hline
        Module & \\
        \hline
        \dsc            & Discrete Source Classifier                         \\
        \uca            & Unsupervised Classification Analysis               \\
        \oa             & Outlier Analysis                                   \\
        \qsoc           & QSO Classifier                                     \\
        \ugc            & Unresolved-Galaxy Classifier                       \\
        \tge            & Total Galactic Extinction                          \\
        \dibspec        & Diffuse Interstellar Bands Spectroscopy            \\
        \textit{GSP}    & \textit{Generalized Stellar Parametrizer}          \\
        \gspphot        & -- from Photometry (and \bporrp spectra)\\
        \gspspec        & -- from Spectroscopy (RVS spectra)                 \\
        \flame          & Final Luminosity Age Mass Estimator                \\
        \textit{ESP}    & \textit{Extended Stellar Parametrizer}             \\
        \espels         & -- for Emission Line Stars                         \\
        \esphs          & -- for Hot Stars                                   \\
        \espcs          & -- for Cool Stars                                  \\
        \espucd         & -- for Ultracool Dwarfs                           \\
        \hline
        X-val suite & \\
        \hline
        Extragalactic & products from \dsc, \qsoc \\
        Extinction & interstellar extinction APs \\
                   & from \gspphot, \gspspec, \esphs \\
        XP/RVS & consistency of \gspphot and \gspspec APs \\
        Metallicity & metallicity \\
                & from \gspphot, \gspspec, \flame \\ 
        LRMA & stellar evolution APs \\
                & from \gspphot, \flame \\ 
        Star clusters & APs from \gspphot, \gspspec, \flame \\
                      & for cluster members \\
        Hot stars & APs for OBA stars from \gspphot, \esphs \\
        Cool stars & APs from \gspphot, \gspspec, \espcs \\
        \hline
    \end{tabular}}
    \tablefoot{
    See \citet{DR4-DPACP-237} for module descriptions, Sect.~\ref{sec:modules} for highlights from module validation, and Sect.~\ref{sec:xval} for cross-validation results.
    }
\end{table}

%
%
Although \gaia DR3 (\gdr{3}) already contained a complex set of APs, the complexity in \gdr{4} has increased even more, as should be evident from the descriptions provided in \citet{DR3-DPACP-157} and \citet{DR4-DPACP-237}, respectively, as well as the respective versions of the on-line documentation. 
It is therefore strongly recommended to carefully study the respective sections in \citet{DR4-DPACP-237}, in the present article, and in the on-line documentation, before using any of the data in the \gdr{4} AP tables as they are for investigations of an individual source or a statistical sample of sources.
In the \gdr{4} AP production the \gaia-only processing approach adopted by the DPAC was still adhered to, with one exception. Infrared (IR) data were used by the DSC module to produce an alternative set of classifications, as explained in \citet{DR4-DPACP-273}, 
see also Sect.~4.2.1 in \citet{DR4-DPACP-237} and Sect.~\ref{sec:overview_modules}.

Furthermore, as in \gdr{3}, the focus of the CU8 development has been on processing mean astrometric, photometric, spectrophotometric and spectroscopic \gaia data. However, \gdr{4} also includes results based on epoch data by two \apsis modules (\espucd and \gspspec), for selected sets of objects (ultracool dwarfs and variable stars, respectively),
see \citet[][their Sects.~4.4.1 and 4.4.2, respectively]{DR4-DPACP-237}, 
Sect.~\ref{sec:espucd}, 
and \citet[][their Sect.~4.2]{DR4-DPACP-265}. 
Finally, we note that one of the modules, \gspspec, provides APs in two versions in the \gaia archive. The first one is based on the \gaia data and simulated spectra only, as is the case for most of the other modules. We refer to these as ``uncalibrated'' values, but they may also be designated as ``raw'' values (e.g. \citealt{DR4-DPACP-237} or \citealt{DR4-DPACP-265}), or as ``not-calibrated'' APs (\gdr{4} on-line documentation). The second version are APs obtained by correcting the raw values for biases with respect to literature APs, and these are referred to as ``calibrated'' values. For more details, see Sects.~\ref{sec:overview_modules} and \ref{sec:gspspec}, and a comparison of the performance of the two versions in different cross-validation tests can be found in Sect.~\ref{sec:xval_XPRVS}. 

%
%
The article is structured as follows.
In Sect.~\ref{sec:modules} we address validation of individual \apsis modules, focussing on new and improved products.
Section~\ref{sec:xval} covers cross-validation involving the products of two or more modules.
We end the article with the concluding Sect.~\ref{sec:conclusions}.

%
\section{Validation of new and improved results for each \apsis module}
\label{sec:modules}


The products published by each Apsis module in \gdr{4} have undergone systematic validation in order to identify both potentially problematic and high-quality results. An extensive analysis of the performance of each module can be found in \linktosect{sec_cu8par_validation/}{Sect.~16.4} 
in Chapter~16 of the on-line documentation \citep{2026gdr4.reptE..16U}.
Here, we focus on the most important products, which are new or improved compared to \gdr{3}.
The presentation of AP validation follows the same order as in \citet{DR4-DPACP-237}, 
starting with results for extragalactic objects, followed by interstellar medium results, and by stellar APs.

We begin with an overview in Sect.~\ref{sec:overview_modules}, summarising the quality assessment for each module. Details for the most important validation results from individual modules are subsequently presented for extragalactic products
by \uca in Sect.~\ref{sec:module_extragal_uca},
by \qsoc in Sect.~\ref{sec:module_extragal_qsoc},
and by \ugc in Sect.~\ref{sec:module_extragal_ugc}.
This is followed by results for interstellar medium related products
by \tge in Sect.~\ref{sec:tge}
and by \dibspec in Sect.~\ref{sec:dibspec}.
Furthermore, discussions of representative module validation results for stellar APs are found
for \gspphot in Sect.~\ref{sec:gspphot},
for \gspspec in Sect.~\ref{sec:gspspec},
for \flame in Sect.~\ref{sec:flame},
for \esphs in Sect.~\ref{sec:esphs},
for \espcs in Sect.~\ref{sec:espcs},
and for \espucd in Sect.~\ref{sec:espucd}.
Each of these also give references to relevant articles specialising on the respective products, which have been published in connection with \gdr{4} (if applicable), and to the relevant sections in the on-line documentation.
We point out that the three \apsis modules \dsc, \oa, and \espels do not appear in the above list of sections, and their validation results are addressed exclusively in Sect.~\ref{sec:overview_modules}.

\subsection{Overview of module validation}
\label{sec:overview_modules}

Regarding extragalactic objects, the classification purities of QSOs and galaxies by the \dsc module have improved by several percent compared to \gdr{3}, as detailed in \citet{DR4-DPACP-273} 
and \linktosect{sec_cu8par_validation/ssec_cu8par_qa_apclass.html\#ssec:cu8par_qa_class_dsc}{Sect.~16.4.7.1} in the on-line documentation. 
This is partly due to the introduction of new classification algorithms, and partly due to a new mode, in which \gaia data were combined with infrared photometry from CatWISE \citep{2021ApJS..253....8M}.
%
Alternative classifications for extragalactic objects are provided in \gdr{4} by the new \uca module together with quality flags, which may be applied to construct data sets of high quality (see Sect.~\ref{sec:module_extragal_uca}).

As in \gdr{3}, the Outlier Analysis (\oa) module performed an additional classification of selected sources using a clustering analysis algorithm (see \linktosect{sec_cu8par_apsis/ssec_cu8par_apsis_oa.html}{Sect.~16.3.14} in the on-line documentation).
In \gdr{4}, the selection of sources was based on outlier flags produced by both the \dsc and the \uca modules.
The quality of the clustering was assessed in the same way as in \gdr{3}. A quality category between 0 and 6 was assigned to each cluster, indicating the degree of similarity between the XP spectra of its sources based on a combination of statistical parameters, where category 0 corresponds to the highest degree of similarity.
In addition, the average spectra of each cluster were matched to templates based on \uca results, producing complementary class labels for a subset of the outliers.
The validation of the \oa products is detailed in \linktosect{sec_cu8par_validation/ssec_cu8par_qa_apucaoa.html\#ssec:cu8par_qa_ucaoa_oa}{Sect.~16.4.11.2} in the on-line documentation, showing among others that several tens of millions of sources belonging to the highest-quality clusters (categories 0 to 2) may be identified predominantly as low-redshift galaxies or QSOs, as well as G or K stars. On the other hand, the roughly 12 million sources in category 6 clusters could not be matched to any known types of objects.

Redshifts for QSOs from the \qsoc module are improved in \gdr{4}. In addition, \gdr{4} provides the second most probable redshift as a new alternative product, with high quality for a significant fraction of sources. See Sect.~\ref{sec:module_extragal_qsoc} for details. 
%
The improvement of redshifts for unresolved galaxies from the \ugc module is demonstrated in Sect.~\ref{sec:module_extragal_ugc}.
We note that redshifts of extragalactic objects are made available in \gdr{4} both in two general tables with galaxy and QSO candidates, and in a separate table specifically for gravitational lens candidates.

Regarding interstellar medium products, all-sky maps of total Galactic extinction are provided by the TGE module at higher resolution and with higher precision at high galactic latitudes compared to \gdr{3}. The scientific validation of these products through comparison to similar maps from the literature is discussed in Sect.~\ref{sec:tge}.
%
The presence of specific interstellar absorption components is traced by diffuse interstellar bands (DIBs) present in RVS spectra, which have been characterized by the \dibspec module. This module is new in \gdr{4}, although its products had already been published for a limited number of spectra in the Focused Product Release (FPR) shortly after \gdr{3} \citep{FPR-DPACP-196}. The scientific validation of the DIB radial velocities is discussed in Sect.~\ref{sec:dibspec}, and other validation aspects can be found in the on-line documentation.

Stellar APs are provided by the remaining seven Apsis modules.
%
Of these, \gspphot covers the largest number of sources, around one billion. Some of the APs produced by \gspphot for \gdr{4} show significant improvements in comparison to \gspphot results from \gdr{3}, as shown in Sect.~\ref{sec:gspphot} and in the on-line documentation. \gspphot provides precise temperature estimates and reliable surface gravities. Metallicities agree well with comparison data sets from the literature, in particular for \teff\ $>$ 5500~K. Validation of \gspphot results is also discussed throughout Sect.~\ref{sec:xval}.

The \gspspec module provides atmospheric parameters and abundances determined from RVS spectra for several 10 millions of sources.
A new feature in \gdr{4} is that a post-processing step was performed on the results from the main \gspspec algorithm, where systematic biases with respect to an extensive compilation of external spectroscopic parameters were identified. A calibration based on fitting polynomials to the differences was then applied to the APs to reduce these biases (see Sect.~3 in \citealt{DR4-DPACP-265}). Both the uncalibrated and the calibrated values are published in the \gaia archive AP tables, with equal field names, except for the suffix \texttt{\_calib} for the latter.  
The scientific validation discussed in Sect.~\ref{sec:gspspec} focuses on comparisons of the calibrated APs with the \gaia\ FGK Benchmark Stars (GBS), while further validation tests are presented in \citet{DR4-DPACP-265} and in the on-line documentation.
This includes in particular the processing results for epoch RVS spectra for a subset of variable stars.

The \flame module uses atmospheric parameters from \gspphot and \gspspec together with bolometric corrections and stellar evolution models to calculate evolutionary APs. The fainter limiting magnitude in \gdr{4} compared to \gdr{3} ($G$ = 19 instead of 18.25) increased the number of sources processed by \flame from about 300 to about 500 million based on \gspphot and from about 5 to 29 million based on \gspspec parameters. Another important change with respect to \gdr{3} is the wide range of metallicities covered by the stellar evolution models ($-$3.2 to +0.45~dex) instead of solar metallicity.
The resulting \flame masses and ages show broad agreement between components of wide binaries and with an external catalogue, with minor deviations for certain cases, as discussed in detail in Sect.~\ref{sec:flame}.
Cross-module validation of \flame APs with results from \gspphot and \gspspec is presented in Sects.~\ref{sec:xval_radmass} (radius and mass) and \ref{sec:xval_clusters} (mass and age).
Further validation of the methodology, using among others the GBS and pre-operational \gaia data, can be found in \citet{DR4-DPACP-238}.

A wide variety of additional APs are provided by the extended stellar parametrizers, starting with the \espels module, which processed \bporrp data. Although its focus is on emission-line stars, it provides crucial information on stellar spectral types for the \esphs module (see below) and for the selection of APs assigned to the sources
in the main \gaia archive table (\gaiasource)\footnote{We note that all table names are preceded by \texttt{gaiadr4.} in the \gaia archive, and this prefix has been dropped when referring to the table names throughout this article.},
which contains a consolidated set of parameters (Sect.~3.3 in \citealt{DR4-DPACP-237}).
The \espels module classifies sources with a high probability of exhibiting emission in the H$\alpha$ line into seven types of emission-line objects. Validation of this classification was done for a sample of $\sim$10\,000 sources identified in the SIMBAD database. The SIMBAD main object types of these sources are dominated by either hot main-sequence emission-line stars or young stellar objects, consistent with the distribution of the class labels assigned by \espels (Fig.~11 in \citealt{DR4-DPACP-239}). 
However, a certain degree of contamination by object types not considered by \espels or confusion between \espels classes occupying close-by regions in atmospheric parameter space can occur. For a detailed discussion and validation results for other \espels products for emission-line stars see \citet{DR4-DPACP-239}.

The \espels spectral type labels correspond to \teff\ ranges in a grid of synthetic \bporrp spectra used for training the \espels classifier, except for the white dwarf (WD) and AGB star labels, for which observed \gaia data were used. The spectral types assigned to the \gaia sources were validated by comparison to SIMBAD spectral types and test samples of known WD and AGB stars, demonstrating high purity and completeness ($>$60\%) for most labels. The highest purity was achieved for the WD label (90\%) and the lowest one for the O~star label ($\sim$40\%), while the completeness is highest for the UCD, M~star, and AGB~star labels ($\sim$99\%), and lowest for the K~star label ($\sim$40\%). More details and validation results for the remaining \espels products in the \apxp\ table can be found in \linktosect{sec_cu8par_validation/ssec_cu8par_qa_apxp.html\#ssec:cu8par_qa_apxp_espels}{Sect.~16.4.3.3} in the on-line documentation.

The sources with spectral type labels from \espels indicating A, B, or O-type stars were further processed by \esphs, the \apsis module focusing on hot stars. Validation results are discussed in Sect.~\ref{sec:esphs} for the new \gdr{4} products, that is, metallicity and extinction parameters, while extensive validation of all of the APs published in the \aphot\ table by the \esphs module is presented in the on-line documentation.

The \apsis module specialising on cool stars, \espcs, processed RVS spectra for stars with effective temperatures between 3000 and 7000~K. The limiting magnitude for the module was fainter in \gdr{4} compared to \gdr{3} ($G$ = 18.25 instead of 13), thus exceeding the RVS magnitude limit of $G \approx 17$ and increasing the number of sources processed from about 2 to about 4 million.
As in \gdr{3} diagnostics for chromospheric activity are published in the form of excess equivalent width and flux (parameters activity index and flux, respectively) measured in the Ca~II infrared-triplet line cores. However, \gdr{4} includes measurements for each of the three lines separately, and for three alternative sets of input stellar parameters, in addition to a single combined result.
The scientific validation  showed that the \gdr{4} indices are well correlated with the corresponding \gdr{3} measurements, and that the combined activity flux values are in agreement with independent activity indicators in the literature. Furthermore, the activity index shows no significant dependence on RVS signal-to-noise ratio (S/N), while its uncertainty increases towards lower S/N.
As a new product in \gdr{4}, \espcs also derived \teff, mass-accretion rate, and other parameters from \bporrp spectra for cool sources, assuming that they are pre-main sequence mass-accreting stars. 
See the discussion in Sect.~\ref{sec:espcs}, as well as the on-line documentation and \citet{DR4-DPACP-278}.

The RP spectra of the coolest stellar objects were analysed by the \espucd module, providing effective temperatures and, as a new product in \gdr{4}, a youth index $p_y$ -- a number increasing with youth from 0 to 1 -- identifying potentially young UCD candidates. The latter was developed based on the analysis by \citet{2023A&A...669A.139S}.
Compared to \gdr{3}, \gdr{4} results for sources with \teff $<$ 2700~K have almost doubled, and the temperature range was extended to 3000~K, leading to additional results for 1.5 million sources.
Scientific validation of these products showed, among others, that \teff\ estimates agree with those of several literature data sets, where offsets of $\approx$100~K found in some cases can be accounted for by differences in the calibrations adopted in the external catalogues.
Regarding the youth index, more than 80\,000 sources have a value larger than 0.2\footnote{This value is used as an arbitrary threshold to indicate that sources with $p_y > 0.2$ are potentially young according to their RP spectra. The vast majority of these actually have $p_y \gtrsim 0.8$, while the sources with $p_y < 0.2$ have values close to zero, see on-line documentation.}, and at least 5000 of these are classified as young stellar objects in the SIMBAD database. 
\espucd also analysed series of individual epoch RP spectra for almost 9000 sources. Validation of these is discussed in Sect.~\ref{sec:espucd} and in the on-line documentation. Several cases of RP spectra with H$\alpha$ variability are presented for known ultracool dwarfs with circumstellar disks, as well as a new detection of H$\alpha$ variability for one source with previously unknown spectroscopic properties.

In Sects.~\ref{sec:module_extragal}, \ref{sec:module_ism}, and \ref{sec:module_stars}, more detailed validation results from several modules are presented, as referred to throughout this section.
The impatient reader may at this point jump directly to the section for the most interesting module(s), using the links listed in the introductory paragraph of Sect.~\ref{sec:modules}.
The reader may also choose to skip the remainder of this section and focus on the cross-module validation results found in Sect.~\ref{sec:xval}, which are exclusively published in this article and in a few public \gaia technical notes (i.e., they are not included in the on-line documentation).

\subsection{Validation of module results for extragalactic products}
\label{sec:module_extragal}

%
%
\subsubsection{Validation of UCA products}
\label{sec:module_extragal_uca}

The \uca module performs a classification of the sources in the \gaia survey solely based on the mean XP spectra. These sources are classified into four broad categories: stars, galaxies, quasars and outliers.
If a given source is classified in one of the three former categories, it is also assigned a subtype classification.
Stars are subdivided according to the Morgan-Keenan~(MK) classification, complemented by specific subclasses such as carbon stars and white dwarfs, whereas galaxies and quasars are subdivided by redshift range.
Both the category and the subtype are encoded in the \linktoap{ap_class}{classlabel_uca} field of the \apclass\ table.
The list of available subtypes is described in \linktosect{sec_cu8par_apsis/ssec_cu8par_apsis_uca.html\#sssec:cu8par_apsis_uca_training_models}{Sect.~16.3.13.2} in the on-line documentation.
Sources that cannot be classified with enough confidence are classified as outliers and are propagated to the \oa module for further analysis.

The classification procedure is based on models developed through Self-Organising Maps~\citep[hereafter SOM,][]{kohonen_self-organizing_2001,ordonez_hsc_2012,fustes_som_2013,2018Senso..18.1419D}, which provide a continuous representation of the training sources on a two-dimensional grid of data. Three models were created, one per (non-outlier) category. Each source is mapped to a Best-Matching Unit (BMU) in each SOM, and the BMU with the smallest distance among the three determines the category assigned to the source. A source is classified as an outlier when either of two criteria is met: the distance to the selected BMU exceeds a threshold associated with that unit, or the difference between the distances to the first and second BMU is too small for the assignment to be considered unambiguous (see \linktosect{sec_cu8par_apsis/ssec_cu8par_apsis_uca.html\#par:cu8par_apsis_uca_method_classification}{Sect.~16.3.13.5.2} in the on-line documentation for more information on the classification method).

The SOM models are validated using galaxies and quasars from SDSS~DR16~\citep{2020ApJS..250....8L}, as well as stars retrieved from~\citet{DR2-DPACP-31,2024ApJ...977...31P,DR3-DPACP-123}.
Table~\ref{tab:uca_classification_validation} shows the performance on the validation dataset through the F1 score\footnote{The F1 score is the harmonic mean of purity and completeness as defined in \linktosect{sec_cu8par_validation/ssec_cu8par_qa_apclass.html\#ssec:cu8par_qa_class_uca}{Sect.~16.4.7.2} in the on-line documentation.} at two different aggregation levels. The source-type level indicates the performance when classifying a source as a star, a galaxy, or a quasar, while the subtype level shows the performance when assigning a source to its specific subtype. The first level of detail shows a high performance in all cases; however, when trying to assign a more specific subtype to the sources, the performance of the model degrades.
In the case of stars, the incorrectly classified sources are mainly assigned to adjacent subtypes~(such as F- and G-type stars). The residual misclassifications towards non-adjacent subtypes also occur between spectrally similar populations: OBA-type stars and white dwarfs, whose spectra become comparable after the data preprocessing performed in \uca, and late M-type stars and ultracool dwarfs (UCDs), which constitute the stellar population immediately cooler than the M-type ones. This latter case has a noticeable impact on the UCD sample, which shows a low precision owing to the contamination by cooler M-type stars.

For galaxies, only three redshift intervals are defined, so the misclassified sources are spread across the remaining bins. In the case of quasars, as for stars, the misclassified sources fall almost exclusively into the adjacent redshift interval. However, the classification of quasars at source-type level is degraded by a significant confusion with stars, which is especially noticeable between K-type stars and quasars in the redshift range $1.5<z<2.5$.
The origin of this effect lies in the noise of the quasar spectra, which is uncorrelated from source to source.
As the spectrum representing a unit within the SOM model is derived from all the sources mapped onto it, these random fluctuations are averaged out, resulting in a smoothed representation of the extragalactic spectrum that lacks its distinctive features and therefore more closely resembles a stellar continuum.

\begin{table}
    \caption{F1 scores for the \uca validation dataset.}
    \label{tab:uca_classification_validation}
    \centering
    \begin{tabular}{lll}
        \hline
        & \textbf{Source type} & \textbf{Subtype} \\
        \hline
        Star   & 99.98\% & 87.19\% \\
        Galaxy & 93.69\% & 61.39\% \\
        Quasar & 85.22\% & 71.73\% \\
        \hline
    \end{tabular}
    \tablefoot{
    The Source type column denotes the F1 score of each SOM model when assigning the source to any of the three types. The Subtype column denotes the F1 score of the model when assigning a more specific subtype.
    }
\end{table}

\begin{figure*}[htp]
\centering
\includegraphics[width=0.8\textwidth]{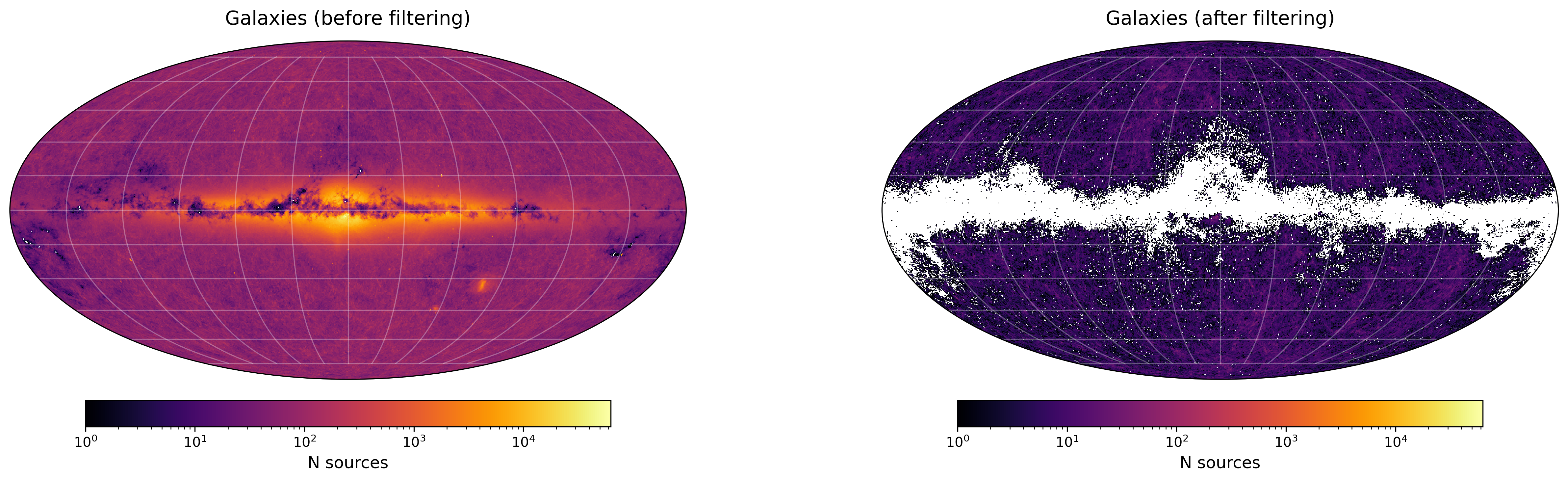}
\caption{Sky distribution of galaxies classified by \uca\ before and after applying the quality flags. This figure corresponds to Fig.~16.104 in the \gdr{4} on-line documentation.}
\label{fig:cu8par_qa_apclass_uca_galaxies_filtering}
\end{figure*}

\begin{figure*}[htp]
\centering
\includegraphics[width=0.8\textwidth]{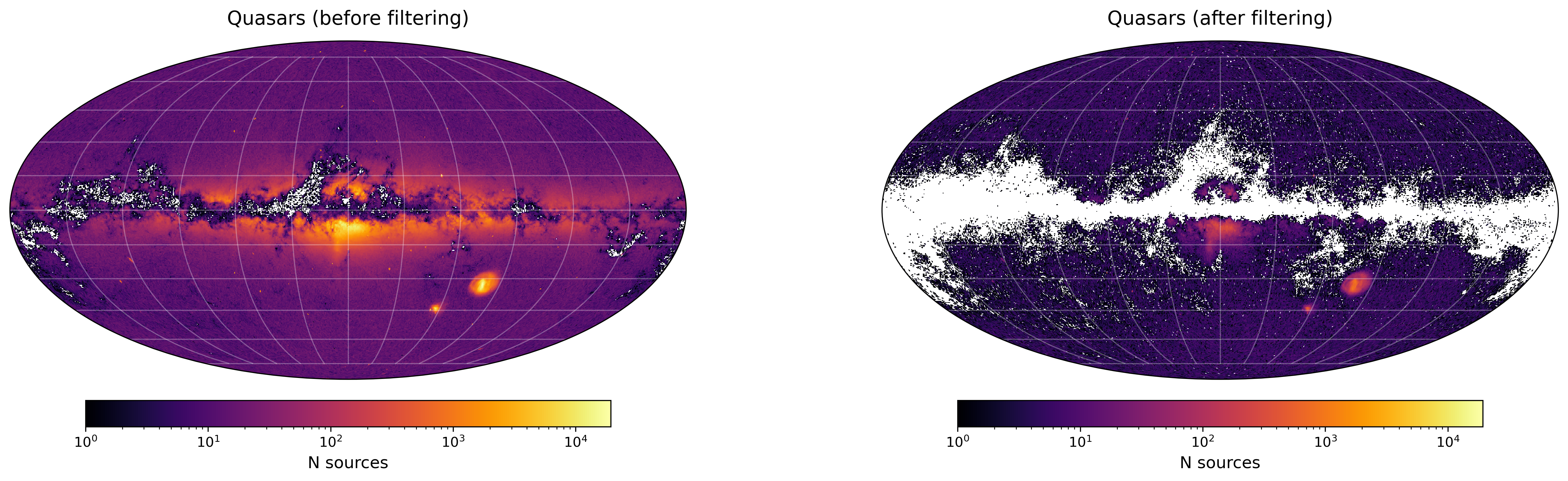}
\caption{Sky distribution of quasars classified by \uca\ before and after applying the quality flags This figure corresponds to Fig.~16.105 in the \gdr{4} on-line documentation.}
\label{fig:cu8par_qa_apclass_uca_quasars_filtering}
\end{figure*}

When analysing the extragalactic dataset, stellar contaminants were found along the Galactic plane. Rather than filtering them by position, a set of conditions was applied to keep them within the extragalactic classification while flagging them as contaminants in the third digit of the field \linktoap{ap_class}{flags_uca} of the table \apclass.
For galaxies, a source is flagged when the distance to the BMU exceeds an empirically determined threshold of $2.81 \times 10^{-5}$.
For quasars, a source is flagged when any of the following astrometric and photometric conditions is met: a)~\texttt{bp\_rp} $> 0.155$; b)~\texttt{parallax} $> 0.205$; c)~\texttt{gaia\_phot\_bp\_rp\_excess\_factor\_corr}\footnote{\texttt{gaia\_phot\_bp\_rp\_excess\_factor\_corr} is a user
defined function provided in the \gaia archive, which computes the corrected flux excess factor \citep{DR4-DPACP-281}.} $> 0.18$; d)~\texttt{ruwe} $> 5$.
The application of these flags substantially reduces the size of the extragalactic samples, from 12 million to 850 thousand quasar candidates~(around 7\%), and from 43 million to 1 million galaxy candidates (less than 2.5\%).
Figures~\ref{fig:cu8par_qa_apclass_uca_galaxies_filtering} and~\ref{fig:cu8par_qa_apclass_uca_quasars_filtering} show the resulting sky distributions of galaxies and quasars, respectively, before and after the filtering is applied, demonstrating the removal of stellar contaminants predominately in the Galactic plane.

%
%
\subsubsection{Validation of QSOC products}
\label{sec:module_extragal_qsoc}

\begin{figure}[ht]
    \centering
    \includegraphics[width=\linewidth]{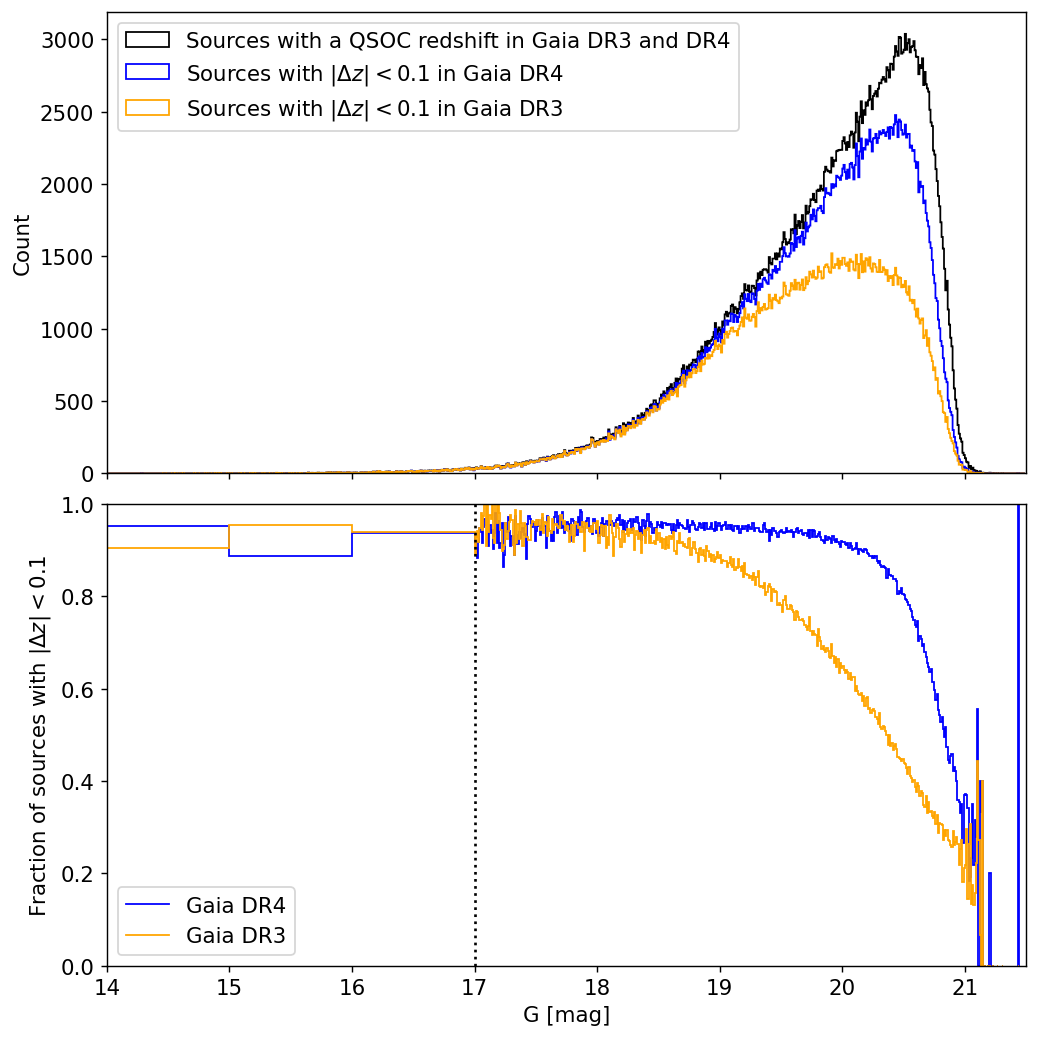}
    \caption{(Top) Distribution of the $G$ magnitude of the 451\,261 sources having a \qsoc redshift in the \gaia DR3 and DR4 \linktoegtable{qso_candidates} tables, and a spectroscopic redshift in the eighth version of the Milliquas catalogue of \cite{2023OJAp....6E..49F} (black curve). The \href{\linktodoc/Gaia_archive/chap_datamodel/sec_dm_cross_match/ssec_dm_dr3_neighbourhood.html}{\fieldName{dr3_neighbourhood}} table was used to match \gaia DR3 and DR4 sources with \href{\linktodoc/Gaia_archive/chap_datamodel/sec_dm_cross_match/ssec_dm_dr3_neighbourhood.html\#dr3_neighbourhood-probable_match}{\fieldName{probable_match}}{\tt ='True'}, while a search radius of $1 \arcsec$ was used to match the \gaia and Milliquas observations. The blue and orange histograms respectively represent the subsets having an absolute error on the redshift that is $|\Delta z| < 0.1$ when comparing \gaia DR3 and DR4 redshifts with Milliquas. (Bottom) Associated fractions of sources with $|\Delta z| < 0.1$ in \gdr{3} (orange) and \gdr{4} (blue). Both histograms use a default bin width of $\Delta G = 0.01$ mag, except for $G < 17$ mag quasars in the bottom panel (dotted line) where a bin width of $\Delta G = 1$ mag was preferred owing to the scarcity of such bright quasars.}
    \label{fig:qsoc_gmag_performance}
\end{figure}

The QSO Classifier (\qsoc) module mainly aims to determine the redshift of the sources that are classified as quasars by the \dsc module, namely those having \linktoap{ap_class}{classprob_dsc_combmod_quasar} > 0.01, that are published in the \linktoegtable{qso_candidates} table. \qsoc concurrently processed 6.1 million of sources found around candidate quasars from the literature to search for gravitational lenses. These are published in the \linktoegtable{grav_lens_redshift} table. In addition to the main redshift, \linktoegap{qso_candidates}{redshift_qsoc}, \qsoc also reports the second most probable redshift, \linktoegap{qso_candidates}{redshiftalt_qsoc}, and quasar absolute $\gmag$ magnitude, \linktoegap{qso_candidates}{gmag_qsoc}, along with their uncertainties, quality estimators, and flags that are fully described in \cite{DR4-DPACP-237} and in \linktosect{sec_cu8par_apsis/ssec_cu8par_apsis_qsoc.html}{Sect.~16.3.11} in the on-line documentation.

Compared to \gdr{3}, the \qsoc redshift predictions significantly improved, especially at faint magnitudes. In Fig.~\ref{fig:qsoc_gmag_performance} we compare the \gaia DR3 and DR4 redshift predictions to redshifts from the eighth version of the Milliquas catalogue of \cite{2023OJAp....6E..49F}. We can see that the number of $20 < G < 20.5$ mag sources with $|\Delta z| < 0.1$ has increased by a factor of 61\%, passing from 70\,599 in \gdr{3} to 113\,648 in \gdr{4}. At $G=20.5$ mag, this corresponds to $80\%$ of the sources having $|\Delta z| < 0.1$, while this fraction was only $44\%$ in \gdr{3}.
These improved performances are mostly due to the introduction of colour and absolute magnitude likelihoods into the \qsoc objective function so as to complement the cross-correlation of the \bporrp spectra with the quasar template.
The higher S/N of the spectra, which are based on 66 months of data instead 34 months for \gdr{3}, naturally yields some additional improvement, although validation tests done using \gdr{3} algorithms and \gdr{4} spectra show that this improvement is at most of $5\%$ of the sources with $|\Delta z| < 0.1$.

In the bottom panel of Fig.~\ref{fig:qsoc_gmag_performance} we can note that both \gaia DR3 and DR4 predictions have a plateau at $G \lesssim 18$~mag where approximately $95\%$ of the sources have $|\Delta z| < 0.1$.
This upper limit for bright sources has a two-fold explanation.
The first one is the presence of low redshift quasars and galaxies in our sample for which the extension of the host galaxy can produce blended and contaminated spectra.
The second explanation is provided by the presence of weak emission lines in some spectra that are correctly identified from the high resolution spectroscopy of the surveys contributing to the Milliquas catalogue. These are mainly the SDSS \citep{2020ApJS..250....8L}, DESI \citep{2024AJ....168...58D}, and 2QZ \citep{2004MNRAS.349.1397C} surveys. But the same emission lines are smeared out by the \gaia \bporrp spectrophotometer.
Further examples for the quality assessment of \qsoc products, including the second most probable redshift, can be found in \linktosect{sec_cu8par_validation/ssec_cu8par_qa_exgal.html\#ssec:cu8par_qa_exgal_qsoc}{Sect.~16.4.12.2} in the on-line documentation. 

%
%
\subsubsection{Validation of UGC products}
\label{sec:module_extragal_ugc}

The \ugc module identifies candidate unresolved galaxies observed by \gaia and estimates their redshifts, based on \bporrp spectra, using supervised Support Vector Machine models (SVM; \citealt{CortesVapnik95}). Candidate selection is performed with an SVM classifier (SVM-C), while redshifts are estimated for the selected candidates using regression SVMs (SVM-R). 
Details on the training process can be found in \linktosect{sec_cu8par_apsis/ssec_cu8par_apsis_ugc.html}{Sect.~16.3.10} in the on-line documentation. In particular, the reference redshifts are taken from SDSS DR17 (\citealt{Abdurrouf2021}). \ugc estimates redshifts up to $z=0.6$ for candidate galaxies with $13.5\leq\gmag\leq21.5$. 
Subsequently, classification and redshift-quality criteria are applied to determine which sources and redshift estimates are acceptable for publication. 

The \gdr{4} table, \galcandidates, provides redshifts and the corresponding prediction intervals for a total of 6.4 million  candidate galaxies, compared to 1.4 million  in \gdr{3}. The more than fourfold increase over \gdr{3} is primarily due to the improved quality of the \gdr{4} XP spectra, which allowed the magnitude limit to be extended from \gmag$=21$ to \gmag$=21.5$.

For galaxies down to \gmag$=21.5$, the classification and subsequent filtering achieve a completeness of approximately 98\%, while contamination by quasars is about 1\%. Stellar contamination, however, depends strongly on local stellar density. Consequently, high-density regions not excluded by the adopted filters, such as globular clusters, may suffer from severe stellar contamination.

\begin{figure}[!ht]
\centering
\includegraphics[width=0.5\textwidth, trim=520 0 0 0, clip]{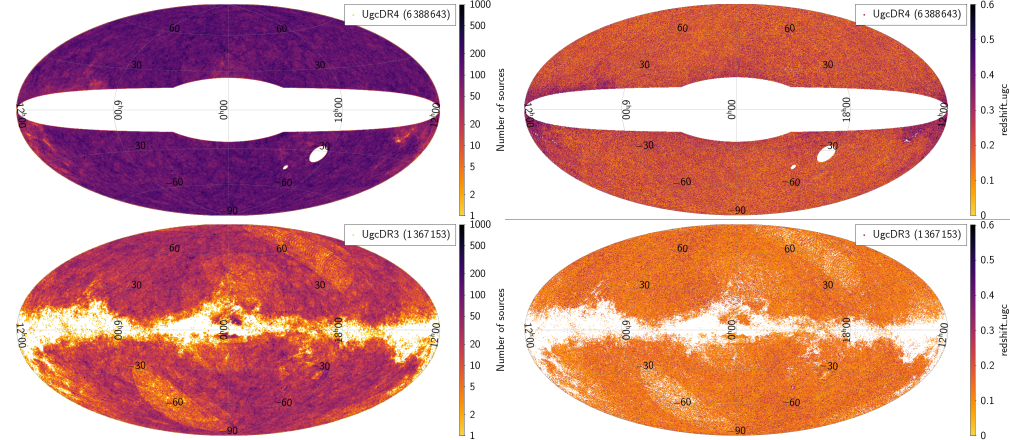}
\caption[Sky maps of galaxy candidates in \ugc output, in \gdr{3} and \gdr{4}]{Sky distribution in Galactic coordinates of sources with redshifts estimated by \ugc, in \gdr{4} (top panel) and in \gdr{3} (bottom panel). Colour code indicates redshift in both panels.} 
\label{fig:cu8par_qa_exgal_ugc_skyMapCountsAndAuxZ_Dr4DR3}
\end{figure}

\figref{fig:cu8par_qa_exgal_ugc_skyMapCountsAndAuxZ_Dr4DR3} illustrates the sky distribution of \ugc candidate galaxies in \gdr{4} and \gdr{3}, colour-coded by their estimated redshift. As evident from the figure, no data are published in \gdr{4} in regions of the sky (shown in white) associated with high stellar density and/or high extinction, including the Galactic disk, the Bulge, the Magellanic Clouds, M31, and the globular cluster 47\,Tuc (see \linktosect{sec_cu8par_apsis/ssec_cu8par_apsis_ugc.html}{Sect.~16.3.10} in the on-line documentation). In the \gdr{4} map, an apparent overdensity of high-redshift sources is visible toward the edges of the Galactic disk and, more generally, in regions of high extinction. This effect arises because the training sample is limited to sources with a quoted SDSS extinction less than 0.5; consequently, sources affected by higher extinction are more likely to be assigned erroneous, typically higher, redshift values.

\begin{figure}[!ht]
\centering
\includegraphics[width=0.5\textwidth]{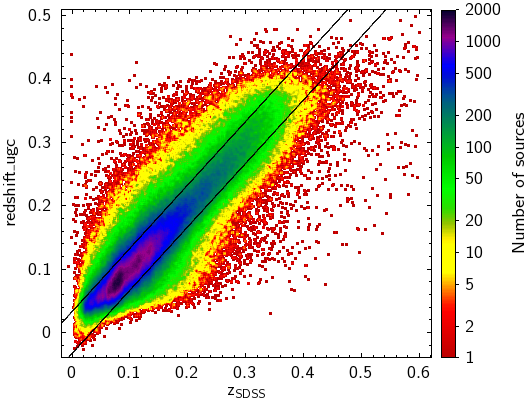}
\caption[\ugc redshifts versus reference SDSS redshifts]{Comparison between redshifts estimated by \ugc (\linktoegap{galaxy_candidates}{redshift_ugc}) and reference redshifts from SDSS DR17 ($z_{\rm SDSS}$) for 534\,169 sources with SDSS class “GALAXY”. The colour scale indicates the source density. The black lines mark the $\pm0.033$ interval, corresponding to the standard deviation of the redshift differences. 
}
\label{fig:cu8par_qa_exgal_ugc_zUgc-zSdss_predLim}
\end{figure}

The \ugc redshift estimates were validated against SDSS DR17 reference redshifts, the great majority of which have not been used for training the SVM-R model. \figref{fig:cu8par_qa_exgal_ugc_zUgc-zSdss_predLim} shows the \ugc-derived redshifts as a function of the SDSS redshifts, for about 530\,000 sources classified as galaxies by SDSS. The redshift differences have a mean of 0.002 and a standard deviation of 0.033, with particularly good agreement at \(z_{\rm SDSS}<0.35\). Further details are provided in \linktosect{sec_cu8par_validation/ssec_cu8par_qa_exgal.html\#ssec:cu8par_qa_exgal_ugc}{Sect.~16.4.12.1} in the on-line documentation.

\subsection{Validation of module results for interstellar medium related products}
\label{sec:module_ism}
%
%

\subsubsection{Validation of TGE products}
\label{sec:tge}

\begin{figure*}
\begin{center}
\includegraphics[width=16cm,trim=0 0 0 10,clip]{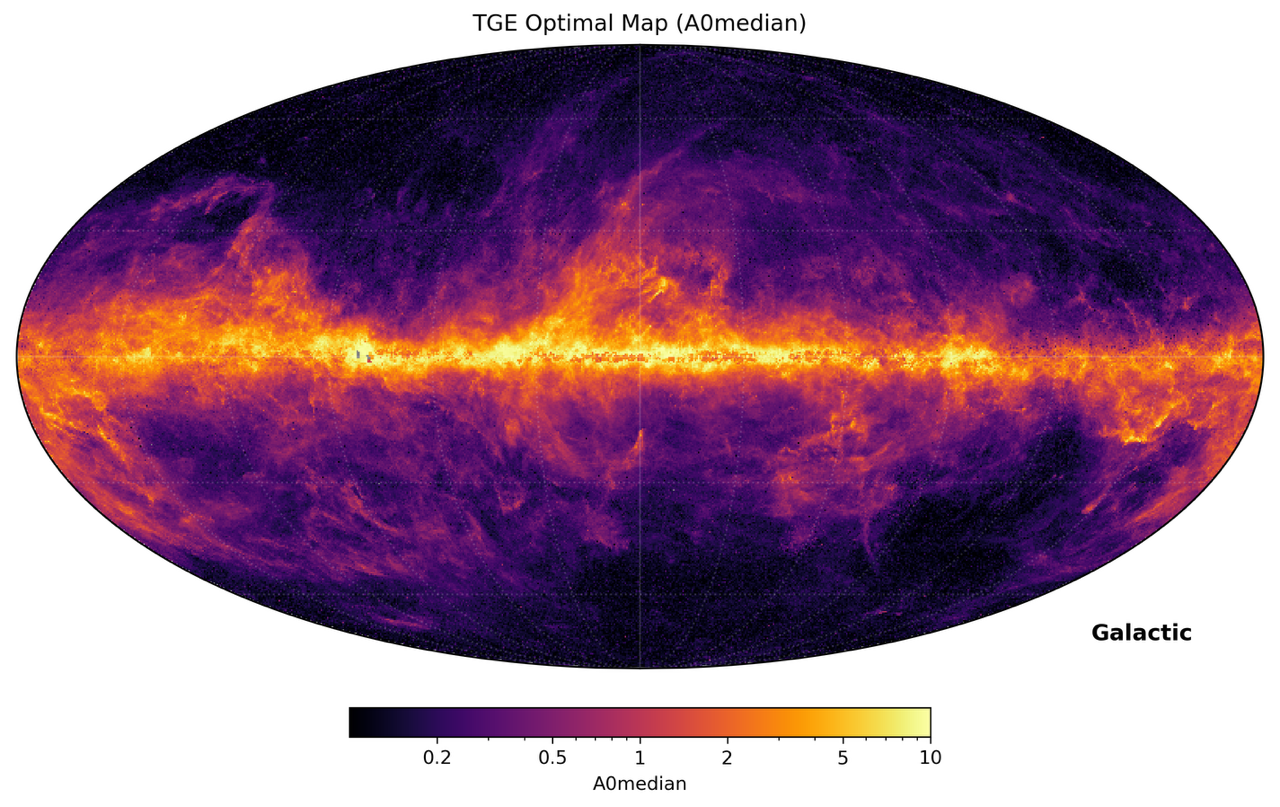}
\end{center}
\caption[All-sky optimal map of the total Galactic extinction]{All-sky optimal map of the total Galactic extinction \azero, as measured by the TGE parameter \linktoap{total_galactic_extinction_map_opt}{a0_median}, on a logarithmic scale to highlight the structure of the interstellar medium. \azero\ is a monochromatic extinction, so it is proportional to the total dust column density.}
\label{fig:tge_opt_fullsky_aitoff_inferno_log}
\centering
\end{figure*}

The TGE module provides two-dimensional all-sky maps of the total Galactic extinction, that is, the foreground extinction to extragalactic objects. Extinction parameters are estimated per HEALPix \citep{2005ApJ...622..759G, LL:BAS-020}, using the \gspphot \azero\ estimates of a selected subset of stellar sources used as extinction tracers. One set of maps is provided in the \gaia archive table \tgetable, which contains six maps at HEALPix levels 6 through 11. Taken together, the extinction maps at different HEALPix levels can be used to construct a single map at variable resolution, depending on the availability of extinction tracers in a given field: generally at high galactic latitudes the extinction can only be estimated at HEALPix levels 6 or 7 (0.46 to $0.92^\circ$ resolution), while at low latitudes smaller HEALPixes up to level 11 ($0.029^\circ$) can be reached. The additional table, \tgeopttable, is effectively an example of a variable resolution map, albeit only down to level 9, provided for convenience: It contains the extinction parameters at HEALPix level 9, using the smallest available HEALPix with at least four extinction tracers. Figure~\ref{fig:tge_opt_fullsky_aitoff_inferno_log} shows an all-sky map of the median \azero\ (\linktoap{total_galactic_extinction_map}{a0_median}) from this optimal HEALPix map. 
Optimum maps at other HEALPix levels can be constructed using the tool ``Do-it-yourself optimal extinction map''\footnote{\url{https://www.cosmos.esa.int/web/gaia/dr4-diy-optimum-extinction-map}}. As an example, a zoom in of the $\rho$~Oph region is shown in Fig.~7 of \citet{DR4-DPACP-237} which reaches HEALPix level 11.
For a detailed description of the estimated extinction parameters and the procedure used to construct these maps, see \linktosect{sec_cu8par_apsis/ssec_cu8par_apsis_tge.html}{Sect.~16.3.12} in the on-line documentation.

To scientifically validate the TGE maps, we compared them to similar extinction maps in the literature, namely the Planck reddening map \citep{2014A&A...571A..11P}, the reddening map of \citet{1998ApJ...500..525S}, and the Bayestar $E(g-r)$ reddening map \citep{2019ApJ...887...93G}. We here discuss the comparison to the Planck reddening map, converted to extinction assuming $R_V=3.1$ and rescaling it by a factor of 0.86 as suggested by \citet{2010ApJ...725.1175S}. Comparisons to the other extinction maps are discussed in \linktosect{sec_cu8par_validation/ssec_cu8par_qa_apism.html\#ssec:cu8par_qa_ism_tge}{Sect.~16.4.10.1} in the on-line documentation. 

\begin{figure}
\begin{center}
\includegraphics[width=8.5cm]{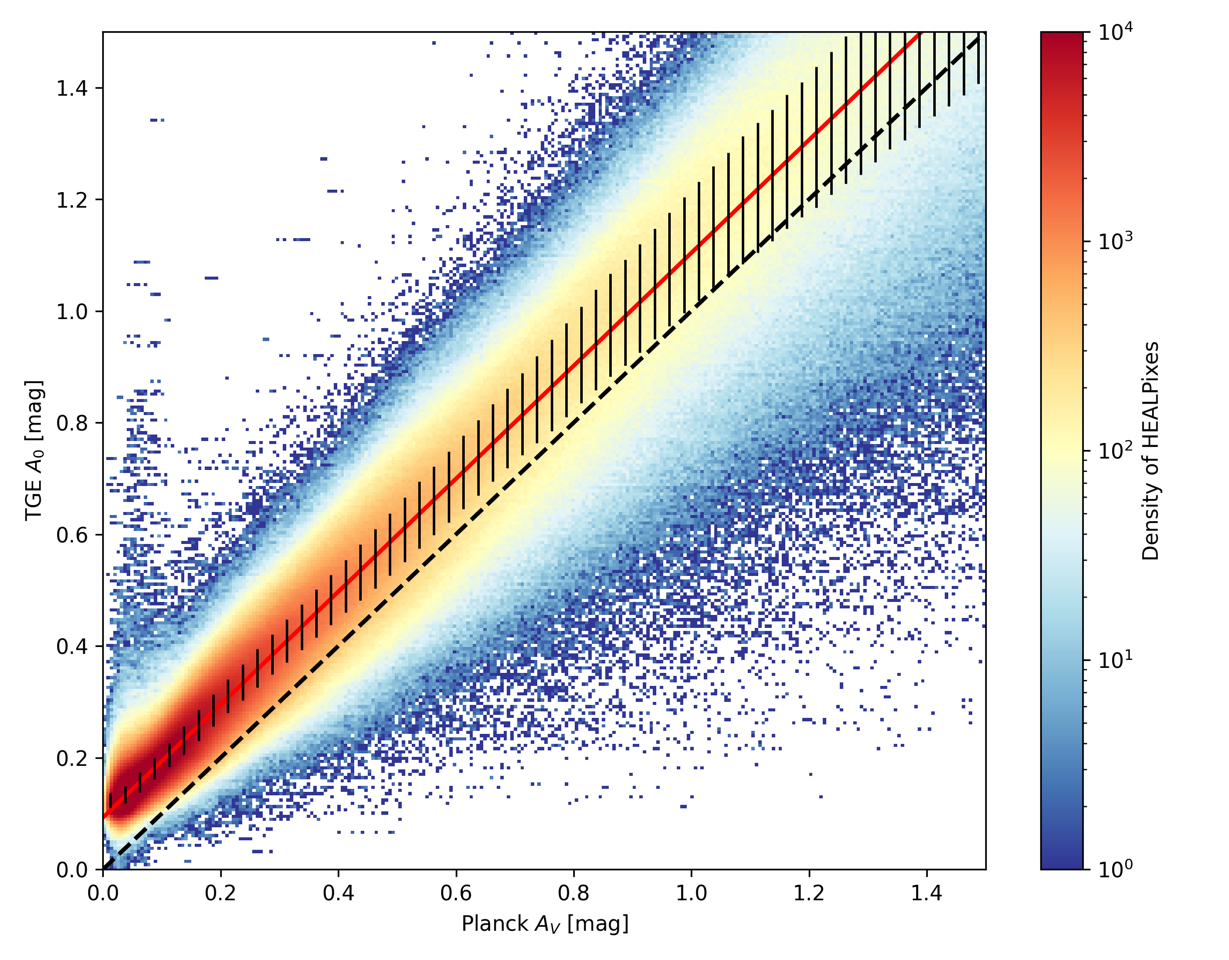}
\end{center}
\caption[Comparison to Planck extinction estimates]{Extinction comparison between the TGE \azero\ optimum HEALPix map and the Planck \av\ HEALPix level 9 map at small extinction values. The colour scale shows the density of HEALPixes, the black dashed line represents unity, and the error bars are the median \azero\ and average absolute deviation computed in \av\ bins of width 0.025 mag. The red line is the result of a linear fit to the points between 0.1 and 1.4 magnitudes of Planck \av\ extinction.}
\label{fig:tge_vs_planck_scatter}
\centering
\end{figure}

\begin{figure}
\begin{center}
\includegraphics[width=8.5cm]{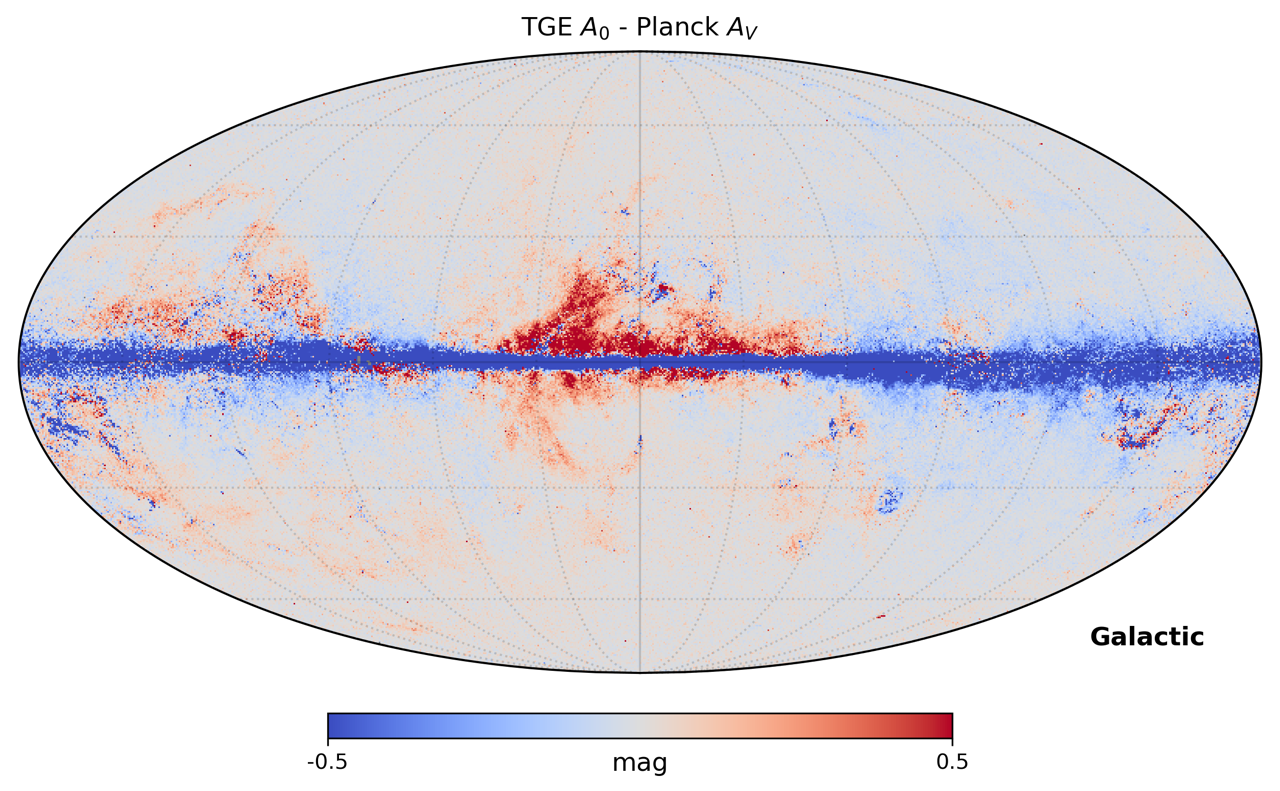}
\end{center}
\caption[TGE - Planck difference map]{
Sky map in Aitoff projection of the difference between the TGE \azero\ estimated extinction, after subtracting 0.1~mag, and the Planck \av\ extinction map. Colour bar is on a linear scale.
}
\label{fig:tge_minus_planck_aitoff}
\centering
\end{figure}

Figure~\ref{fig:tge_vs_planck_scatter} shows the comparison of the TGE \azero\ estimates compared to the Planck \av\ estimates in the low extinction regime, where each point represents a HEALPix. As can be immediately seen, there is an approximately 0.1~mag offset, or bias, in the TGE \azero\ estimates with respect to Planck, independent of magnitude. This bias is apparently inherited from the \gspphot \azero\ estimates. No correction for this bias was applied to the TGE estimates, which can easily be done by the user. After correcting for this bias, \figref{fig:tge_minus_planck_aitoff} shows the resulting difference map, which generally shows good agreement at Galactic latitudes $|b| > 30^\circ$. At lower latitudes systematic differences between Planck and TGE are seen. At these lower latitudes the TGE estimates may well be more reliable, as the Planck extinction maps are derived from dust emission in the far-infrared after assuming a single mean dust temperature along each line-of-sight. However, the TGE \azero\ estimates cannot be considered reliable at very low Galactic latitudes ($|b| < 2-3^\circ$) in the inner Galaxy ($|l| < 90^\circ$), where finding a reliable set of extinction tracers outside the ISM layer of the disk is not possible. See below for a discussion of the bias of TGE estimates at high extinction values. 

Also provided for each HEALPix is an estimated uncertainty (\linktoap{total_galactic_extinction_map}{a0_uncertainty}) on the extinction. The user should however be aware that this uncertainty is the uncertainty of the mean \azero\ in the HEALPix, and does not capture the variance of extinction within the HEALPix, which is dominated by the intrinsic (i.e. ``cosmic'') variability of extinction within the HEALPix itself. For further discussion on this point, see \linktosect{sec_cu8par_apsis/ssec_cu8par_apsis_tge.html}{Sect.~16.3.12} in the on-line documentation. 

We note a small ``cloud'' of relatively high \azero\ ($0.4 < A_0 < 0.9$) at very small \av\ values in \figref{fig:tge_vs_planck_scatter}. This feature is due to 
HEALPixes in the direction of the Megallanic Clouds, where sources in these external galaxies are likely dominating the selected extinction tracers, at least for some HEALPixes. Indeed, a close inspection of Figs.~\ref{fig:tge_opt_fullsky_aitoff_inferno_log} and \ref{fig:tge_minus_planck_aitoff} shows some extinction features in the direction of the Clouds. While much less prominent than seen in \gdr{3}, caution should be used before using TGE extinction estimates in the direction of the LMC and SMC. 

\begin{figure}
\begin{center}
\includegraphics[width=8cm]{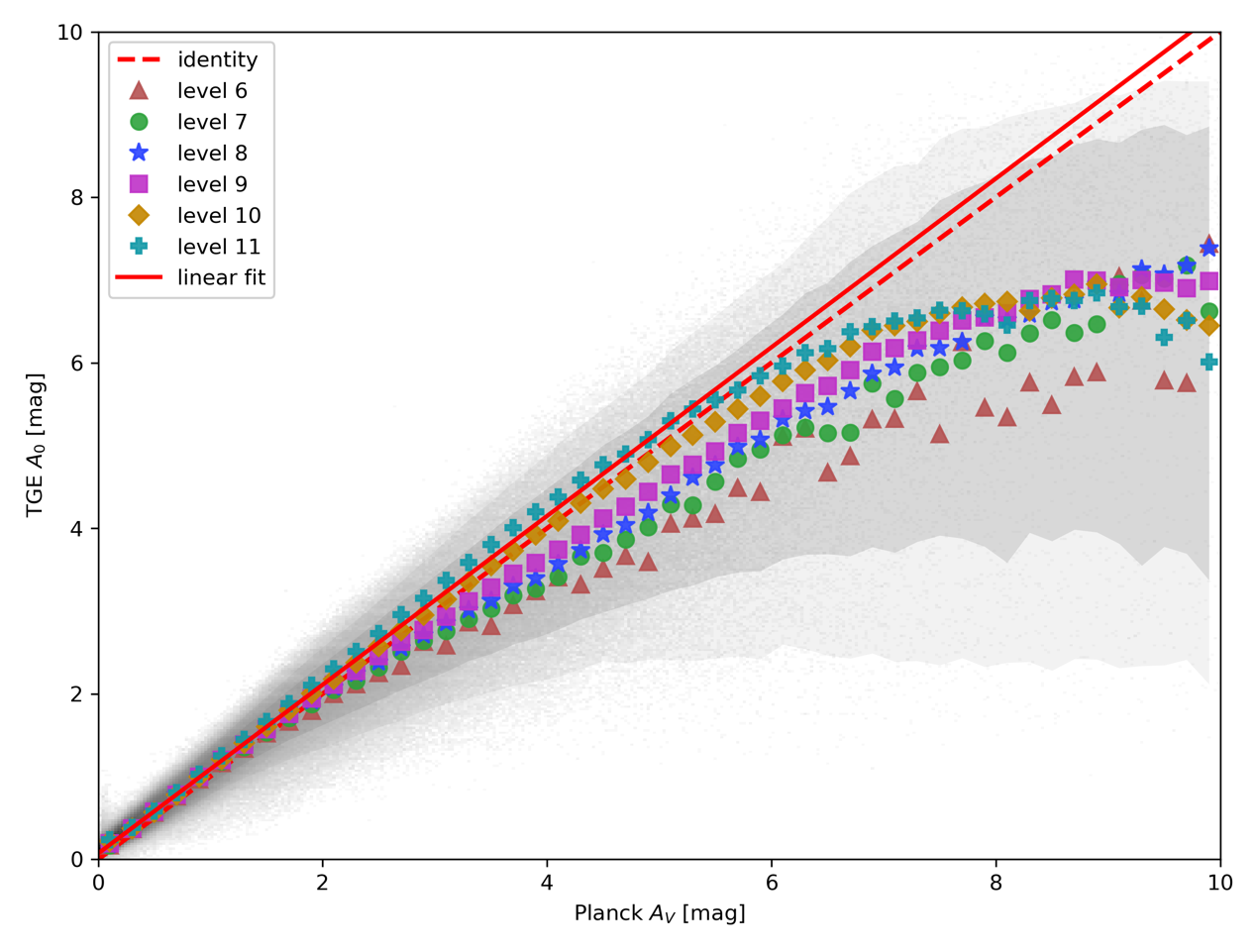}
\end{center}
\caption[Comparison to Planck extinction estimates]{Extinction comparison between the TGE \azero\ optimum HEALPix map and the Planck \av\ HEALPix level 9 map over the full range of extinction values. The red dashed line represents unity, and the coloured symbols are the median \azero\ computed in \av\ bins of width 0.025 mag at different HEALPix levels. The red line is the result of a linear fit to the points between magnitudes 0.1 and 1.4. Shaded bands show the 5th–95th (light) and 16th–84th (dark) percentiles of TGE \azero.}
\label{fig:tge_vs_planck_multilevel_bw}
\centering
\end{figure}

Figure~\ref{fig:tge_vs_planck_multilevel_bw} shows the difference between the TGE \azero\ and Planck \av\ estimates, similar to \figref{fig:tge_vs_planck_scatter}, but over the full range of extinction. The points represent median \azero\ values for bins in \av, for different HEALPix (i.e. resolution) levels. Here we see that at high extinction values the TGE \azero\ estimates are systematically lower than the Planck extinction estimates, with the higher HEALPix levels being in better agreement with the Planck estimates. This apparent tendency of TGE to underestimate extinctions at high extinction values with respect to Planck can in part be explained by the fact that the magnitude-limited sample of stars used as extinction tracers will preferentially sample areas of low extinction within a HEALPix. However, an alternative (or complimentary) interpretation is that by binning in \av\ we have implicitly assumed that there is no uncertainty in the Planck measurements, leading to a statistical bias (i.e. regression to the mean) in the measured relationship between \azero\ and \av\ \citep[see][]{2026Natur.655.1143S}.
 
%
%

\subsubsection{Validation of DIB-Spec products}
\label{sec:dibspec}

\begin{figure}[ht!]
\centering
\includegraphics[width=8cm]{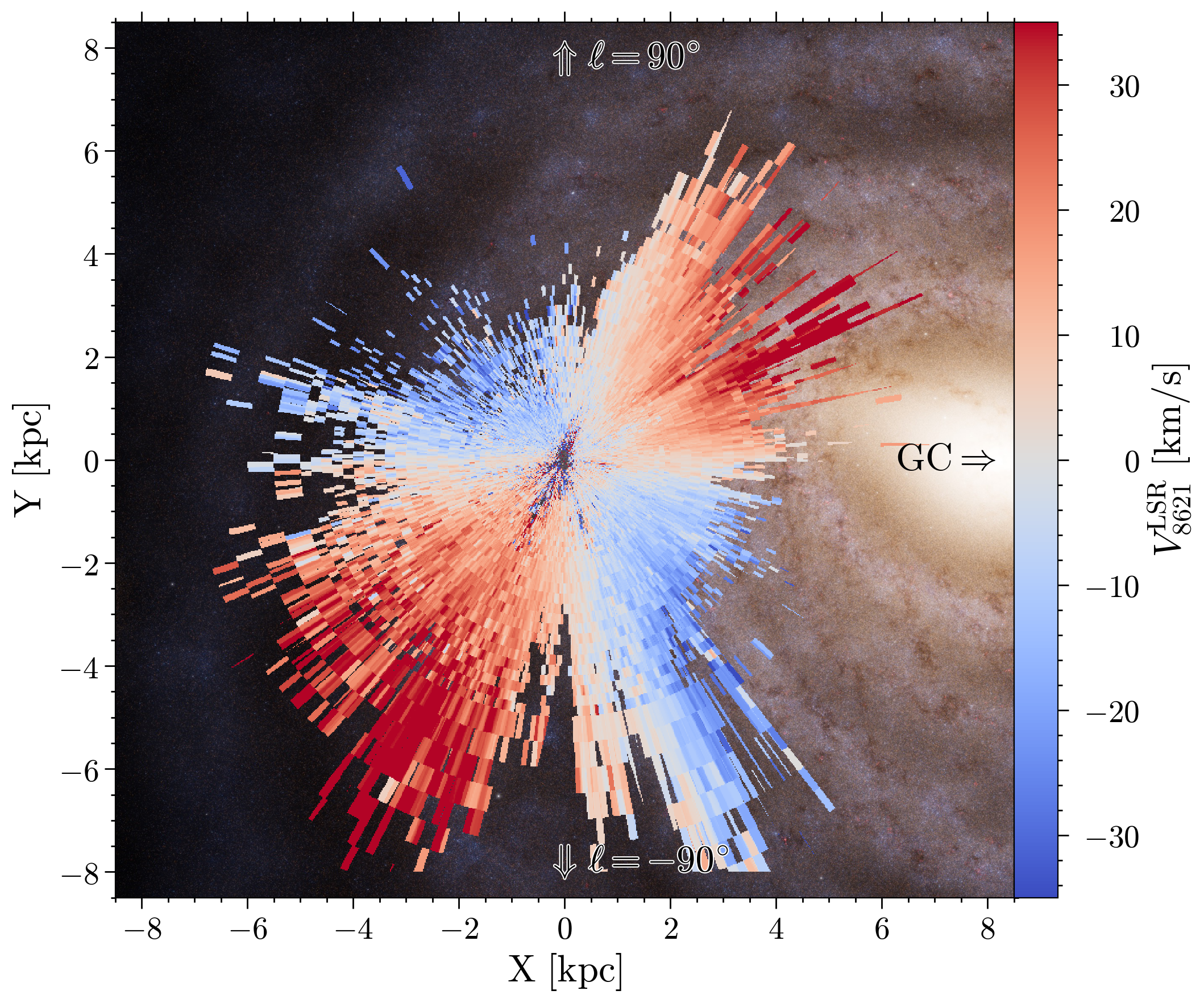}
\caption[Spatial distribution of the mean radial velocity of the DIB\,$\lambda$8621 carrier]{Spatial distribution of the mean radial velocity of the DIB\,$\lambda$8621 carrier, $V_{8621}^{\rm LSR}$, in the Galactic plane for lines of sight with $|Z| \leqslant 100$\,pc. The over-plotted Milky Way sketch was created by Stefan Payne-Wardenaar (ESA/Gaia/DPAC). This figure corresponds to Fig.~16.129 in the \gdr{4} on-line documentation.} 
\label{fig:vlsr-map}
\end{figure}

The \dibspec module measures the strength and other properties of two diffuse interstellar bands (DIBs) at 862.1 and 864.8\,nm (DIB\,$\lambda$8621 and DIB\,$\lambda$8648, respectively) in the stacked RVS spectra after subtraction of the stellar components. We demonstrate the quality of the \dibspec results through a kinematic analysis of the DIB\,$\lambda$8621 carrier. As an interstellar absorption feature, DIB\,$\lambda$8621 provides not only the band equivalent width, which is proportional to the column density of the carrier, but also its radial velocity. Adopting the rest-frame wavelength of 862.3141\,nm in vacuum derived by \citet{hz2024}, we calculate the radial velocity of the DIB\,$\lambda$8621 carrier in the local standard of rest, $V_{8621}^{\rm LSR}$. Figure~\ref{fig:vlsr-map} shows the distribution of the mean $V_{8621}^{\rm LSR}$ in the Galactic plane, using \dibspec results filtered by $|Z| \leqslant 100$\,pc, \linktoap{interstellar_medium_params}{flags8621} $\leqslant 2$, and stacked spectral $\rm S/N > 80$. The alternating changes in $V_{8621}^{\rm LSR}$ reflect the rotation of the DIB carrier around the Galactic centre. Although multiple velocity components may be superimposed along individual lines of sight, the overall distance-dependent trend of $V_{8621}^{\rm LSR}$ is still evident: the velocities are positive in the first and third Galactic quadrants and increase with distance, whereas they are negative in the second and fourth quadrants and decrease with distance.

\begin{figure}[ht!]
\centering
\includegraphics[width=8cm]{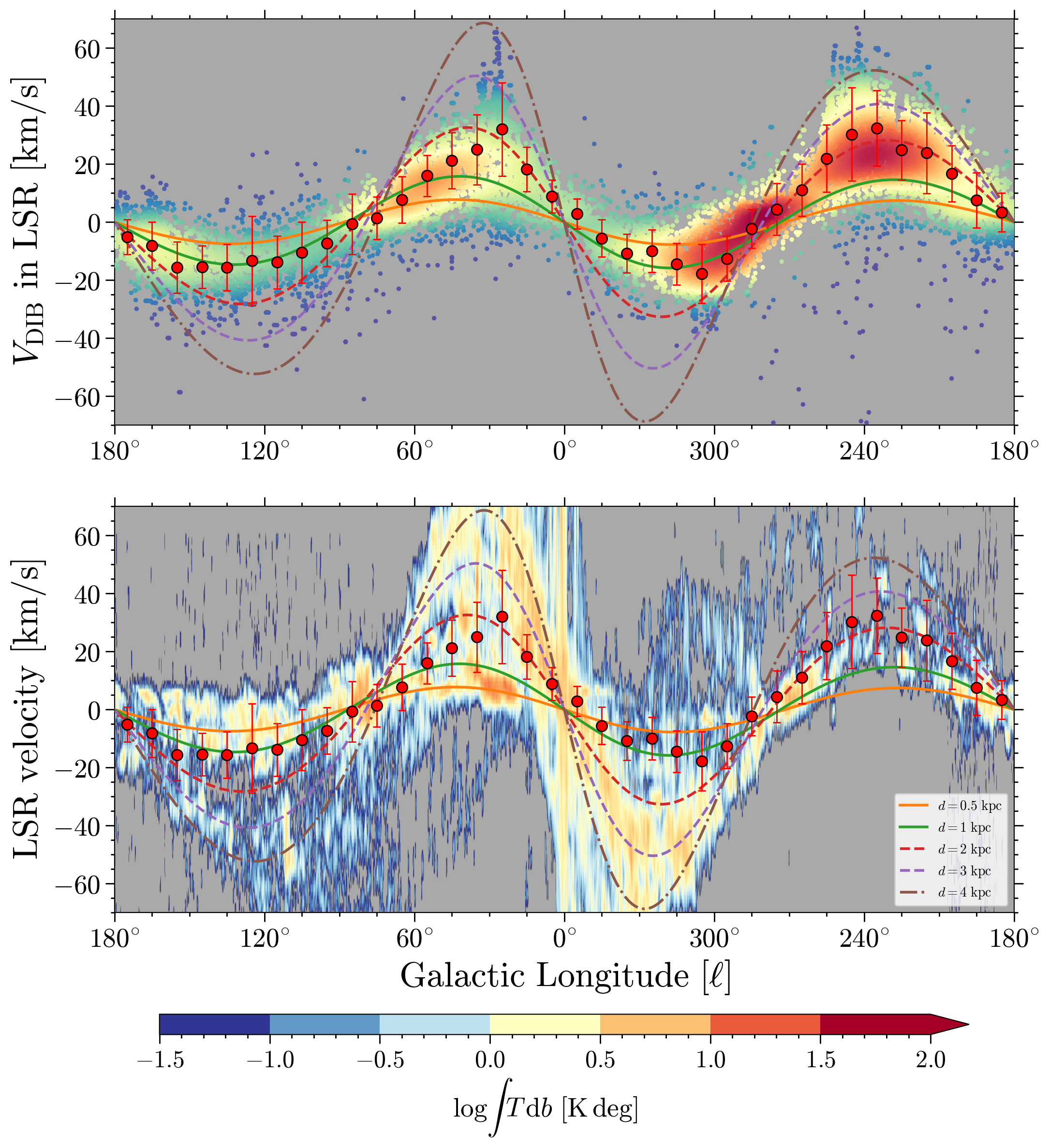}
\caption[Longitude--velocity diagram for DIB\,$\lambda$8621 and $^{12}\rm CO$]{Longitude--velocity diagram for DIB\,$\lambda$8621 and $^{12} \rm CO$. Upper panel: radial velocity of the DIB\,$\lambda$8621 carrier as a function of Galactic longitude. The points are coloured according to their number density. Red dots with error bars show the median $V_{8621}^{\rm LSR}$ calculated in longitude bins of $10^{\circ}$. The coloured curves are theoretical rotation curves computed using the rotation model of \citet{Reid2019} for different distances from the Sun. Lower panel: median $V_{8621}^{\rm LSR}$ overlaid on the longitude--velocity map of $^{12} \rm CO$ $J=(1-0)$ emission from \citet{Dame2001}. This figure corresponds to Fig.~16.130 in the \gdr{4} on-line documentation.} 
\label{fig:rc8621}
\end{figure}

The rotation of the DIB\,$\lambda$8621 carrier is more clearly seen in the longitude--velocity diagram shown in Fig.~\ref{fig:rc8621}, especially when compared with the $^{12} \rm CO$ velocity distribution of \citet{Dame2001}. The DIB\,$\lambda$8621 velocity curve is constructed from the mean $V_{8621}^{\rm LSR}$ for lines of sight with $|Z| \leqslant 100$\,pc, using Cartesian spatial bins with a distance step of 50~pc. Compared with previous results based on \gdr{3} and \citet{hz2024}, the plane-averaged velocity curve presented here shows less scatter and more pronounced velocity variations.

The distinct velocity components between $90^{\circ}$ and $\sim$240$^{\circ}$ in the $^{12} \rm CO$ diagram trace the Perseus arm. For DIB\,$\lambda$8621, an enhanced population of positive-velocity components is found between Galactic longitudes of about $180^{\circ}$ and $240^{\circ}$, with velocities reaching up to $\sim$40\,$\rm km\,s^{-1}$. Although the radial-velocity precision of the DIB measurements does not allow us to resolve a clearly distinct velocity component, this enhancement indicates that the \dibspec results capture DIB absorption associated with the Perseus arm and are consistent with the positive-velocity components seen in $^{12} \rm CO$. By contrast, no negative DIB velocity components reaching ${-}40\,\rm km\,s^{-1}$ are detected between $90^{\circ}$ and $180^{\circ}$, likely because of the lack of distant measurements along these lines of sight.

The limiting distance for DIB detection appears to depend on Galactic direction, as is also clearly visible in Fig.~\ref{fig:vlsr-map}: the detectable distance is significantly shorter between $90^{\circ}$ and $180^{\circ}$ and toward the Galactic-centre direction in the fourth quadrant than in other directions. The origin of this directional dependence remains unclear.
Examples for the quality assessment of the other \dibspec products can be found in
\linktosect{sec_cu8par_validation/ssec_cu8par_qa_apism.html\#ssec:cu8par_qa_ism_dibspec}{Sect.~16.4.10.2} in the on-line documentation.

\subsection{Validation of module results for stars}
\label{sec:module_stars}

%
%

\subsubsection{Validation of GSP-Phot products}
\label{sec:gspphot}

While there have been only minor changes to the \gspphot methods in comparison to \gdr3 \citep{DR3-DPACP-156}, the \bporrp instrument model that \gspphot relies upon for converting stellar model SEDs into \bporrp spectra has improved significantly from \gdr3 to \gdr4 \citep{DR4-DPACP-287}. The improvements in BP in particular benefited \gspphot's estimates of stellar metallicities, which were essentially useless in \gdr3. More detailed discussions of metallicity are included at the end of this section, in  \linktosect{sec_cu8par_validation/ssec_cu8par_qa_apxp.html\#ssec:cu8par_qa_apxp_gspphot}{Sect.~16.4.3.1} in the on-line documentation, and in particular in Sect.~\ref{sec:xval_Met}.

\begin{figure}
\begin{center}
\includegraphics[width=8cm]{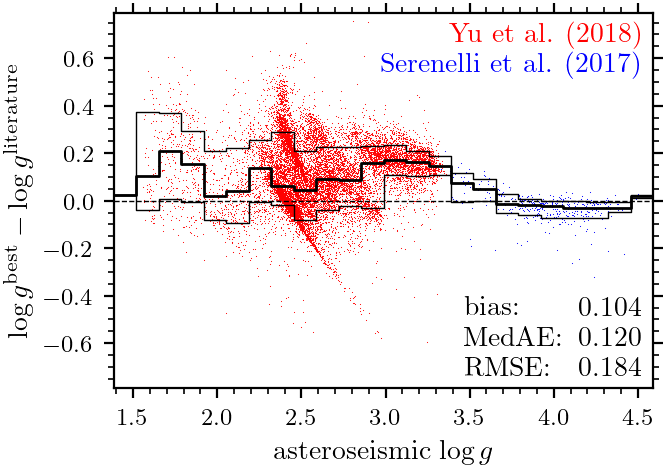}
\end{center}
\caption[Comparing \gspphot surface gravities to asteroseismology]{Comparison of \gspphot \logg\  estimates vs.\ asteroseismic values from \citet{2018ApJS..236...42Y} and \citet{2017ApJS..233...23S}. The step functions indicate the 16th, 50th and 84th percentiles of the differences as function of asteroseismic \logg. Note that \citet{DR3-DPACP-156} makes the same comparison (their Fig.~10) but the quoted error statistics are now half of what they were in \gdr3. This figure corresponds to Fig.~16.34 in the \gdr{4} on-line documentation.}
\label{fig:cu8par_apsis_gspphot_asteroseismic_logg}
\centering
\end{figure}

We illustrate the quality of \gspphot results with a comparison of surface gravities to asteroseismic measurements in \figref{fig:cu8par_apsis_gspphot_asteroseismic_logg}. Overall, there is a good agreement and the errors are reduced by a factor of two in comparison to \gdr3. For main-sequence stars ($\logg \gtrsim 3.5$), the discrepancies are below 0.1~dex. For giants, the discrepancies are generally larger but systematics stay below 0.3~dex for the vast majority of stars. Most likely, this is related to small misestimations of temperatures and extinction (which have a much larger impact on \bporrp spectra) which throw off the surface gravities.

\begin{figure}
\begin{center}
\includegraphics[width=7.9cm]{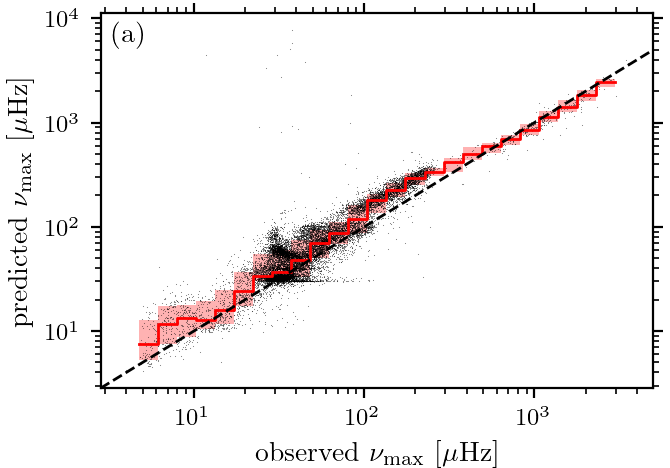}
\includegraphics[width=7.9cm]{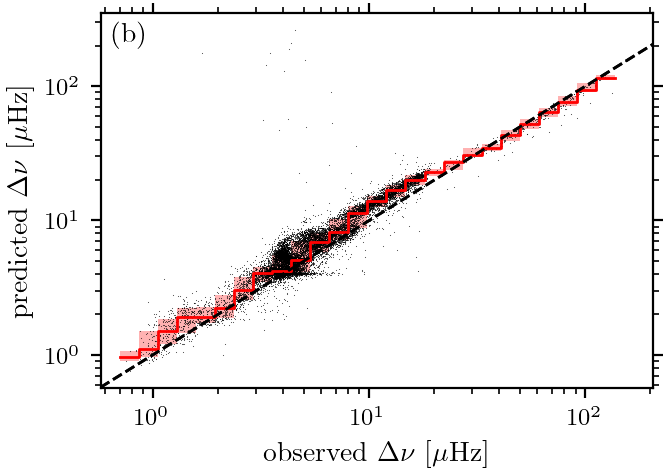}
\end{center}
\caption[Prediction of $\nu_{\rm max}$ and $\Delta\nu$ from \gspphot]{Comparison of predicted and observed $\nu_\textrm{max}$ (panel a) and $\Delta\nu$ (panel b) for Kepler stars from \citet{2017ApJS..233...23S} and \citet{2018ApJS..236...42Y}. Predictions use the standard scaling relations for solar-like oscillators and are based on \gspphot's temperatures, masses and radii. Solid lines show the median value in each bin and the shaded region shows the central 68\% confidence interval. This figure corresponds to Fig.~16.35 in the \gdr{4} on-line documentation.}
\label{fig:cu8par_apsis_gspphot_asteroseismic_predicting_frequencies}
\centering
\end{figure}

Since \gspphot also provides estimates of stellar radii and masses, we can ``invert'' this and use scaling relations for solar-like oscillators for predicting asteroseismic parameters (the large frequency separation $\Delta\nu$ and the frequency of maxiumum power $\nu_{\rm max}$). The comparison of predicted and measured frequencies is shown in \figref{fig:cu8par_apsis_gspphot_asteroseismic_predicting_frequencies}. The agreement is very good. As a practical application, \gspphot predictions of $\Delta\nu$ and $\nu_{\rm max}$ could thus be helpful as initial guesses in the analysis pipelines of asteroseismology missions such as TESS or PLATO. A further validation of stellar radii from \gspphot against ground-based interferometry is shown in \citet{DR4-DPACP-192}. 

\begin{figure*}
\begin{center}
\includegraphics[width=16cm]{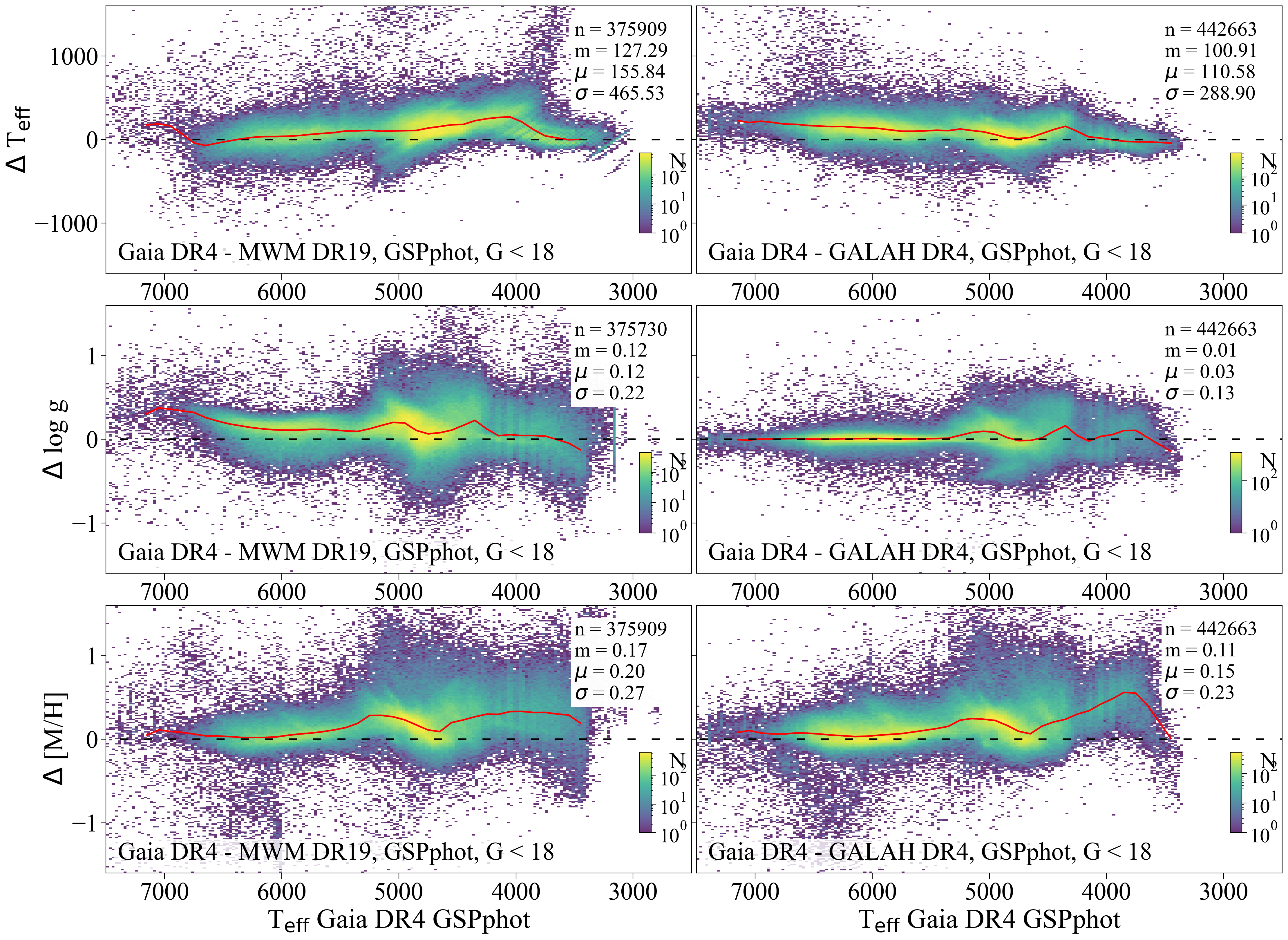}
\end{center}
\caption{Main atmospheric parameters from \gspphot compared to those from MWM DR19 and GALAH DR4 for stars that are brighter than $G$ = 18~mag. The units of \teff, \logg, and \mh\ and the corresponding differences and statistics are K, dex, and dex, respectively. The running median is denoted by a red line. The number of stars (n), the median difference (m), the average difference ($\mu$) and the scatter ($\sigma$) are shown in the figures.
}
\label{fig:gspphotcomp}
\centering
\end{figure*}

Figure~\ref{fig:gspphotcomp} shows our comparison of the \gspphot atmospheric parameters with those from MWM DR19 \citep[the Milky Way Mapper survey of SDSS,][]{Meszaros25} and GALAH DR4 \citep{GALAHDR4}. Stars fainter than $G$ = 18~mag are not used for this analysis. While the overall agreement is excellent, smaller systematic differences can be seen that are usually within the expected uncertainties. The overall median difference for \teff\ is 100~K, and 127~K for GALAH and MWM, respectively, while the agreement with GALAH DR4 is excellent for surface gravities, and slight systematics on the level of 0.1$-$0.2~dex can be seen for MWM. Metallicity shows discrepancies as a function of \teff\   for both survey comparisons. Although the agreement above 5500~K is generally very good, at lower temperatures (regardless of surface gravity) the median difference increases to about 0.2$-$0.4~dex depending on temperature.

Further validation of \gspphot products, including extinction, mass, radius, and distance can be found in Sect.~\ref{sec:xval} and in \linktosect{sec_cu8par_validation/ssec_cu8par_qa_apxp.html\#ssec:cu8par_qa_apxp_gspphot}{Sect.~16.4.3.1} in the on-line documentation.
We also point to the study of APs from \gspphot for close pairs of sources (within 1.5") presented in \citet[][their Sect.~14.3]{DR4-DPACP-215}. It is shown that in these cases the \gspphot APs should be filtered by the corrected flux excess factor \citep{EDR3-DPACP-117,DR4-DPACP-281} to avoid spurious results caused by contamination from neighbouring stars.

%
%

\subsubsection{Validation of GSP-Spec products}
\label{sec:gspspec}

\gspspec\ is the module of the Apsis pipeline devoted to the spectroscopic determination of atmospheric parameters and chemical abundances from RVS spectra \citep{DR4-DPACP-265}. For \gdr{4}, it characterised the atmospheres of more than 35 million \gaia\ sources, which implies an increase by a factor of $\sim$6 compared to those published in the previous release. \gspspec\ provides up to three estimations for the atmospheric parameters -- uncalibrated and calibrated values for the main algorithm trained on synthetic spectra, and results from the complementary algorithm based on a neural network approach trained on observed spectra -- and up to two estimations for the abundances (uncalibrated and calibrated values from the main algorithm), see \citet{LL:PAP-002} for details on the calibrations and the performance of these alternatives. In both cases, the calibrated values are strongly recommended.
As reported in the \gdr{4} known issues web page\footnote{\label{foot:ki}\url{https://www.cosmos.esa.int/web/gaia/dr4-known-issues}}, all the calibrated \alphafe\ and chemical abundances values whose uncalibrated counterparts have assigned NaN values, should be discarded, as they are not reliable.

\begin{figure*}
    \centering
    \includegraphics[width=\textwidth]{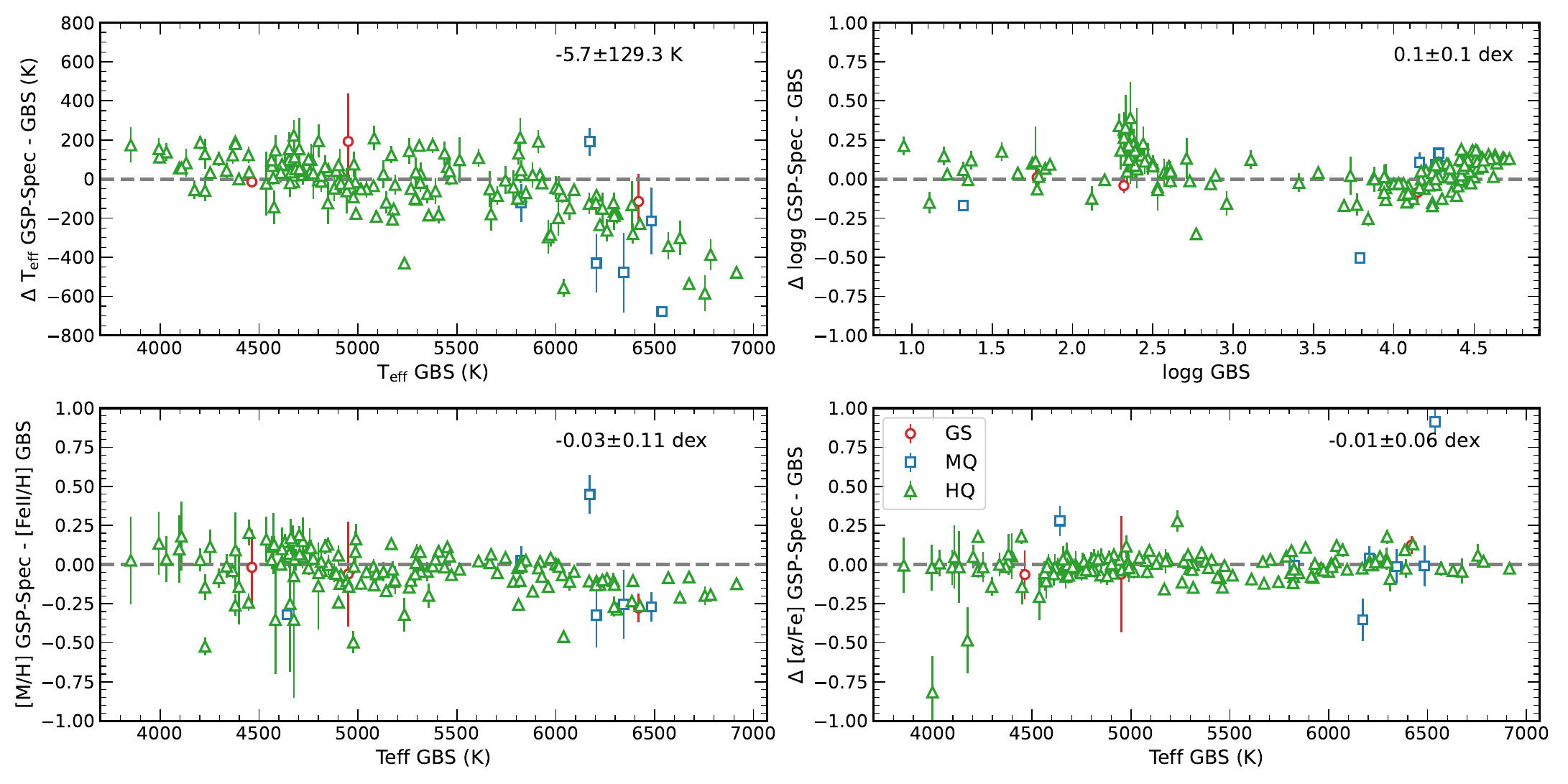}
    \caption{Differences of the \gspspec\ calibrated \teff, \logg, \mh, and \alphafe\ values with respect to those from the GBS sample for stars in common. The \gspspec\ \textit{General Sample}, \textit{Medium-Quality} sample and \textit{High-Quality} sample are shown as red circles, blue squares and green triangles, respectively. The median of the difference and the MAD are indicated in the upper right corner of each panel.}
    \label{fig_ap_gbs}
\end{figure*}

The set of \gaia\ FGK Benchmark Stars \citep[GBS, ][]{2015A&A...582A..49H} comprises bright stars aimed to be used as a reference for spectroscopic surveys such as \gaia\ RVS. This catalogue contains estimations of \teff\ and \logg\ derived from fundamental relations, as well as chemical abundances -- including global metallicity and \alphafe\ -- derived from high-quality, high-S/N ground-based spectra.
To validate the \gspspec\ output, we cross-matched the third data release of the GBS \citep{GBS_ap, GBS_abund, 2026A&A...713A.219V} with the full \gspspec\ sample from \gdr{4}. This yielded 150 sources in common, of which 140 satisfy the high-quality (HQ) parameterisation criteria defined in Appendix C of \citet{DR4-DPACP-265}, seven are classified as medium-quality (MQ) sources, and the remaining three belong to the General Sample (GS).
The atmospheric parameters of those GBS-\gspspec\ stars are compared in Fig.~\ref{fig_ap_gbs}, using the calibrated \gspspec values.

In terms of \teff, there is a significant deviation for stars hotter than 6000 K, with \gspspec\ estimations $\sim$500~K cooler than those of the GBS. A similar bias was already observed in \gdr{3} \citep[see Fig.~11 in][]{DR3-DPACP-186}. 
Its implications for the use of abundances have been accounted for in the definitions of the \textit{XUpLim} and \textit{XUncer} flags provided in the \linktoap{ap_rvs}{flags_gspspec} field in the \aprvs\ table \citep[see also Sect. 8.7 in][]{DR3-DPACP-186}, which incorporate a safe range in \teff. On the contrary, for sources with \teff\ $< 6000$~K the bias is almost negligible while the dispersion is $\sim$100~K.

Regarding \logg, \mh\ and \alphafe, we find a small bias with no trends with the GBS parameters. More precisely, this bias is of the same order of magnitude as the median absolute deviation (MAD), as indicated in each panel of Fig.~\ref{fig_ap_gbs}. Such negligible biases demonstrate that \gspspec\ is able to provide accurate atmospheric parameters consistent with those extracted from fundamental relations.

\begin{figure*}
    \centering
    \includegraphics[width=\textwidth]{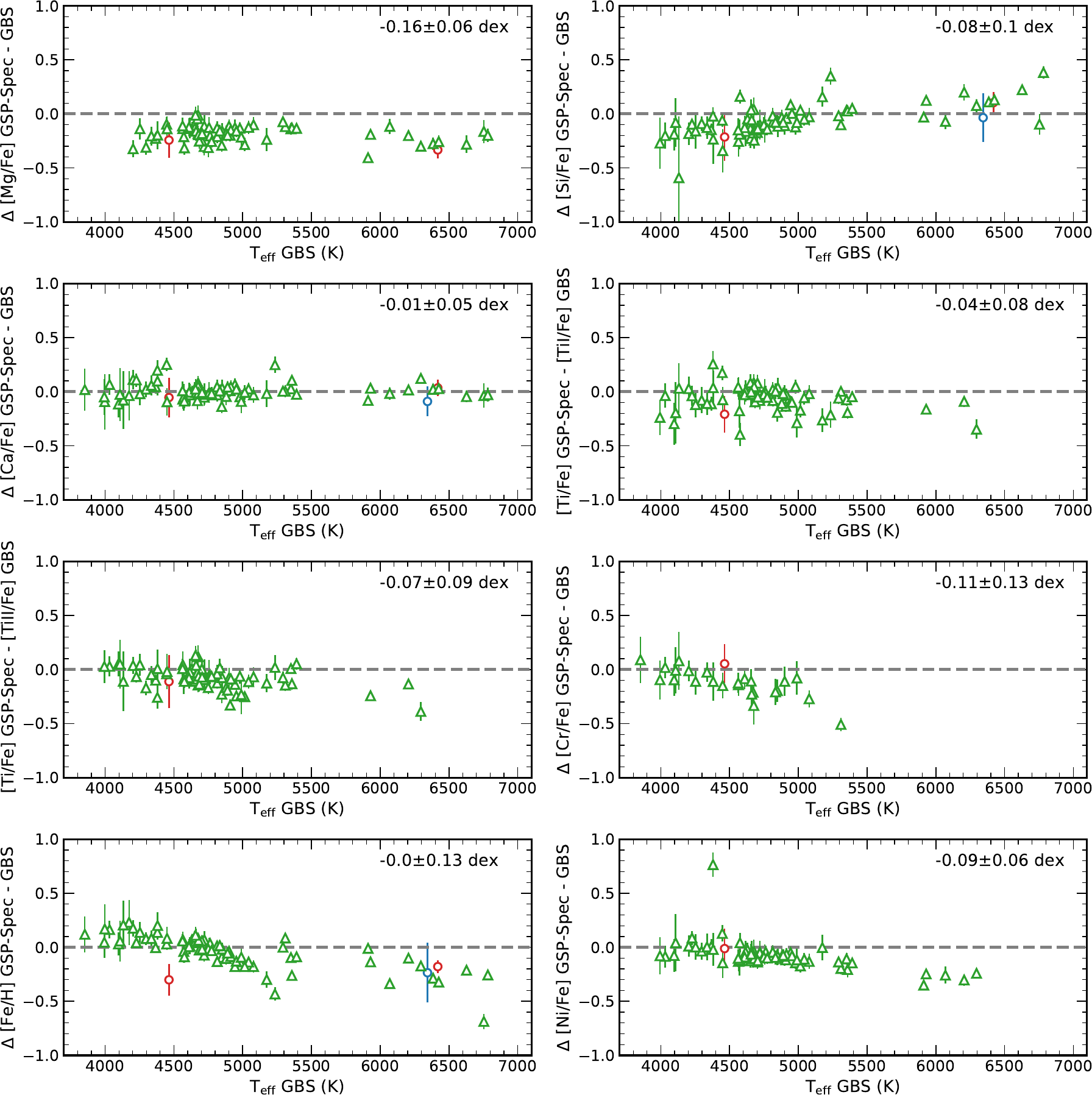}
    \caption{Same as Fig.~\ref{fig_ap_gbs} but for the chemical abundance comparison between \gspspec\ (using the calibrated values) and the GBS.}
    \label{fig_apchem_gbs}
\end{figure*}

The validation of \gspspec\ calibrated chemical abundances is shown in Fig.~\ref{fig_apchem_gbs}, where their differences with respect to GBS estimates are represented as a function of \teff(GBS). We note that this comparison was possible only for Mg, Si, Ca, Ti (using the GBS Ti~I and Ti~II values separately), Cr, Fe, and Ni, since no common stars were found for the remaining elements.  For all the chemical elements represented in Fig.~\ref{fig_apchem_gbs}, we observe a small bias of $\sim$0.1 to 0.2~dex with respect to GBS abundances. In some cases, like for [Si/Fe] and [Fe/H], there is a mild gradient with \teff\ that becomes more pronounced in the hot regimes. In contrast, the bias in [Mg/Fe] shows no variation with \teff, but constitutes the largest offset ($-$0.16 dex) among all the elements analysed. However, such discrepancy is consistent with the overestimation of 0.10 to 0.15~dex reported by \cite{GBS_abund} for solar-type stars.

Although the sample is small, the validation using GBS proves that \gspspec\ can provide accurate and precise chemistry for several elements, consistent with that obtained from higher resolution spectroscopy.
More validation tests using GALAH DR4 \citep{GALAHDR4} and Milky Way Mapper DR19 \citep{Meszaros25} data as reference can be found in Appendix B of \citet{DR4-DPACP-265}, and in the on-line documentation (in \linktosect{sec_cu8par_validation/ssec_cu8par_qa_aprvs.html\#ssec:cu8par_qa_aprvs_gspspec}{Sect.~16.4.4.1} for atmospheric parameters, and in \linktosect{sec_cu8par_validation/ssec_cu8par_qa_apchem.html\#ssec:cu8par_qa_apchem_gspspec}{Sect.~16.4.9} for chemical abundances).
Quality assessment for the \gspspec products derived from the epoch RVS spectra for a subset of variable stars is covered in \linktosect{sec_cu8par_validation/ssec_cu8par_qa_apepoch.html\#ssec:cu8par_qa_apepoch_gspspec}{Sect.~16.4.8.2} in the on-line documentation.
Cross-validation tests with \gspphot\ results are presented in Sect.~\ref{sec:xval_XPRVS}.

%
%

\subsubsection{Validation of FLAME products}
\label{sec:flame}

The \flame module \citep{DR4-DPACP-238} produces stellar radius, luminosity, mass, age, evolution stage, and radial velocity correction due to gravitational redshift. There are two flavours of results; the first in the \apxp\ table alongside some of the \gspphot parameters that were used as input for \flame, the second in the \aprvs\ table alongside the \gspspec parameters. A preliminary version of the calibrated \gspspec\ parameters were used to produce the \flame results in this table. In addition to the above-mentioned parameters, in \gdr{4} we also publish properties derived from stellar evolution models (luminosity, \teff, \mh, and \logg).
The main differences with respect to \gdr{3} concern the model-based inference; an updated optimisation method has been used based on \citet{2020A&A...642A..88L} and the narrow solar-like metallicity prior has been removed.
In this section we demonstrate the feasibility of the model-based results by exploiting a new catalogue of wide binary systems from \cite{DR4-DPACP-207} and by comparing the mass and age with those from \cite{2023A&A...676C...6Q}.
Complementary validation is available in the on-line documentation in \linktosect{sec_cu8par_validation/ssec_cu8par_qa_apxp.html\#ssec:cu8par_qa_apxp_flame}{Sect.~16.4.3.2} concerning the XP-based results and in \linktosect{sec_cu8par_validation/ssec_cu8par_qa_aprvs.html\#ssec:cu8par_qa_aprvs_flame}{Sect.~16.4.4.2} for the RVS-based results.

Wide binary systems are very useful to use as scientific validation sources to test specific parameters because we assume that the two components of the system were formed from the same molecular cloud on a similar timescale. We therefore expect the metallicities and ages of the two components to be in statistical agreement with each other.
In this context, we exploit the new catalogue of \cite{DR4-DPACP-207} who have identified several hundred thousand new wide binaries, and we cross-match the catalogue with the results from \flame in both the \apxp\ and \aprvs\ tables.

We selected sources for which both components have a mass range between 0.8 and 1.5~\msol. Stars with masses less than 0.8~\msol\ will likely have imprecise APs due to the slowly evolving surface properties (inability to constrain the age), while stars with masses larger than 1.5~\msol\ will have ages on the order of less than approximately 1~Ga\footnote{The unit Ga is used synonymously with Gyr.}. In addition, we selected sources for which the absolute uncertainty in age is less than 4~Ga, and we limited the sample to brighter sources with $G<15$ for which the stellar parameters should be of higher quality. We obtained a total of 24\,808 and 9881 matches for the results in the \apxp\ and \aprvs\ tables, respectively.

\begin{figure*}
    \centering
    \includegraphics[width=0.9\linewidth]{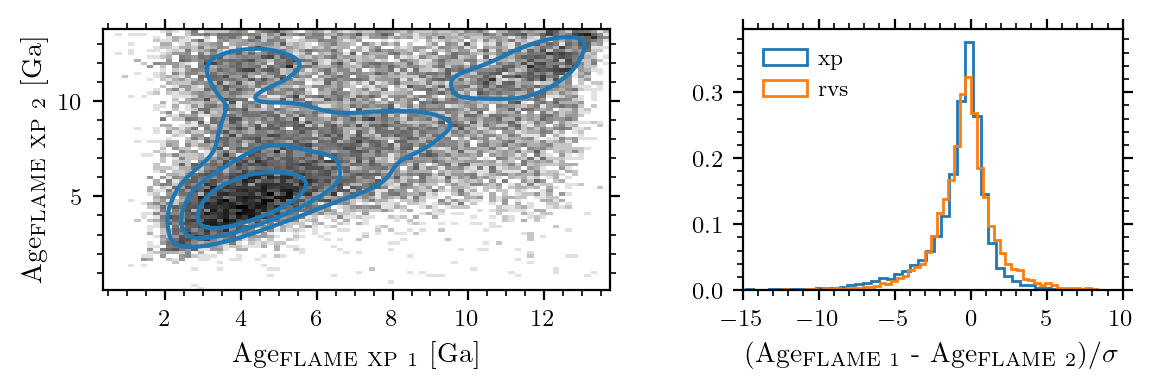}
    \caption{Comparison of ages from the FLAME module in wide binary systems. (a) Age -- age plot using the results from the \apxp\ table, (b) histograms illustrating differences  between the ages of the two components in units of uncertainty $\sigma$ for \apxp\ (blue) and \aprvs\ (orange) results.}
    \label{fig:widebinaries_flame}
\end{figure*}

\figref{fig:widebinaries_flame} (left panel) shows the comparison of age between the two components of the wide binary systems for the sources taken from \apxp. One can see a higher density of sources along the one-to-one line, more specifically around 2 to 4~Ga and around 11 to 12~Ga. Overplot is a kernel density estimate corresponding to 50\%, 80\% and 90\% of sources. One can see a broad agreement in many of the ages, except for an over-density close to (4, 11) Ga. This is likely due to the secondary source being of lower quality and thus returning an age that is too old.
To consider these results in terms of the uncertainties in the ages, \figref{fig:widebinaries_flame} (right panel) shows the absolute differences of the two ages scaled by the published uncertainties, where we take the uncertainty $\sigma$ as being half of the difference between the upper and lower confidence levels.
The median offset between the ages of both components is $-$0.39~$\sigma$, and we find 66\% and 87\% of the sample within 1~$\sigma$ and 3~$\sigma$ of the median, respectively, representing a satisfactory statistical agreement. However, we would expect 99\% instead of 87\%  for the 3-$\sigma$ interval, which indicates that the age uncertainties may be underestimated, or that systematic errors are present and unaccounted for.
\figref{fig:widebinaries_flame} (right panel) also shows the differences in ages for the results from the \aprvs\ table, with the median difference at $-$0.32~$\sigma$ and the 1-$\sigma$ and 3-$\sigma$ agreement for 59\% and 89\% of the sample, respectively.

\begin{figure*}
    \centering
    \includegraphics[width=0.9\linewidth]{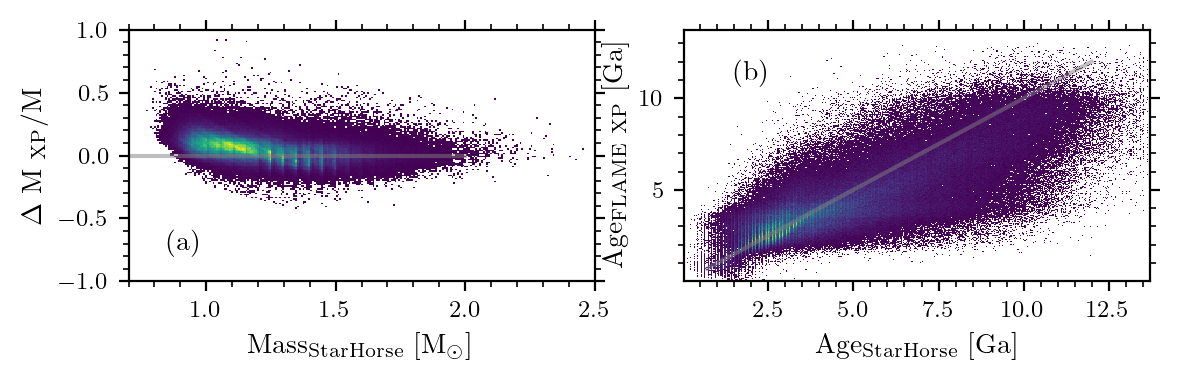}
    \caption{Comparison of mass (a) and age (b) with StarHorse using the \flame parameters from the \apxp\ table (767\,795 sources). $\Delta M$ is the difference in mass (\flame minus StarHorse). The colour scale indicates density of sources.}
    \label{fig:starhorse_flame_xp}
\end{figure*}

For further validation, we compare both the mass and age with a large external catalogue.
We cross-matched 1 million sources from the RVS-based catalogue of \cite[][hereafter StarHorse]{2023A&A...676C...6Q} with the \flame\ results in \gdr{4}. Without imposing any criteria on the selection,
Figure~\ref{fig:starhorse_flame_xp} shows the comparison of the masses and ages.
On the left panel we show the relative difference in mass as a function of the mass from the external catalogue for the 767\,795 matching sources.
Below 1.2~\msol\ there is a slight trend in the mass differences.
The overall median relative difference is 6~\% across the full range with a MAD of 6~\%.
On the right panel we show a comparison of the absolute ages. There is a clear correlation
between both age determinations, and the median difference in absolute age is $-$0.3 $\pm$1.0~Ga.
The relatively consistent results are not surprising, because the median differences in the
input parameters are 25~K in \teff, +0.06~dex in \mh, and $-$0.01~dex in \logg. With such similar input data, we should expect to retrieve similar masses and ages, see discussion in \citet{DR4-DPACP-238}.

\begin{figure*}
    \centering
    \includegraphics[width=0.9\linewidth]{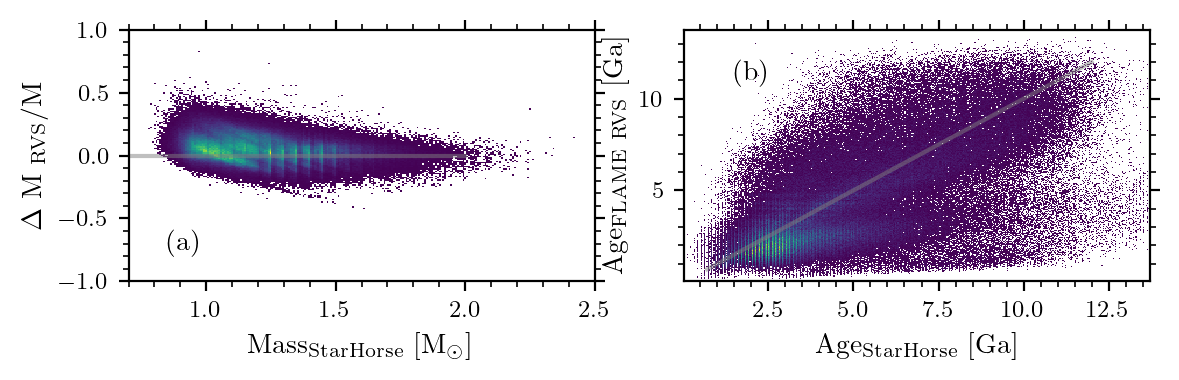}
    \caption{Same as Fig.~\ref{fig:starhorse_flame_xp}, but using the \flame parameters from the \aprvs\ table (631\,844 sources).}
    \label{fig:starhorse_flame_rvs}
\end{figure*}

Figure~\ref{fig:starhorse_flame_rvs} is similar to Fig.~\ref{fig:starhorse_flame_xp} but using the \flame mass and age from the \aprvs\ table. The overall agreement of the 631\,871 matching sources between two catalogues is slightly degraded, with the relative mass differences being 7 $\pm$7~\%, and the absolute age difference being $-$0.6 $\pm$1.3~Ga.
A large fraction of the \flame ages seem to be younger than the StarHorse ones.
These differences are not surprising because the agreement in input data is not as good as the \gspphot agreement, with the median differences in the calibrated values being
$-$125~K in \teff, 0.06~dex in \mh, and $-$0.05~dex in \logg.
If we filter the sources on the \textit{High-Quality} \gspspec sample \citep[66\%,][]{DR4-DPACP-265}, we obtain a slightly better agreement of 6 $\pm$7~\%.
As shown in \cite{DR4-DPACP-238}, some of these differences can be attributed to the different input data, notably the distance and extinction which impact the luminosity, but also the input spectroscopic parameters and in this case the \teff. All of these will impact the final derived masses and therefore ages.

%
%

\subsubsection{Validation of ESP-HS products}
\label{sec:esphs}

Besides the new instrument model used to construct the synthetic spectra libraries, there are three major differences concerning the \esphs module relative to the \gdr{3} results. For \gdr{4}, parallaxes and evolutionary tracks were used in an attempt to better constrain the surface gravity in the \bporrp-only mode. In addition, the module also derived the metallicity, as well as the total-to-selective extinction ratio \rzero. Our internal validation shows that the processing mode involving both \bporrp and RVS spectra still provides more accurate results than the \bporrp-only mode. This can be explained by the fact that, in the former mode, the sources are brighter than $G=14$ and that fitting the hydrogen Paschen-line profiles at medium resolving power allows to better constrain the surface gravity. Among the astrophysical parameters of hot stars, the metallicity (i.e. \feh, which is the parameter that varies in the synthetic spectra) is the least well constrained. Therefore, the module did not explore the complete range of available \feh\ values and fixed the initial value to the solar abundance. The results show that \feh\ is less well constrained at $\teff > 9000~\mathrm{K}$ and becomes progressively less informative towards higher temperatures. The other astrophysical parameters were found to be less reliable above 30\,000~K. In this temperature regime, \teff\ is underestimated with differences that increase with the temperature, while the surface gravity is overestimated by 0.15~dex compared to \citet{2022A&A...665A.150H}. On the other hand, the comparisons performed for stars in clusters using PARSEC isochrones tend to indicate an underestimate of \logg. An overview of the AP residuals relative to external validation data and open cluster Kiel diagrams can be found in \linktosect{sec_cu8par_validation/ssec_cu8par_qa_aphot.html}{Sect.~16.4.5} in the on-line documentation.

\begin{figure}
\begin{center}
\includegraphics[scale=1.4]{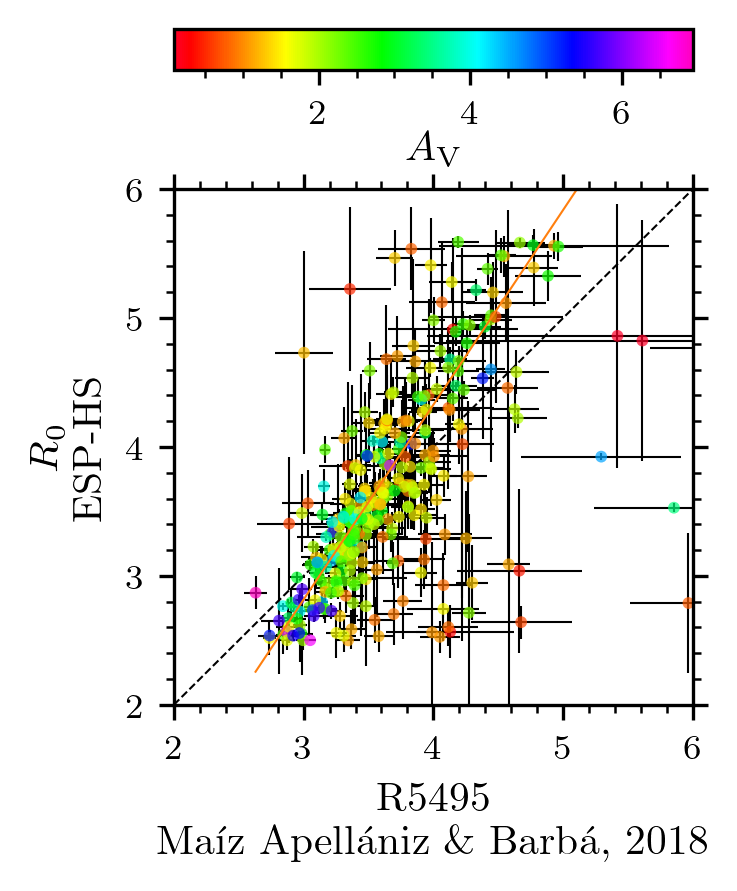}
\end {center}
\caption[Comparison of \esphs total-to-selective extinction ratio to published estimates]{Comparison of \rzero\ with $R_\mathrm{5545}$ derived by \citet{2018A&A...613A...9M}. The colour code follows the extinction estimate published by the same authors. A linear fit was performed using the RANSAC algorithm (orange line). The identity relation is shown by the dashed black line. No filtering is applied. This figure corresponds to Fig.~16.91 in the \gdr{4} on-line documentation.}
\label{fig:cu8par_apsis_esphs_rzero_id_mab}
\end{figure}

Instead of assuming a value fixed at \rzero=3.1, as was the case in \gdr{3}, the module tried to estimate the total-to-selective extinction ratio from the fitting of the \gaia data. As expected, comparisons with published values show that its determination becomes gradually better constrained at higher extinction, when \azero $ > 0.5$. These comparisons also show that the \rzero\ value presents the systematics shown in Fig.~\ref{fig:cu8par_apsis_esphs_rzero_id_mab}, where the values obtained for O-type stars are compared with the measurements of \citet{2018A&A...613A...9M}. We think that these systematics may be linked to the different extinction functions adopted as well as their normalisation, and to the fact that only the 360 to 1000~nm wavelength domain was used by \esphs to derive \rzero.

\begin{figure*}
\begin{minipage}{0.48\textwidth}
\centering
\includegraphics[width=\linewidth]{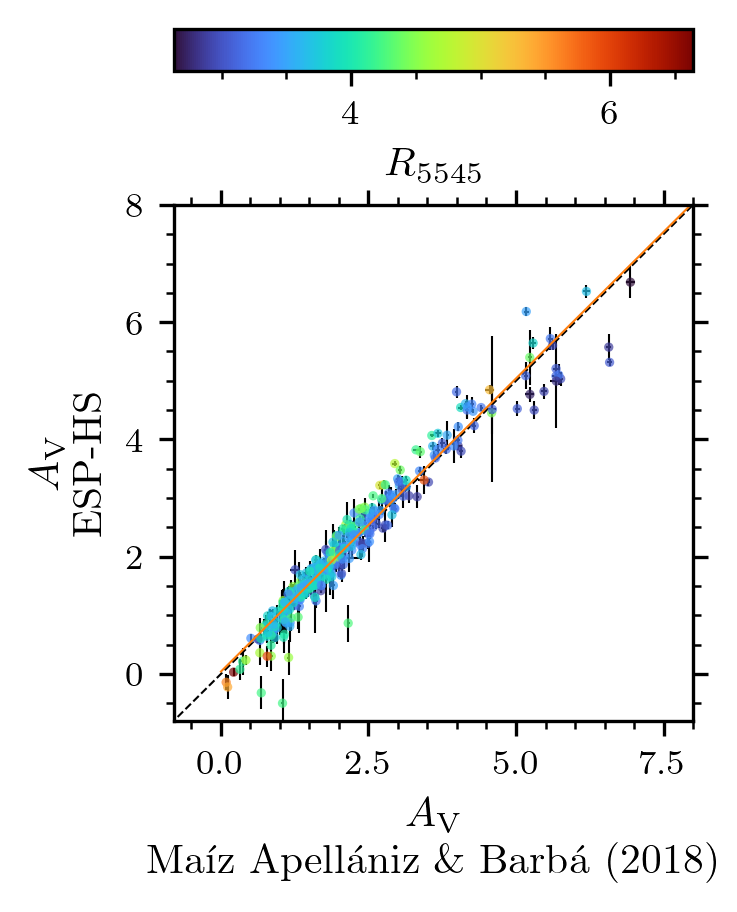}
\end{minipage}
\hfill
\centering
\begin{minipage}{0.48\textwidth}
\centering
\includegraphics[width=\linewidth]{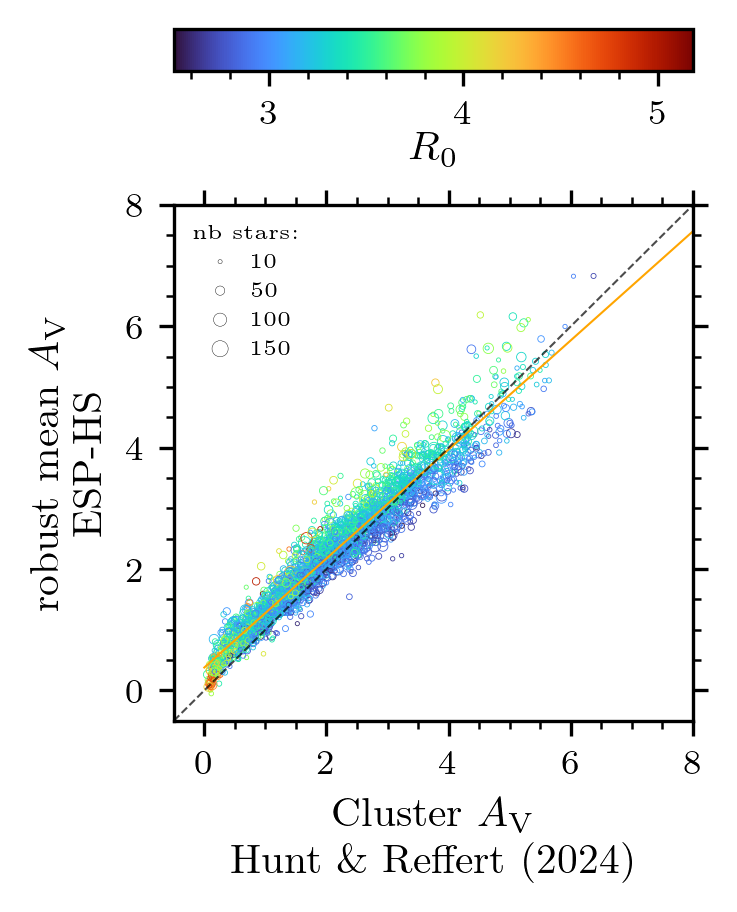}
\end{minipage}
\caption[\esphs interstellar extinction compared to cluster values and published estimates]{Left panel: \esphs measurements are compared to those obtained by \citet{2018A&A...613A...9M}. The colour coding follows the total-to-selective extinction ratio derived by the authors. Right panel: The mean interstellar extinction derived by \esphs towards various open clusters is compared to the one published in \cite{2024A&A...686A..42H}. The size of the disk depends on the number of cluster members included, while the colour follows the mean \rzero\ determined by \esphs. In both panels, the identity relation is represented by the dashed black line. A linear fit through the data is shown by the orange line. This figure corresponds to Fig.~16.94 in the \gdr{4} on-line documentation.}
\label{fig:cu8par_apsis_esphs_is}
\end{figure*}

The left panel of Fig.~\ref{fig:cu8par_apsis_esphs_is} shows how the \av\ extinction compares with the value derived by \citet{2018A&A...613A...9M}. The agreement presents a weaker dependence on $R_\mathrm{5545}$ than reported for \gdr{3} in \citet[][their Fig.~6]{2024ees..conf...59F}. In the right panel of Fig.~\ref{fig:cu8par_apsis_esphs_is}, we compare the mean cluster values derived by \esphs with those published by \citet{2024A&A...686A..42H}. A fair agreement is obtained between both estimates, but with a dependence on \rzero, in the sense that higher total-to-selective extinction ratios correspond to larger \esphs \av\ values.

%
%
\subsubsection{Validation of ESP-CS products}
\label{sec:espcs}

The \espcs module characterises chromospheric activity in cool stars and derives astrophysical parameters for young, mass-accreting pre-main-sequence stars. It operates on two complementary \gaia datasets. From RVS spectra, \espcs measures the excess emission in the Ca~{\sc ii} infrared triplet (IRT), providing diagnostics of chromospheric activity and, in young stars, accretion-related emission. From \bporrp spectrophotometry, it infers photospheric and accretion parameters of T~Tauri stars using a model of magnetospheric accretion.
A detailed description including selection criteria is given in \linktosect{sec_cu8par_apsis/ssec_cu8par_apsis_espcs.html\#SSS6}{Sect.~16.3.8.6} in the on-line documentation. 
The validation presented here focuses primarily on the RVS activity diagnostics (see also \linktosect{sec_cu8par_validation/ssec_cu8par_qa_apemission.html\#ssec:cu8par_qa_apemission_espcs}{Sect.~16.4.6.2} in the on-line documentation), while a more extensive assessment of the \bporrp results for mass-accreting stars can be found in \citet{DR4-DPACP-278}.

\paragraph{Chromospheric activity indices.}

The RVS analysis provides the excess equivalent width, $\Delta W$, and the corresponding bolometric-normalised excess flux, $R'_{\rm IRT}$, for each of the three Ca~{\sc ii} IRT components, together with combined indices and their uncertainties. These quantities are derived by subtracting a synthetic photospheric reference spectrum from the observed spectrum and integrating the residual emission in the line cores. The combined indices provide an overall measure of chromospheric activity, while the individual components allow the relative strengths of the triplet lines to be investigated.

The validation encompasses approximately $4.0\times10^6$ sources with RVS activity measurements. The distributions are plausible and show the expected dependence on the S/N of the RVS spectra. The absolute and relative uncertainties increase towards lower S/N, whereas the indices themselves show no significant systematic dependence on S/N. Approximately 84\% of the sources have relative uncertainties below unity for the combined activity index. Larger relative uncertainties occur primarily for low-S/N spectra and for sources with weak excess emission, where the measured index approaches zero.

A comparison with the \gdr{3} activity indices \citep{DR3-DPACP-175} shows that the measurements remain well correlated despite changes in the definitions of the indices and in the adopted photospheric reference spectra. For $\Delta W$, the weighted linear correlation coefficients range from 0.72 to 0.83, depending on the stellar parameters used to construct the reference spectrum. The corresponding coefficients for $R'_{\rm IRT}$ range from 0.53 to 0.75. These results support the continuity of the activity diagnostics between the two releases, although the differences in their definitions prevent a direct numerical comparison.

\begin{figure*}
    \centering
        \includegraphics[width=0.8\textwidth]{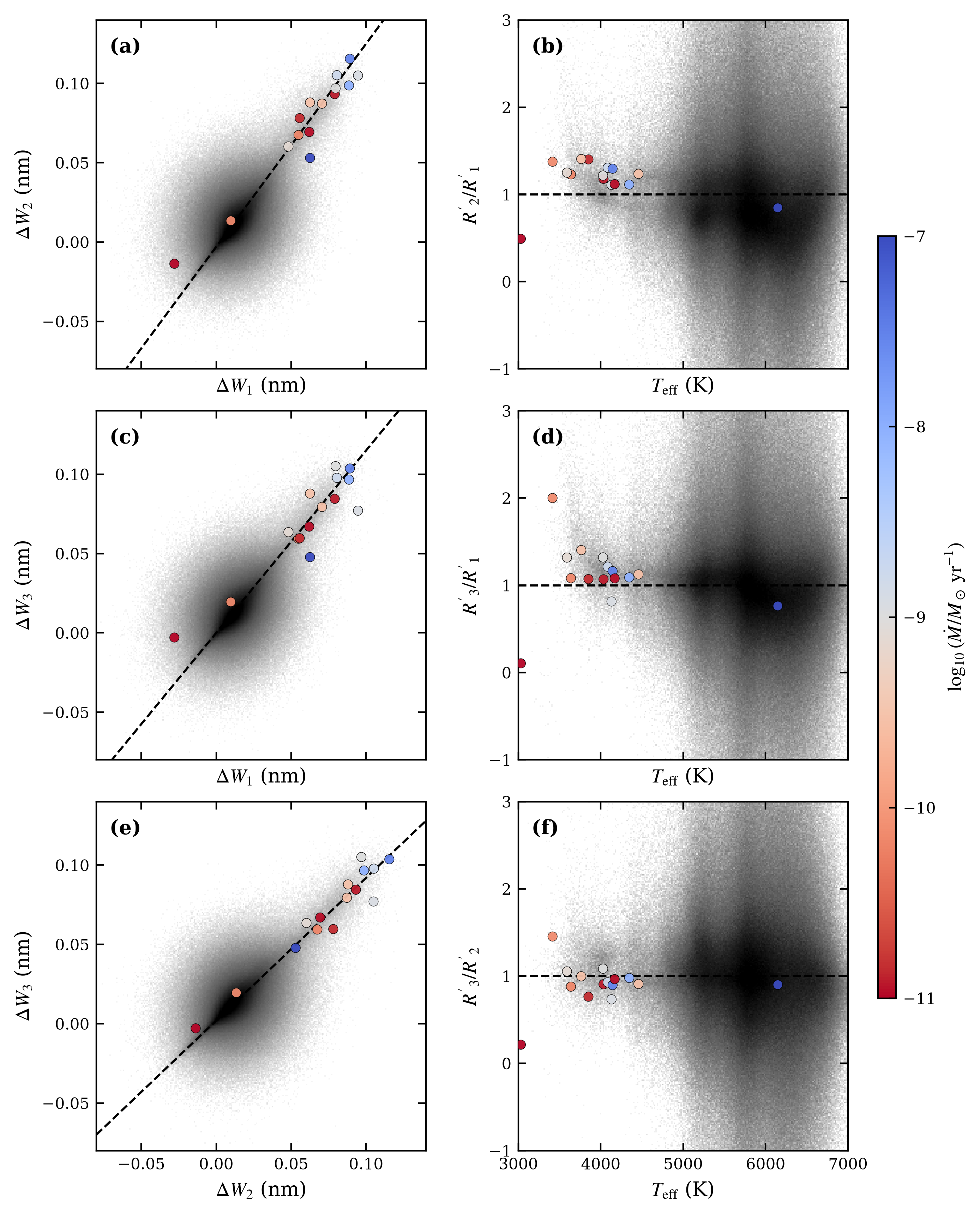} 
    \caption{
    Internal consistency of the \espcs\ Ca~{\sc ii} infrared-triplet activity measurements. The three rows compare the T2/T1 (a, b), T3/T1 (c, d), and T3/T2 (e, f) components, respectively. \textit{Left:} Relationships between the excess equivalent widths, $\Delta W$, of the individual triplet components. \textit{Right:} Ratios of the corresponding bolometric-normalised excess fluxes, $R'_{\rm IRT}$, as a function of effective temperature. The grey-scale density distributions represent the full RVS sample, while coloured symbols identify known mass-accreting stars from \citet[][CASPAR]{Betti2023} and \citet{Manara2023}, colour-coded according to their mass-accretion rates. The dashed lines indicate the reference relationships traced by the main stellar population.
    }
    \label{fig:espcs_triplet}
\end{figure*}

The availability of separate measurements for the three Ca~{\sc ii} IRT components in \gdr{4} also allows their mutual consistency to be examined. Here, the components at 849.8~nm, 854.2~nm, and 866.2~nm are referred to as T1, T2, and T3, repectively. Figure~\ref{fig:espcs_triplet} shows the relationships between the excess equivalent widths of the individual lines and the corresponding excess-flux ratios as a function of effective temperature. The bulk of the stellar population follows well-defined relationships between the triplet components, indicating that the measurements are mutually consistent. Known mass-accreting stars preferentially populate the high-emission tails of these distributions, as expected from their enhanced Ca~{\sc ii} emission.

The ratios of the individual line excess fluxes show no compelling evidence for systematic departures from the relationships traced by the main stellar population. Although some deviations are apparent among strongly emitting sources, their significance is limited by measurement uncertainties and by the sensitivity of the continuum-flux calibration to the adopted effective temperature, particularly for the coolest stars. The behaviour of the individual components therefore supports the physical consistency of the activity measurements, without establishing significant departures from local thermodynamic equilibrium.

\paragraph{External validation of the activity diagnostics.}

\begin{figure*}
    \centering
        \includegraphics[width=0.4\textwidth,trim = 0 0 0 17,clip]{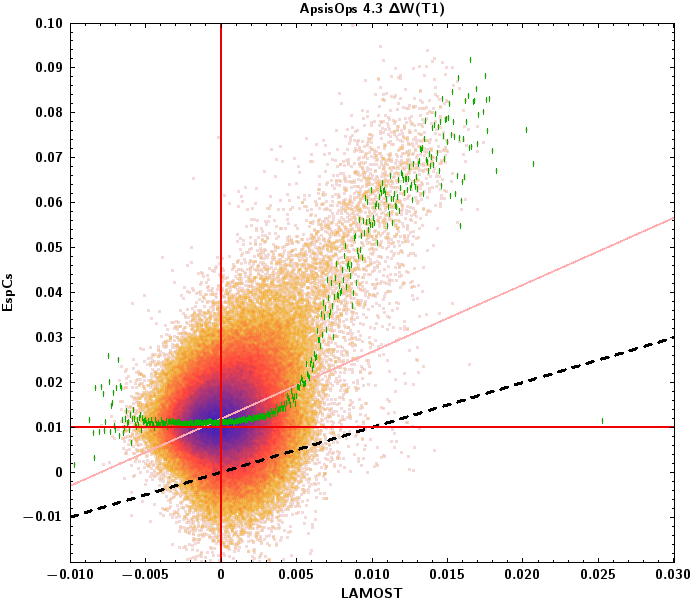}
        \includegraphics[width=0.4\textwidth,trim = 0 0 0 17,clip]{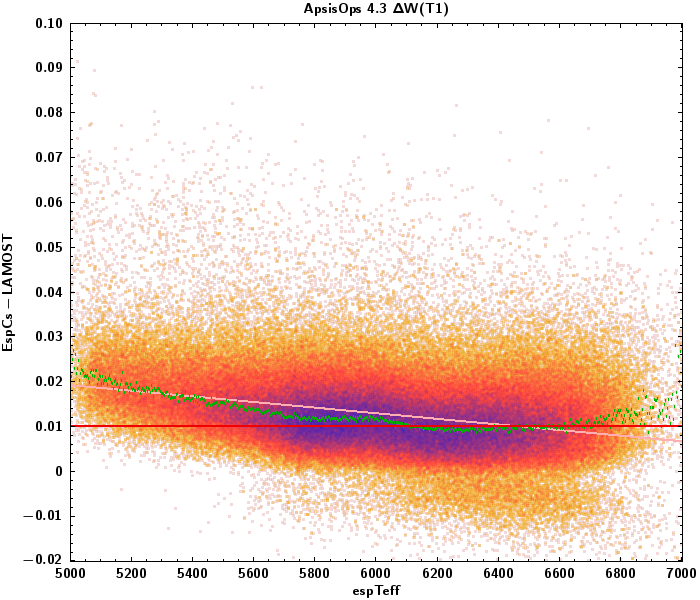} 
        \includegraphics[width=0.4\textwidth,trim = 0 0 0 17,clip]{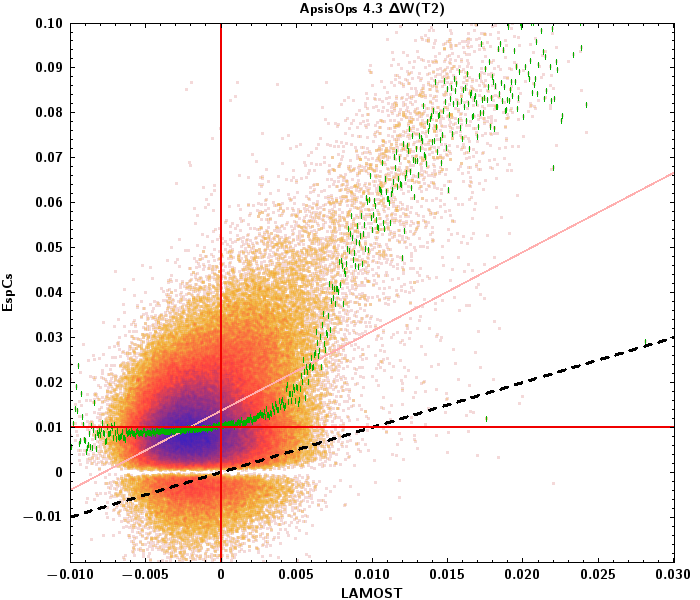}
        \includegraphics[width=0.4\textwidth,trim = 0 0 0 17,clip]{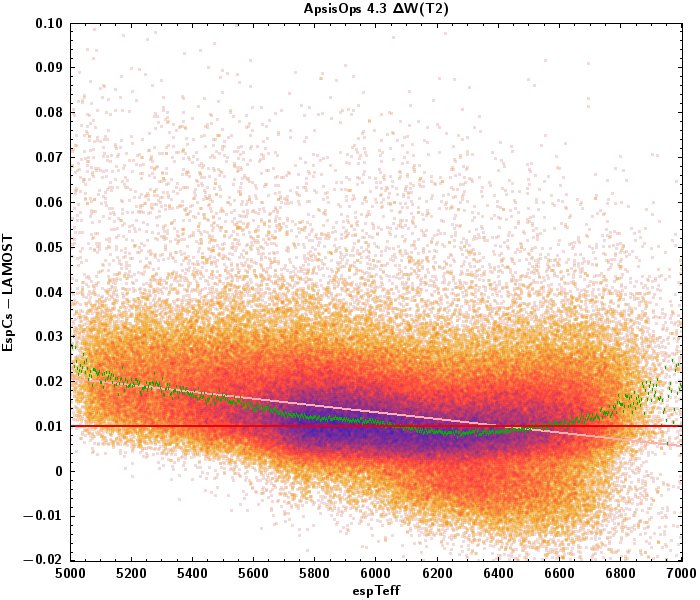} 
        \includegraphics[width=0.4\textwidth,trim = 0 0 0 17,clip]{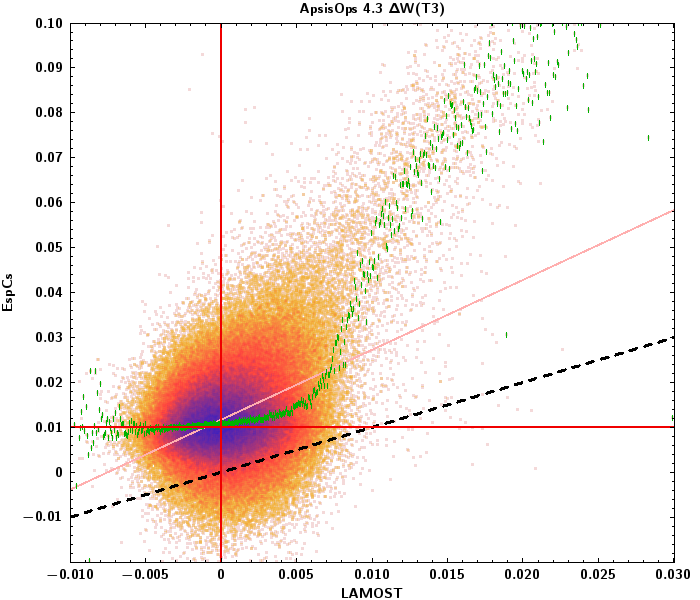}
        \includegraphics[width=0.4\textwidth,trim = 0 0 0 17,clip]{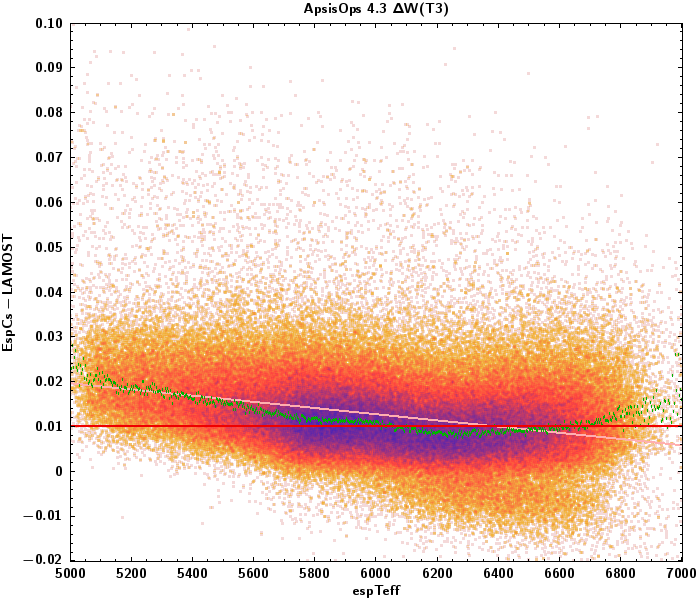} 
    \caption{
    External validation of the \espcs Ca~{\sc ii} IRT excess equivalent widths against the LAMOST activity measurements of \citet{Huang2024}. The three rows correspond to the individual Ca~{\sc ii} IRT components (T1, T2, and T3, from top to bottom).
    The colour-coded density distribution represents the matched sample, green symbols indicate the local medians, the dashed black lines indicate equality, and the pink lines show the linear fits. 
    \textit{Left:} Comparison between the \espcs excess equivalent widths, $\Delta W$, and the LAMOST $R^+$ indices, both in nm.
    \textit{Right:} Differences between the \espcs and LAMOST measurements as a function of \espcs effective temperature in K.
    }
    \label{fig:espcs_lamost}
\end{figure*}

The RVS excess equivalent widths were compared with the Ca~{\sc ii} IRT activity measurements obtained from LAMOST low-resolution spectra by \citet{Huang2024}. The comparison, illustrated in Fig.~\ref{fig:espcs_lamost}, shows a clear correlation between the two datasets, confirming that \espcs traces chromospheric excess emission independently measured from ground-based spectroscopy.

The comparison nevertheless reveals appreciable scatter and systematic differences. Linear fits to the individual triplet components yield correlation coefficients of approximately 0.4, with slopes of about 1.3 to 1.6 and offsets of approximately 0.01~nm. The differences are primarily attributed to the substantially lower spectral resolution of LAMOST ($R\simeq1800$) compared with RVS, which affects the measurement of the line-core excess emission. Differences in the synthetic spectral libraries and interpolation procedures used to construct the photospheric reference spectra may also contribute. A dependence of the residuals on effective temperature is also apparent, suggesting that differences in the photospheric subtraction contribute to the observed systematics.

Despite these limitations, the correlation between the independently derived indices confirms that \espcs provides a reliable measure of relative chromospheric activity. The systematic differences should, however, be considered when combining measurements from different spectroscopic surveys or attempting an absolute calibration of the Ca~{\sc ii} IRT excess emission.

Overall, the validation demonstrates that the \espcs RVS activity indices are statistically robust and physically consistent, and reproduce the general behaviour of independent spectroscopic activity measurements. Their uncertainties should nevertheless be considered, particularly for weakly active stars and low-S/N spectra. The availability of separate measurements for the three Ca~{\sc ii} IRT components represents a significant extension with respect to \gdr{3}, enabling more detailed investigations of chromospheric and accretion-related emission.

\paragraph{Astrophysical parameters of mass-accreting stars.}

The \espcs analysis of \bporrp spectrophotometry provides estimates of the photospheric parameters (\teff, \logg, and \mh), extinction (\azero), stellar mass, mass-accretion rate (\mdot), and accretion-hotspot filling factor for candidate T~Tauri stars. Validation against independent measurements from the catalogues by \citet[][CASPAR]{Betti2023} and by \citet{Manara2023}, together with the Gaia-ESO Public Spectroscopic Survey \citep{GES_final_release_paper_1,GES_final_release_paper_2}, shows encouraging results for several parameters.

In particular, the effective temperatures agree with literature determinations with a relative bias of approximately 3\% and a scatter of 7\%. The extinction estimates correlate with literature \av\ values, although the dispersion increases at higher extinction. Surface gravities are less tightly constrained, with typical scatter of approximately 0.3~dex, while metallicities show larger systematic differences and dispersion. The comparison of mass-accretion rates with independent literature estimates yields a bias of approximately $-0.2$~dex and a scatter of 0.95~dex. Stellar masses and derived radii remain less reliable.

The RVS and \bporrp results also show physically meaningful relationships for mass-accreting stars. In particular, $R'_{\rm IRT}$ correlates with \mdot\ up to approximately $\log($\mdot/\msol~yr$^{-1})=-7.5$, while the relation exhibits substantially greater scatter at higher accretion rates. This behaviour is consistent with Ca~{\sc ii} IRT emission tracing both chromospheric activity and accretion-related processes in young stars, although it does not provide a unique calibration of \mdot.

The identification of genuine accreting sources requires additional post-processing to limit contamination by non-accreting stars. A detailed assessment of the \bporrp parameter inference, the reliability of the accretion diagnostics, and the selection of classical T Tauri candidates is presented in a dedicated study \citep[]{DR4-DPACP-278}.

%
%

\subsubsection{Validation of ESP-UCD products}
\label{sec:espucd}

In \gdr{3}, variable sources with effective temperatures cooler than 2700~K were found by the \espucd module using the photometric time series information available then \citep{2023A&A...669A.139S}. Their typical effective temperatures were in the hot range of \espucd in \gdr{3} (mostly at the hot boundary of 2700~K) and their positions in the colour-absolute magnitude diagram were predominantly above the main sequence. This, and the evidence available from the \gaia DPAC variability analysis 
and SIMBAD classifications led to the conclusion that a significant fraction of these sources were young and belonged to regions of recent star formation. 

In \gdr{4}, in addition to the study of the photometric time series carried out within the DPAC, we analysed the variability of the RP spectra of a selected set of sources, with \espucd \teff\ estimates extended to 3000~K (see \linktosect{sec_cu8par_apsis/ssec_cu8par_apsis_espucd.html}{Sect.~16.3.9} in the on-line documentation). For these sources, the \espucd module infers internally calibrated epoch RP spectra from the partially calibrated spectra using weighted ridge regression and the calibration matrices (see \linktosect{sec_cu8par_apsis/ssec_cu8par_apsis_espucd.html}{Sect.~16.3.9.5} in the on-line documentation), and estimates \teff\ and H$\alpha$ pseudo-equivalent widths (pEWs).
The results are published in the \apxpepoch\ table in the \gdr{4} archive.
We note that a problem encountered during the postprocessing led to the incomplete publication of the results. A brief description of the problem and the complete results can be found in the known issues section of the \gdr{4} web pages\cref{foot:ki}.
The quality of the epoch products from \espucd is assessed in \linktosect{sec_cu8par_validation/ssec_cu8par_qa_apepoch.html\#ssec:cu8par_qa_apepoch_espucd}{Sect.~16.4.8.1} in the on-line documentation.

\begin{figure*}[t]
         \begin{center}
         	\includegraphics[width=\textwidth]{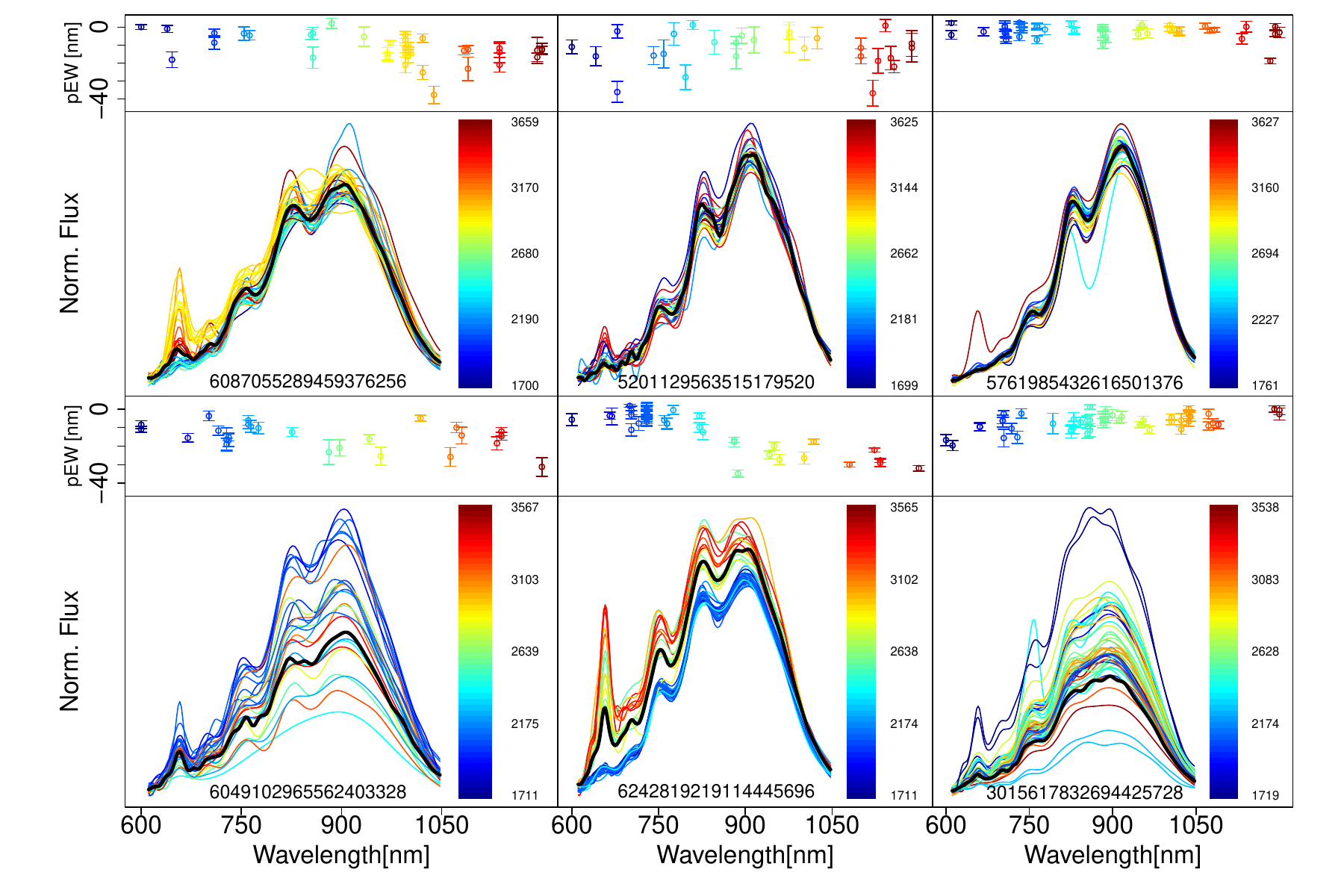}
\end {center}
\caption[Six examples of variable H$\alpha$ \espucd sources.]{Six examples of variable H$\alpha$ sources in the \espucd results. The colour code represents the barycentric light-travel time corrected timestamp for each
observation minus 2455197.5 (2010-01-01) in days. For each source, the H$\alpha$ pEW time series is shown on top of the epoch RP spectra using the same colour code. The black line represents the combined RP spectrum.} 
\label{fig:cu8par_apsis_espucd_examples}
\end{figure*}

Figure~\ref{fig:cu8par_apsis_espucd_examples} shows six examples of the variability in H$\alpha$ encountered in the sources processed by \espucd, that is, a series of RP spectra colour-coded by timestamp. While sources 6087055289459376256, 5201129563515179520, and 5761985432616501376 (top row) show relatively stable RP spectra, and only the H$\alpha$ region shows variations of different time and pEW scales, the other three (6242819219114445696, 3015617832694425728, and 6049102965562403328; bottom row) show variations that affect the entire spectrum. 

Source 6087055289459376256 is a member of cluster no. 20 ($\nu$~Cen) in the Sco-Cen association identified using significance mode analysis by \cite{2023A&A...677A..59R}. No bibliographic entry in SIMBAD indicates previous detections of H$\alpha$ emission.
Source 5201129563515179520 belongs to the Cha~I association and is a well-known brown dwarf (BD) with spectral type M7.5 and mass 0.04 to 0.05~\msol, with a hydrocarbon-rich disk and (low rate) accretion \citep[see][and references therein]{2025A&A...703A..18M}.
Source 5761985432616501376, the source with the least prominent emission, is an interesting young, late M-type BD in $\eta$~Cha with an accretion disk detected as an IR colour excess and an excess continuum flux in its blue optical spectrum \citep[which was recently studied spectroscopically in ][]{2026ApJ...999..111P}.
Source 6049102965562403328 is a well-known member of the Upper Sco association with spectral type M6 and a protoplanetary disk with measurements of accretion \citep[see e.g.][]{2022A&A...663A..98T}.
Source 6242819219114445696 belongs to the Upper Sco association as well. It is included in the study of the rotation-disk connection in young BDs by \cite{2019ApJ...872..159M}, in sample B (defined by masses near or below the substellar boundary). As several others in this set of examples, it is also included in the catalogue of H-emitter young stellar objects based on \gdr{3} by \cite{2025A&A...699A.145D}.
Finally, source 3015617832694425728 is a disk-bearing Orion young stellar object included in the VANDAM (VLA/ALMA nascent disk and multiplicity) survey of Orion protostars by \cite{Tobin_2022}, in the group of flat spectrum sources. 

In summary, the \espucd module provides time series of H$\alpha$ pEWs for a set of pre-selected sources. We have shown five examples of previously known young ultracool dwarfs with disks that indicate that at least the most extreme detections can be explained as a result of time dependent accretion from circumstellar disks. We have shown as well a new detection of extreme H$\alpha$ variability (Gaia DR4 6087055289459376256) with no previous bibliographic classification in SIMBAD. The six sources illustrated in Fig.~\ref{fig:cu8par_apsis_espucd_examples} and discussed here were chosen to represent different classes of RP spectra and H$\alpha$ variability with significant detections. They also illustrate the difficulty of defining a pseudo-continuum given the RP instrument characteristics. These spectra are not representative of the entire data set in the sense that the majority of sources does not show such clear signs of emission. 

Scientific validation of products from the \espucd module based on the mean RP spectra is presented in \linktosect{sec_cu8par_validation/ssec_cu8par_qa_apxp.html\#ssec:cu8par_qa_apxp_espucd}{Sect.~16.4.3.4} in the on-line documentation (see also Sect.~\ref{sec:overview_modules}).
These are published in the \apxp\ table and include the effective temperature and the youth index.

\section{Validation of astrophysical parameters across modules}
\label{sec:xval}


Some of the APs produced by \apsis appear in several instances in the \gdr{4} archive, originating from multiple modules.
For stellar APs this can be seen in Tables~16.3 and 16.4 in the on-line documentation \citep{2026gdr4.reptE..16U}.
The list of APs with the most numerous instances is
topped by \teff, produced by six modules (\gspphot, \esphs, \espcs, \gspspec, \flame\footnote{We note that \teff\ and \logg\ from \flame are not independent AP determinations, but the parameters of the optimal models corresponding to the mass and age determination, which are provided for reference and may be used for consistency checks.}, \espucd),
followed by \logg\ from five modules (all of the previous ones except for \espucd),
by \feh\ from four (the previous ones except for \flame),
and by \azero\ from three (the previous ones except for \gspspec).
Stellar radius, mass, and age are published by both \flame and \gspphot.
In a validation effort complementary to the module-centred one described in Sect.~\ref{sec:modules}, APs originating from different modules were cross-validated for sets of sources in common.

The evaluation of whether the comparison of results from different modules meets expectations must take into account that some of the modules have been specifically designed to analyse particular object types or parameter regimes using specialised algorithms.
In these cases, the validation should determine whether the specialised modules provide improved results compared with more general-purpose approaches, for example when comparing the APs from \espcs for cool, active stars to those from the GSP modules.
On the other hand, the comparison of APs provided by both \gspphot and \gspspec aims to assess the level of consistency for similar classes of objects.

The following sections discuss the results of cross-validation for suites of tests conducted for various types of products or groups of objects (see Table~\ref{tab:modules} for an overview).
We start with extragalactic products from \dsc and \qsoc
in Sect.~\ref{sec:xval_extragal},
followed by interstellar extinction products from \gspphot, \gspspec, and \esphs 
in Sect.~\ref{sec:xval_ism}.
The comparison of atmospheric and evolution parameters from the \gspphot, \gspspec, and \flame modules was approached from three different angles.
First, the XP/RVS suite of tests focused on assessing the consistency of APs from \gspphot and \gspspec, as discussed
in Sect.~\ref{sec:xval_XPRVS}.
Second, the Metallicity and LRMA suites of tests evaluated metallicity and stellar evolution APs (\lum, \radius, \mass, age) from \gspphot, \gspspec, and \flame, which is presented
in Sects.~\ref{sec:xval_Met} and \ref{sec:xval_radmass}.
Third, APs from the same three modules were examined specifically for star cluster members, as summarised
in Sect.~\ref{sec:xval_clusters}.
An in-depth investigation of APs for hot stars (OBA stars) from \gspphot and \esphs is presented
in Sect.~\ref{sec:xval_hotstars}.
The final suite of tests was centred on cool stars, comparing APs from \gspphot, \gspspec and \espcs
in Sect.~\ref{sec:xval_coolstars}.

%
%
\subsection{Extragalactic objects}
\label{sec:xval_extragal}

An additional assessment of the performance of the QSOC redshifts was obtained using the DESI (Dark Energy Spectroscopic Instrument) DR1 AGN/Galaxy Classification VAC (Value-Added Catalog)\footnote{\url{https://data.desi.lbl.gov/doc/releases/dr1/vac/agngal/}} (Juneau et al., in preparation) 
as an external reference. The reported efficiency (completeness) and purity of the quasars in the VAC are 99.2 $\pm0.3$~\% and 98.3 $\pm0.4$~\%, respectively \citep{2023ApJ...944..107C}. We used a 1" crossmatch between the VAC and \gdr{4} that provided us with 201\,902 quasars with \gmag = 18 to 20.1 and $z$ = 0.15 to 4.45, of which 201\,618 have a QSOC redshift (201\,572 of the latter have a DSC classification). These quasars have the advantage, as a test set, of being independent of the SDSS quasar labelling and redshift used in DSC and QSOC for training. The details of this assessment are presented in \citet{LL:RC-006}, along with an evaluation of the completeness of the DSC quasar classification using the same DESI/\gaia reference.

We evaluated the performance of QSOC redshifts using several standard metrics based on the fractional redshift difference, which is defined as $x$=$(z_{\rm predicted} - z_{\rm true}) / ( 1 + z_{\rm true})$, where $z_{\rm predicted}$ and $z_{\rm true}$ are QSOC (\linktoegap{qso_candidates}{redshift_qsoc}) and DESI redshifts respectively. The fraction of catastrophic redshifts $f_c$ (or outliers) is taken as the fraction of sources having $|x|$$>$0.15, following the definition of \cite{2006A&A...457..841I}. The bias, defined as the average of $x$, quantifies the systematic offset. The normalized median absolute deviation of $x$, NMAD = 1.4826 $\times {\rm median}(| x - {\rm median}(x) | )$, provides a robust estimate of the standard deviation of $x$. For the bias we only considered quasars with non-catastrophic redshifts to prevent these failures from dominating the metric. The three metrics were computed as a function of {\tt redshift\_qsoc} (with a bin width of 0.1) for the original sample and for subsets obtained from filtering on QSOC quality parameters or DSC quasar probabilities.

\begin{figure*}[htp]
\centering
\includegraphics[width=0.98\textwidth]{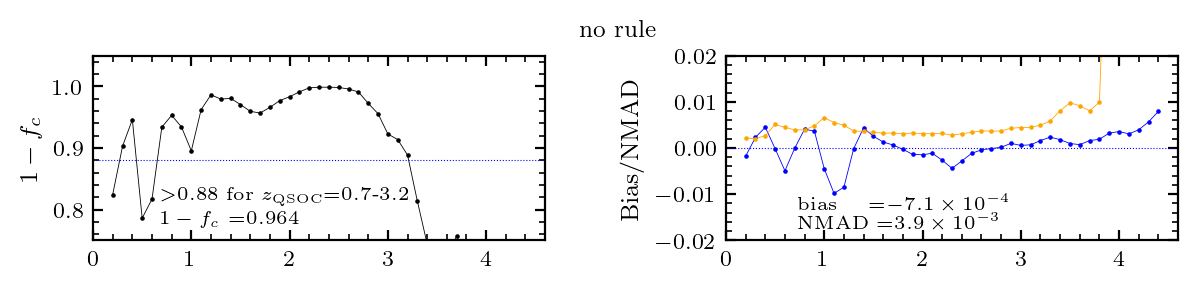}
\includegraphics[width=0.98\textwidth]{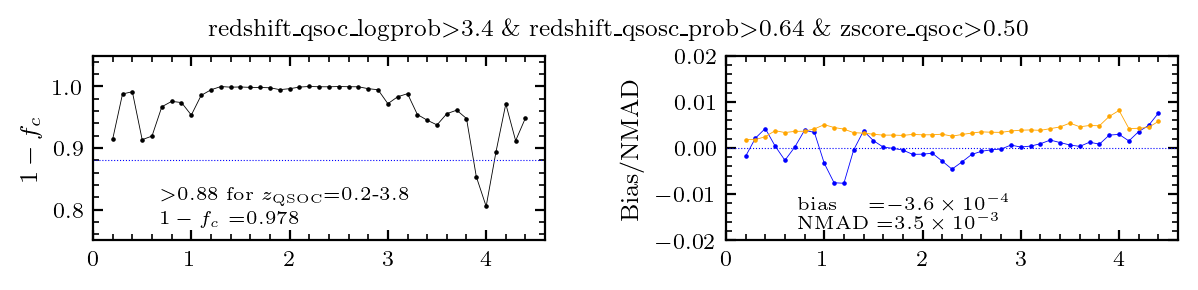}
\includegraphics[width=0.98\textwidth]{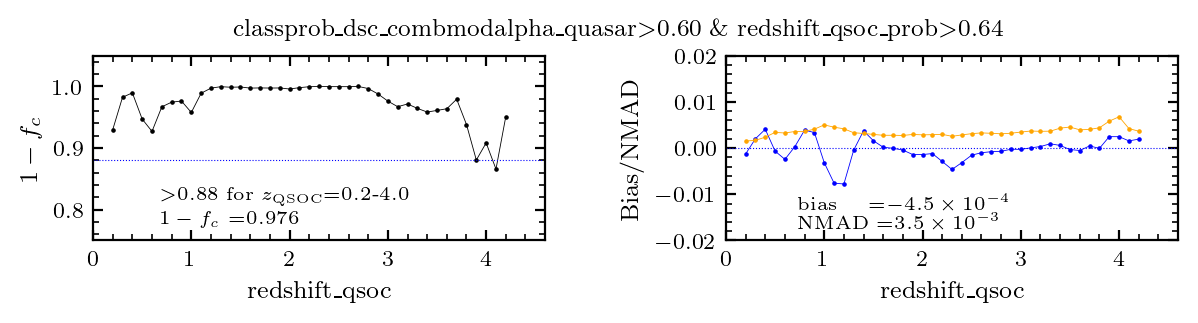}
\caption{Performance metrics $1-f_c$ or reliability, and bias (blue) and NMAD (orange) of \large $(z_{\rm predicted} - z_{\rm true}) / ( 1 + z_{\rm true})$, \normalsize as a function of \linktoegap{qso_candidates}{redshift_qsoc}. We only include the bins with more than 25 quasars to ensure accurate results. The titles above each row give the selection rule applied. The legends list, for each selection rule, the widest redshift coverage with reliability better than 0.88 for all the bins and the average of the three metrics for the bins in this range. The blue horizontal lines show the 0.88 (left) and 0.00 (right) levels.}
\label{fig:cu8par_qa_xval_exgal}
\end{figure*}

Figure~\ref{fig:cu8par_qa_xval_exgal} shows the three metrics for three selections: 1) the original sample, with no filtering (row title ``no rule''), 2) the subset with \linktoegap{qso_candidates}{redshift_qsoc_logprob} $>3.4$ \& \linktoegap{qso_candidates}{redshift_qsoc_prob} $>0.64$ \& \linktoegap{qso_candidates}{zscore_qsoc} $>0.5$, and 3) the subset with \linktoap{ap_class}{classprob_dsc_combmodalpha_quasar} $>0.6$ \& \linktoegap{qso_candidates}{redshift_qsoc_prob} $>0.64$. The left panels show the fraction of non-catastrophic redshifts, $1 - f_c$, or fraction of non-outliers, which can be considered as the reliability of the QSOC redshifts; bias and NMAD are shown on the right.

The filtered subsets show a fraction of non-outliers above 0.88 for the range of {\tt redshift\_qsoc} $\sim$0.2 to 3.9, with an average value of $\sim$0.977, as well as very small bias and NMAD, of about $-4 \times 10^{-4}$ and $3.5 \times 10^{-3}$, respectively. The fraction of outliers, of $\sim$2.3~\%, can be regarded as small, given the wide redshift range over which it was validated, and the wider redshift range dealt with in QSOC (0 $<$ {\tt redshift\_qsoc} $<$ 6.4).
For the unfiltered set the contiguous redshift range with $1-f_c > 0.88$ is narrower, {\tt redshift\_qsoc} = 0.7 to 3.2, and the average values of $1-f_c$, bias, and NMAD are slightly poorer: 0.964, $-7.1 \times 10^{-4}$ and $3.9 \times 10^{-3}$, respectively.
Regarding QSOC completeness, we define it as the number of DESI-QSO sources with a QSOC non-catastrophic redshift, within a true redshift bin, divided by the number of DESI-QSO sources in this bin. Its average value for the selections 1), 2) and 3) is 0.941 over the range $z$ = 0.7 to 3.2, 0.852 for $z$ = 0.2 to 3.8, and 0.767 for $z$ = 0.2 to 4.0.
A good reliability-completeness balance is obtained for the three cases, although over a narrower redshift range for the unfiltered set.

%
%
\subsection{Extinction parameters}
\label{sec:xval_ism}

\begin{figure}
\begin{center}
\includegraphics[width=1.0\linewidth]{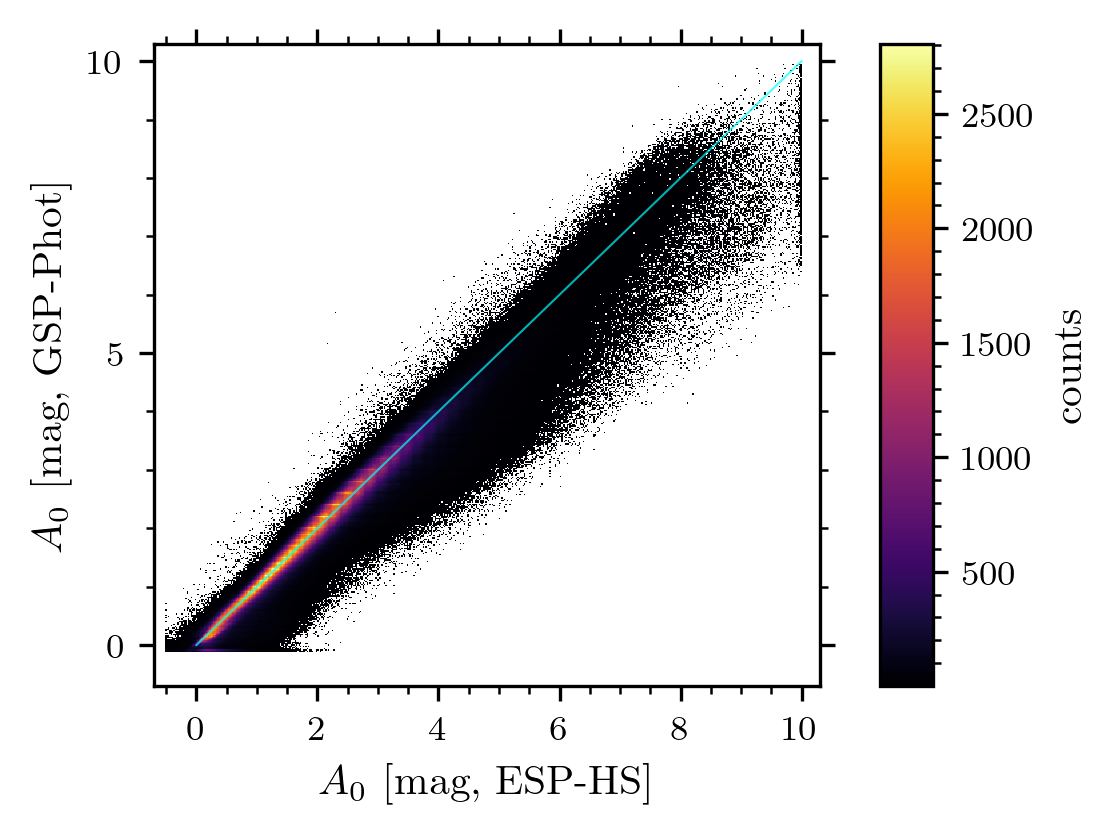}
\end{center}
\caption[Comparison of \esphs and \gspphot \azero.]{Comparison of the extinction parameter \azero\ produced by the \esphs module to that produced by \gspphot. The cyan line represents the one-to-one relation.}
\label{fig:cu8xval_azero_gspphot_esphs}
\end{figure}

\begin{figure*}
    \centering
    \includegraphics[width=0.8\textwidth]{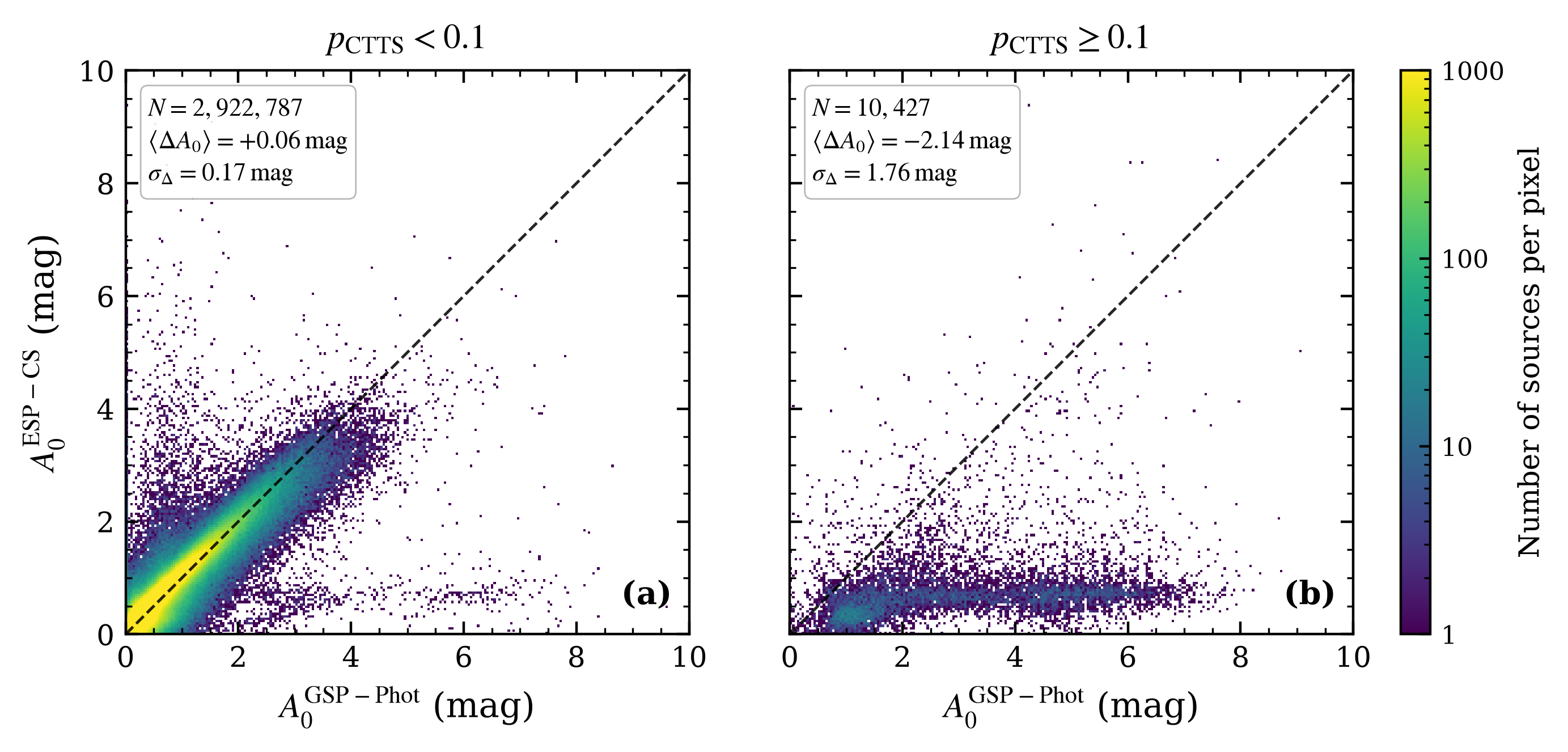}
    \caption[Comparison \espcs and \gspphot \azero]{Comparison of the extinction parameter \azero\ produced by the \espcs module to that produced by \gspphot. (a) Sources with very low or no (NaN) probability $p_{\rm CTTS}$ of being a classical T Tauri star. (b) Sources with high $p_{\rm CTTS}$. The legend states the number of sources shown, the mean difference $A_0^{\rm ESP-CS}-A_0^{\rm GSP-Phot}$ and its standard deviation.}
    \label{fig:cu8xval_espcs_gspphot_Azero}    
\end{figure*}

Several \apsis\ modules provide estimates of the extinction parameter \azero. The general-purpose \gspphot\ module derives stellar APs under the assumption of a single star with a photospheric spectrum, whereas the specialised \esphs\ and \espcs\ modules are designed for hot and cool stars, respectively. In particular, \espcs\ includes the continuum contribution from magnetospheric accretion, which can significantly modify the spectral energy distribution of young stars.

For hot stars, Fig.~\ref{fig:cu8xval_azero_gspphot_esphs} compares the \azero\ estimates from \esphs\ and \gspphot\ for 5\,991\,411 sources with the \esphs\ quality flag \linktoap{ap_hot}{flags_esphs} $\leq 1$. The two estimates show excellent agreement, with a mean difference of $-0.08$~mag (\gspphot\ minus \esphs).
See Sect.~\ref{sec:xval_hotstars} for comparisons of atmospheric parameters for the same sample of stars, as well as a more detailed analysis of extinction for different spectral types.

For cool stars, Fig.~\ref{fig:cu8xval_espcs_gspphot_Azero} compares the \azero\ estimates from \espcs and \gspphot.
For this purpose, sources were divided into two subsamples according to their estimated probability of being classical T~Tauri stars, $p_{\rm CTTS}$.
The threshold $p_{\rm CTTS}=0.1$ was adopted for this validation exercise to distinguish sources with low and higher probabilities of accretion. It should not be interpreted as a universal classification threshold.

For the 2\,922\,787 sources with $p_{\rm CTTS}<0.1$, the extinction estimates are strongly correlated and closely follow the one-to-one relation. The mean difference, defined as $A_0^{\rm ESP-CS}-A_0^{\rm GSP-Phot}$, is approximately $+0.06$~mag, with a standard deviation of 0.17~mag. This agreement indicates that the two modules provide mutually consistent extinction estimates for sources without significant accretion signatures.

In contrast, the 10\,427 sources with $p_{\rm CTTS}\geq0.1$ exhibit substantially larger discrepancies. The mean difference is approximately $-2.14$~mag, with a standard deviation of 1.76~mag, indicating that \gspphot\ generally assigns higher extinction values than \espcs. The distribution is also markedly asymmetric, with most of the sources having relatively low \espcs\ extinction estimates ($\lesssim 1$~mag) but considerably higher values from \gspphot (spanning from $\sim$1~mag to $\sim$6~mag).

This behaviour is consistent with the different treatment of accretion-related continuum emission in the two modules. The additional continuum contribution, particularly at short wavelengths, modifies the \bporrp\ spectral energy distribution and introduces degeneracies between extinction, effective temperature, and accretion parameters. Because \gspphot\ does not explicitly model this contribution, some of the spectral differences associated with accretion may be absorbed into its inferred photospheric parameters and extinction. The resulting discrepancies therefore highlight the limitations of applying purely photospheric models to young, mass-accreting stars.
Sect.~\ref{sec:xval_coolstars} is devoted to a similar analysis concerning the atmospheric parameters (effective temperature and metallicity) of the same sample of cool stars.

We note that this internal comparison does not establish which extinction estimate is more accurate. Nevertheless, the close agreement for sources with low CTTS probability, together with the substantial systematic differences among candidate accretors, supports the importance of accounting for accretion-related continuum emission when deriving the astrophysical parameters of young stars.

%
%
\subsection{XP and RVS consistency}
\label{sec:xval_XPRVS}

The cross-validation of the \gspphot and \gspspec atmospheric parameters was performed for the General Sample (GS) catalogue of the \gspspec parameters \citep[see Appendix~D of ][]{DR4-DPACP-265}, with additional cuts on S/N in the RVS spectra (\texttt{rvs\_spec\_sig\_to\_noise} $>15$), RUWE parameter ($<1.4$) and parallax uncertainty (\texttt{parallax\_over\_error} $>5$).
Both the uncalibrated and the calibrated versions of the APs were used.
Furthermore, the comparison sample for \gspphot comprises the subsample for which \linktoap{ap_xp}{libname_gspphot} is \texttt{MARCS}.
This corresponds to 9\,414\,913 stars out of the 32\,130\,497 available in the GS selection. These stars are brighter than G = 15.45~mag, i.e. they cover most of the magnitude range of \gspspec, but correspond to the bright part of the \gspphot catalogue. 

Differences in the parameters were investigated as a function of the parameters themselves, interstellar extinction, and sky position. Overall, we find a good agreement between the two sets, with mean\footnote{If, instead, we consider medians and robust standard deviations, the values are: $(-51,153)$\,K, $(-0.04,0.1)$~dex, and $(-0.1,0.17)$~dex, for \teff, \logg, and \mh, respectively.} differences (calibrated \gspspec minus \gspphot) and standard deviations of $(\Delta\teff,\sigma_\teff)=(-66,401)$~K, $(\Delta\logg,\sigma_{\logg})=(-0.05,0.2)$~dex and $(\Delta\mh,\sigma_\mh)=(-0.18,0.51)$~dex.

\begin{figure*}
\centering
\includegraphics[width=0.95\textwidth]{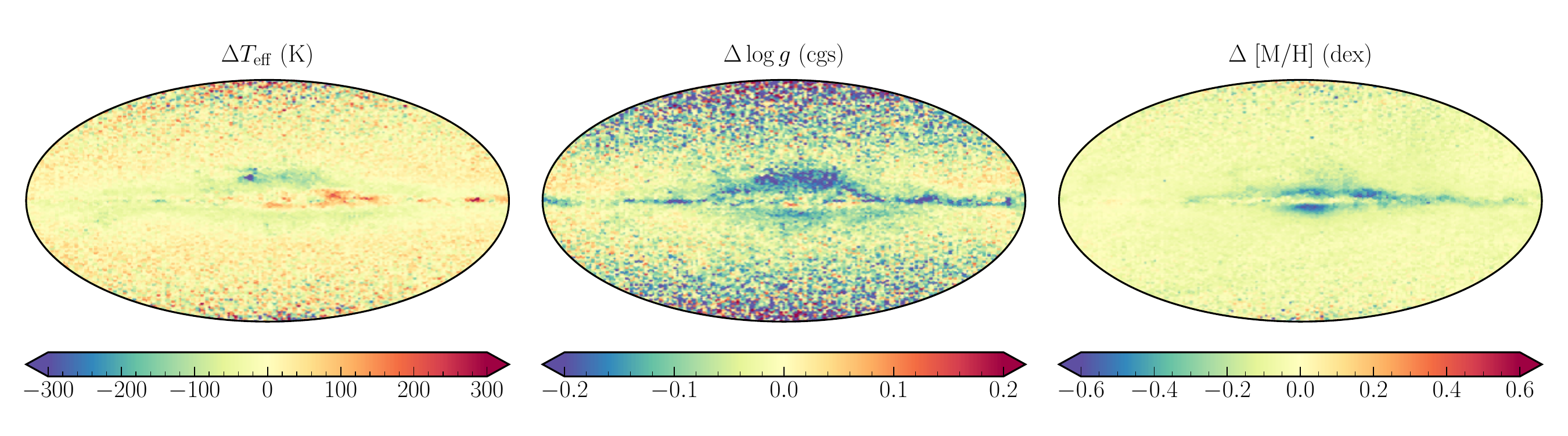}
\includegraphics[width=0.99\textwidth]{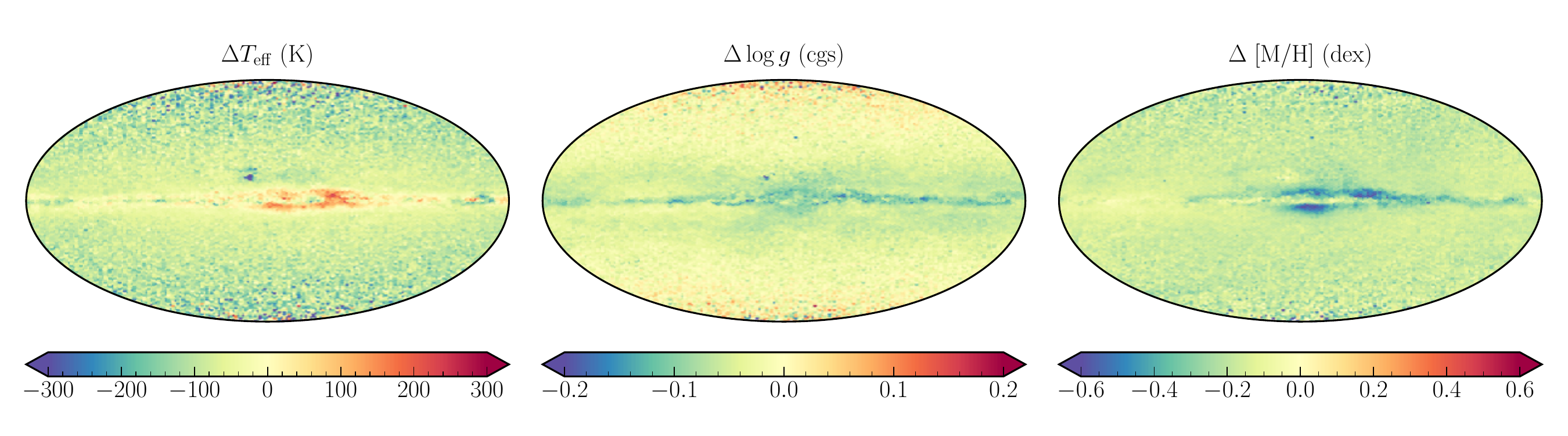}
\caption{Differences in the parameters between the RVS (\gspspec) and the XP values (\gspphot) as a function of Galactic longitude and latitude. Top: The comparison is made with the uncalibrated \gspspec sample. Bottom: The comparison adopts the calibrated \gspspec parameters. First column concerns \teff, second \logg, and third \mh.}
\label{fig:cu8par_qa_xval_xprvs_diffsky}
\end{figure*}

\figref{fig:cu8par_qa_xval_xprvs_diffsky} shows the parameter differences across the sky, in Galactic coordinates, where the top panels use the uncalibrated \gspspec parameters, whereas the bottom ones contain the calibrated values. The most significant discrepancy is observed towards the Galactic plane and the Galactic centre, which is unsurprising given \gspphot's sensitivity to interstellar extinction.
Also, hot \gspspec\ stars with systematically misparametrised metallicities may contribute to the aforementioned discrepancy with \gspphot. This is evidenced by the lower-left panel of Fig.~\ref{fig_ap_gbs}, which shows that \gspspec\ underestimates \mh\ with respect to the literature for \teff\ hotter than 6000~K. The contribution of this bias is expected to be more significant near the Galactic plane, where such objects are preferentially concentrated \citep[see Fig.~8 in][]{DR4-DPACP-265}. 
We note that calibrated parameters provide a better comparison with \gspphot\ than the uncalibrated ones across all sky, especially for \logg, for which the dispersion of the difference drops by 0.5~dex (i.e. from 0.7 to 0.2~dex). For \teff\ and \mh\ the drop in the dispersion is less dramatic (57~K and 0.03~dex, respectively), as it is also followed by an increase of the mean offset by $-64$~K, and $-0.1$~dex, respectively.

\begin{figure*}
\centering
\includegraphics[width=0.99\textwidth]{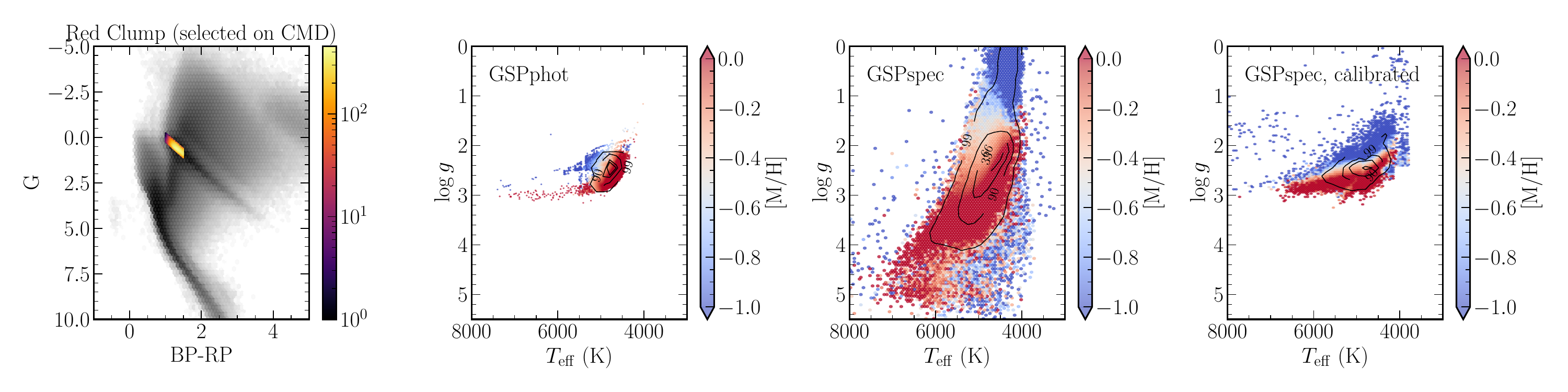}
\caption{First panel: Selection of Red Clump (RC) stars in the Colour-Absolute Magnitude Diagram (not dereddened). The grey 2D histogram considers all the stars in our sample, whereas the coloured part shows the density of the RC stars, as selected. Second panel: \gspphot parameters, colour-coded by metallicity. Third panel: Uncalibrated \gspspec parameters, colour-coded by metallicity. Fourth panel: Calibrated \gspspec parameters. The contour lines correspond to 33, 66, 90 and 99 per cent of the distribution. }
\label{fig:cu8par_qa_xval_xprvs_redclumpkiel}
\end{figure*}

\figref{fig:cu8par_qa_xval_xprvs_redclumpkiel} shows the \gspphot and \gspspec Kiel diagrams of red clump (RC) stars (columns two to four) selected from the colour-magnitude diagram (column one). Absolute magnitudes were obtained using the inverse parallax, and colours were not corrected for reddening. \gspphot parameters are well clustered in the \teff-\logg\ space, and the most metal-poor stars are found towards hotter temperatures than metal-rich ones \citep[see for example][]{2023A&A...669A.104K}. The metal-rich tail extending to \teff\ $>5000$~K and \logg\ $\sim3.5$~dex represents less than 1 per cent of the stars and is likely due to extinction, introducing additional errors in \gspphot's parameter estimation.
As far as \gspspec is concerned (panels three and four), one can first appreciate the improvement brought to the parameters by the calibration (column four). That said, the points are more dispersed than for \gspphot. 

\begin{figure*}
\centering
\includegraphics[width=0.99\textwidth]{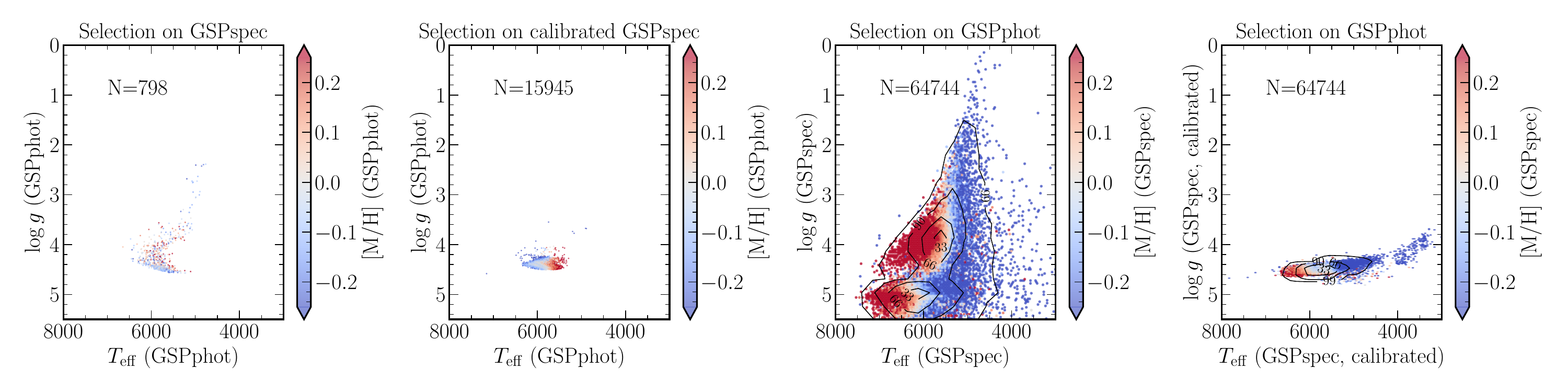}
\caption{\gspphot and \gspspec Kiel diagrams of solar analogues, defined as $\teff=5777\pm100$\,K, $\logg=4.44 \pm 0.1$~dex and $\mh=0.00 \pm 0.05$~dex. 
Panels 1 and 2: \gspphot parameters of solar analogs selected from uncalibrated (column 1) and calibrated (column 2) \gspspec parameters. Panel 3: Uncalibrated \gspspec parameters for solar analogs selected from \gspphot. Panel 4: Calibrated \gspspec parameters for solar analogs selected from \gspphot.}
\label{fig:cu8par_qa_xval_xprvs_solaranalogs}
\end{figure*}

Finally, \figref{fig:cu8par_qa_xval_xprvs_solaranalogs} shows how \gspspec and \gspphot solar analogs are distributed in the respective Kiel diagrams. Solar analogs are selected as stars with $\teff=5777\pm100$~K, $\logg=4.44 \pm 0.1$~dex and $\mh=0.00 \pm 0.05$~dex. Therefore, these stars are expected to be clustered in each subplot around these parameter values.
A selection on the calibrated \gspspec parameters results in a well-concentrated distribution of stars in the \gspphot \teff-\logg\ space (column 2). However, when plotting the calibrated \gspspec parameters for solar analogs selected from their \gspphot parameters, the dispersion is more pronounced, as was the case for the RC sample (discussed in the previous paragraph). While it is possible that this larger dispersion towards cooler temperatures is due to erroneous \gspphot parameters (and hence erroneous selection), we also notice an unexpected trend of \gspspec metallicity with \teff, with the most metal-poor stars being also the coolest. 

\subsection{Metallicities}
\label{sec:xval_Met}

\begin{figure}[ht]
    \centering
    \includegraphics[width=0.9\linewidth]{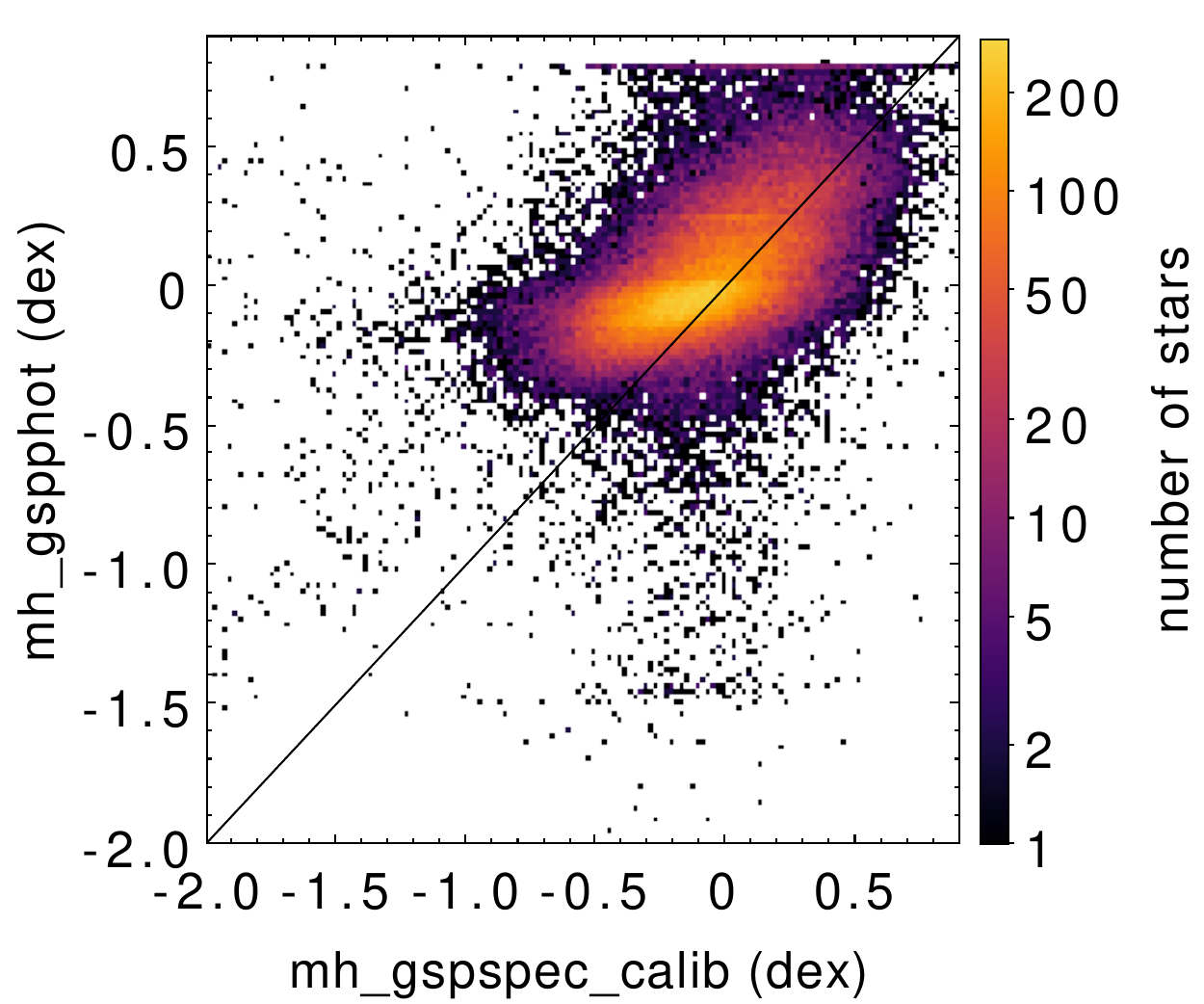}
    \caption{Comparison between \mh\ from \gspphot and calibrated \mh\ from \gspspec for 100\,000 random sources of the \gspspec MQ sample. The colour scale indicates the source density.}
    \label{f:mh_phot_spec_mq}
\end{figure}

\gspphot provides spectro-photometric estimates of \mh\ from XP spectra -- \linktoap{ap_xp}{mh_gspphot} in the \apxp\ table, while \gspspec provides three spectroscopic estimates of \mh\ from RVS spectra -- \linktoap{ap_rvs}{mh_gspspec}, \linktoap{ap_rvs}{mh_gspspec_calib} (recommended) and \linktoap{ap_rvs}{mh_gspspec_ann} (from a pipeline based on an artificial neural network) in the \aprvs\ table. For \gspspec, it is suggested to apply quality criteria depending on the level of precision required by the scientific objective of the user. The selection of the \gspspec general sample, and of medium-quality (MQ) and high-quality (HQ) samples is described in \linktosect{sec_cu8par_apsis/ssec_cu8par_apsis_gspspec.html\#ssec:cu8par_apsis_gspspec_use}{Sect.~16.3.4.7} in the on-line documentation. Inter-comparisons of these different \mh\ values have been performed in order to assess their consistency and are detailed in \citet{LL:CS-023}. Here we show the comparison of \texttt{mh\_gspphot} and \texttt{mh\_gspspec\_calib} for 100\,000 stars randomly selected from the MQ sample in Fig.~\ref{f:mh_phot_spec_mq}. The agreement between the two estimates is good, although the zero points of the metallicity scales differ by 0.1~dex (median value), with \gspphot corresponding to slightly more metal-rich \mh\ than \gspspec. This is very similar to what was found for the sample of about 9 million stars from the GS in Sect.~\ref{sec:xval_XPRVS}. The difference tends to be more significant towards the metal-poor side of the distribution while the agreement for positive metallicities is better. Overall, the scatter measured by the median absolute deviation is 0.14~dex.
A scientific validation of the spectroscopic calibrated \mh, \texttt{mh\_gspspec\_calib}, is provided in \citet{DR4-DPACP-212}, where the metallicity of a very large sample of open clusters was shown to reproduce the radial gradient in the Galactic disk, previously measured from ground-based observations of individual stars at higher spectral resolution.
\linktosect{sec_cu8par_validation/ssec_cu8par_qa_aprvs.html\#ssec:cu8par_qa_aprvs_gspspec}{Sect.~16.4.4.1} in the on-line documentation and \citet{DR4-DPACP-265} 
provide other validation examples.
Another comparison of spectro-photometric and spectroscopic metallicities is provided below.

\begin{figure*}[htp]
\centering
\includegraphics[width=0.8\textwidth]{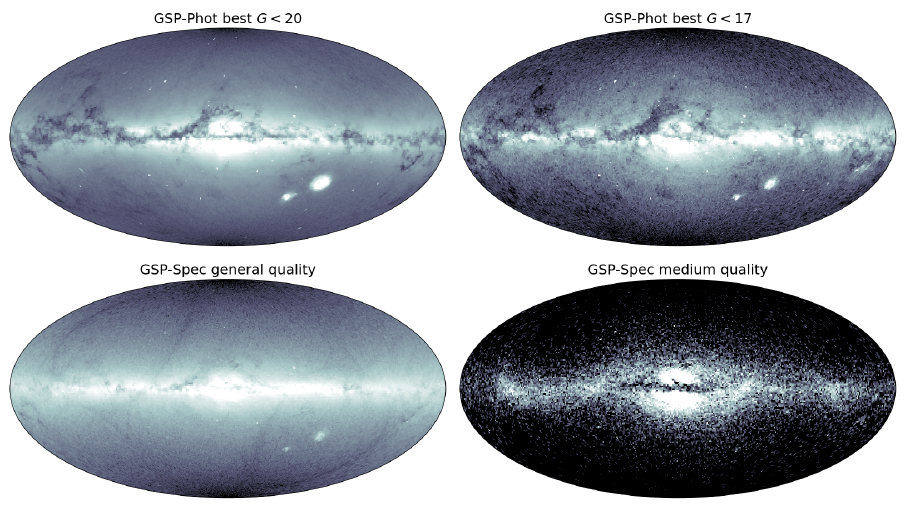}
\caption{
Sky maps in Galactic coordinates of logarithmic number density of stars with \mh\ $<-1.2$~dex illustrating the Poor Old Heart of the Milky Way \citep{2022ApJ...941...45R,Andrae2023B}.
White / black indicates high / low logarithmic number density.
Top row: metallicities from \gspphot are used; top left / right: sources with $G$ magnitudes brighter than 20 / 17.
The top left panel corresponds to Fig.~16.42 in the \gdr{4} on-line documentation.
Bottom row: metallicities from \gspspec are used; bottom left / right: full sample / medium-quality selection (see text).
}
\label{fig:cu8par_qa_xval_met_heart}
\end{figure*}

\begin{figure*}[htp]
\centering
\includegraphics[width=0.4\textwidth]{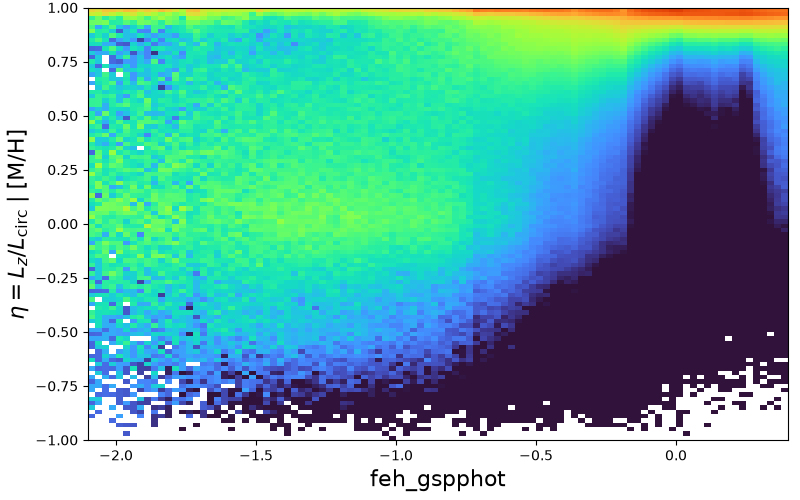}
\includegraphics[width=0.4\textwidth]{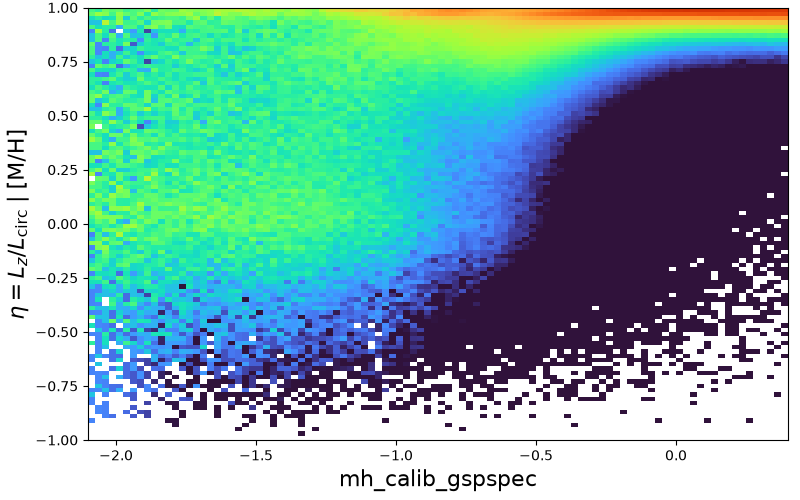}
\caption{Orbital circularity parameter $\eta = L_z/L_\textrm{circ}$ (see text) as a function of metallicity based on \bporrp spectra from \gspphot (left), and based on RVS spectra from \gspspec (medium-quality selection, right).
Colour indicates linear number density normalized in every metallicity bin. Red / black means high / low density.}
\label{fig:cu8par_qa_xval_met_phases}
\end{figure*}

Following \gdr{3}, independent metallicity estimates based on \bporrp spectra (i.e., not using the \gspphot results) identified the ``Poor Old Heart'' of the Milky Way (\citealt{2022ApJ...941...45R,Andrae2023B}; see also \citealt{2022MNRAS.514..689B,2024ApJ...964..104M,2024ApJS..272....2L}) and the ``Three Phases'' of the Milky Way \citep{2024ApJ...972..112C}. In \gdr{4}, \gspphot (from \bporrp spectra) and \gspspec (from RVS spectra) provide larger samples with improved scientific quality that is sufficient to recover both results.
The Poor Old Heart is convincingly found by both methods as shown in \figref{fig:cu8par_qa_xval_met_heart}.
\gspphot finds the overdensity of low-metallicity stars in the Galactic centre in its overall results ($G < 20$) and more clearly among bright stars ($G < 17$).
\gspspec finds the overdensity as well, although this is more clearly seen in the medium-quality sample than in the full sample, which contains many contaminants. We note that imprints of the scanning law can be seen in the \gspspec data.
Likewise, \figref{fig:cu8par_qa_xval_met_phases} shows that both methods find the Three Phases in the distribution of sources over metallicity and orbital circularity parameter $\eta = L_z/L_\textrm{circ}$, where $L_z$ and $L_\textrm{circ}$ are the azimuthal angular momentum of the actual orbit and of a perfectly circular orbit at the same energy, respectively.
We emphasise that the values of $\eta$ are taken directly from \citet{2024ApJ...972..112C} 
and are \textit{not} recomputed from \gdr{4} astrometry.
\gspphot finds the three evolutionary phases of the Milky Way, that is, metal-poor stars on radial orbits, stars with high metallicity on circular orbits, and a spin-up phase for intermediate metallicities \citep[see][for details]{2024ApJ...972..112C}.
However, a comparison with Fig.~5 in \citet{2024ApJ...972..112C} 
shows that \gspphot slightly overestimates the metallicities of the oldest phase on radial orbits ($\eta\sim 0$), which should be limited to $\textrm{[Fe/H]}\lesssim-1$~dex, while for some stars on circular orbits ($\eta\sim 1$) the metallicities seem to be underestimated.
\gspspec finds the same three phases when the medium-quality selection is applied.

\subsection{Radii and masses}
\label{sec:xval_radmass}

\begin{figure*}[ht]
    \centering
    \includegraphics[width=0.45\linewidth]{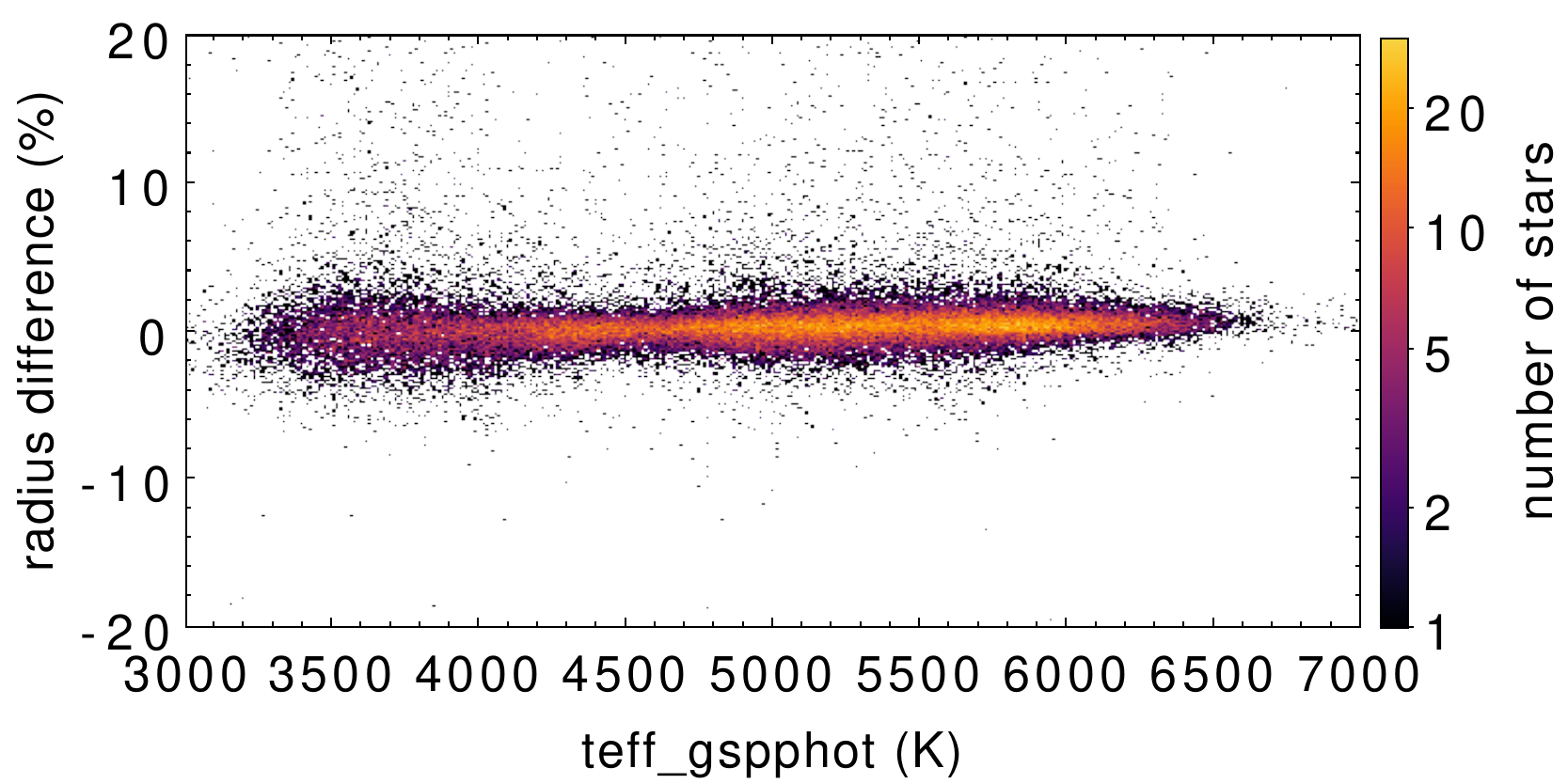}
    \includegraphics[width=0.45\linewidth]{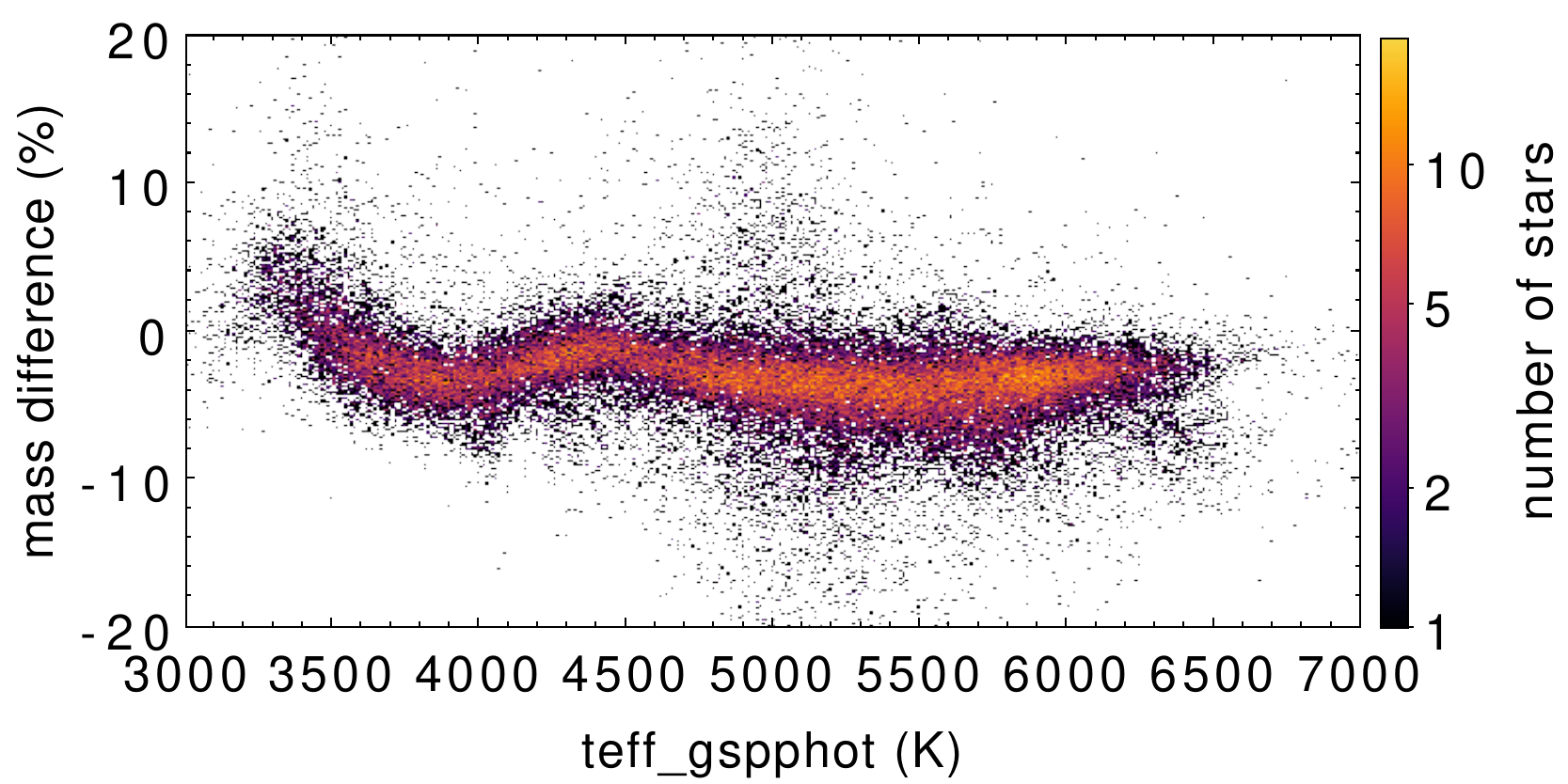}
    \caption{Relative difference in radius (\texttt{(radius\_gspphot - radius\_flame)$\times$100 / radius\_flame}, left) and in mass (\texttt{(mass\_gspphot - mass\_flame)$\times$100 / mass\_flame}, right) from \gspphot, and from \flame based on \gspphot input, as a function of \teff\ from \gspphot, for 100\,000 randomly selected stars.}
    \label{f:phot_flame_mass_radius}
\end{figure*}

Both the \gspphot and \flame modules deliver estimates of stellar radius, \linktoap{ap_xp}{radius_gspphot} and \linktoap{ap_xp}{radius_flame}, and of stellar mass, \linktoap{ap_xp}{mass_gspphot} and \linktoap{ap_xp}{mass_flame} in the \apxp\ table. \flame also delivers estimates of radius and mass based on input parameters from \gspspec, \linktoap{ap_rvs}{radius_flame_spec} and \linktoap{ap_rvs}{mass_flame_spec} in the \aprvs\ table. Although not completely independent, these parameters have been obtained by different methods and therefore their consistency needs to be assessed.
Figure~\ref{f:phot_flame_mass_radius} shows the relative difference between radii and masses from \gspphot and \flame against the input \teff\ from \gspphot for 100\,000 random stars. For the bulk of the sample (80\%), the radii range from 0.5 to 2~\rsol, and the masses from 0.5 to 1~\msol. For the radii, the agreement is excellent, with a distribution well centred on zero (median difference of 0.3\%), and more than 80\% of the stars differ by less than 2\%. For the masses, there is a nearly constant offset of 3\%, \flame giving systematically larger values for stars hotter than 4500~K, while for cooler stars the differences show an oscillation. The overall distribution has however a very low dispersion of 1.5\% (median absolute deviation) which reflects the consistency of both determinations in spite of slightly different zero points. 

\begin{figure*}[ht]
    \centering
    \includegraphics[width=0.45\linewidth]{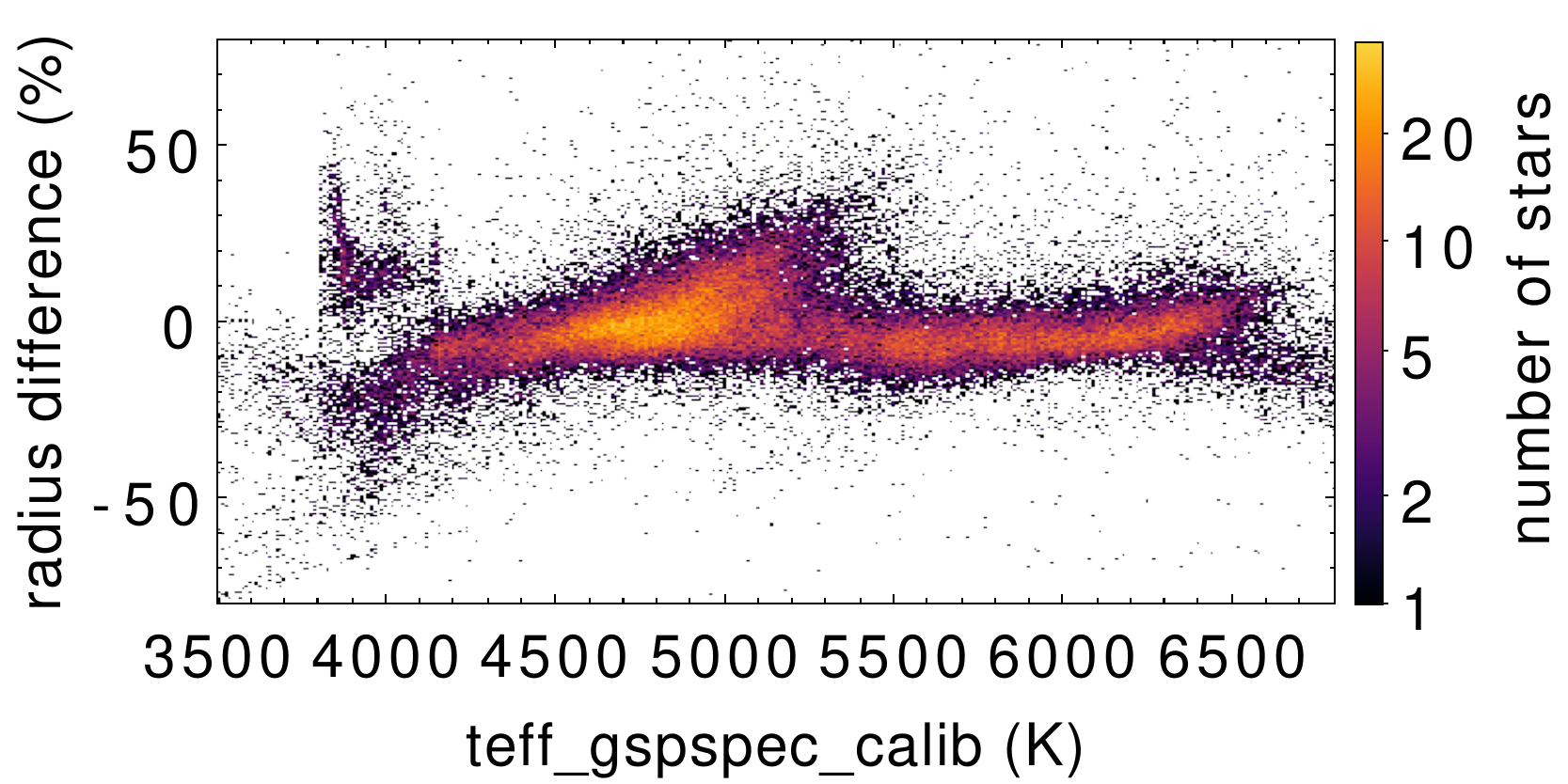}
    \includegraphics[width=0.45\linewidth]{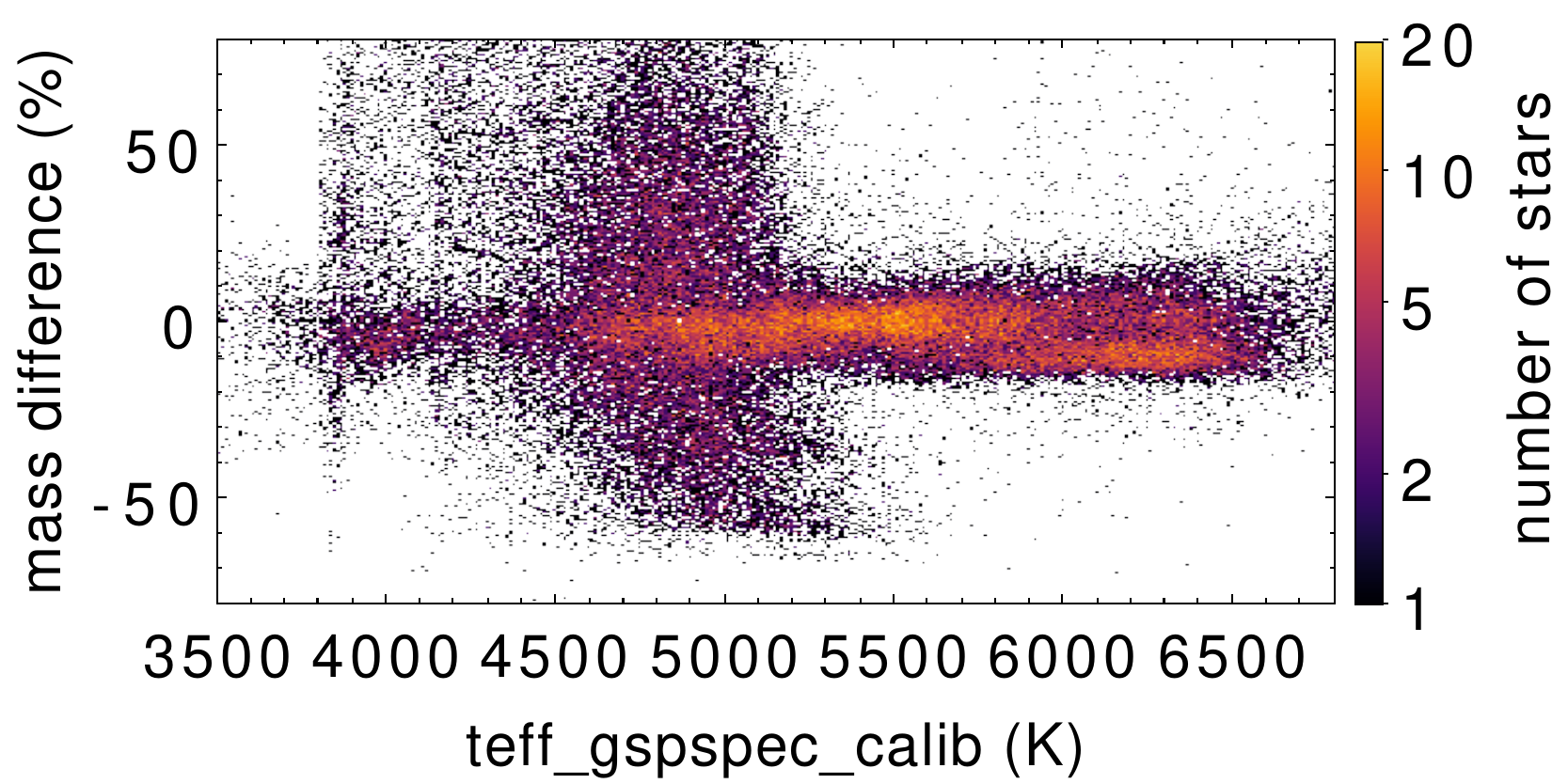}
    \caption{Relative difference in radius (\texttt{(radius\_gspphot - radius\_flame\_spec)$\times$100 / radius\_flame\_spec}, left) and in mass (\texttt{(mass\_gspphot - mass\_flame\_spec)$\times$100 / mass\_flame\_spec}, right) between \gspphot, and \flame based on \gspspec input, as a function of calibrated \teff\ from \gspspec, for 100\,000 stars randomly selected from the \gspspec MQ sample.}
    \label{f:phot_flamespec_mass_radius_mq}
\end{figure*}

Figure~\ref{f:phot_flamespec_mass_radius_mq} shows a similar comparison, but this time between \gspphot and \flame using input parameters from \gspspec, and against the calibrated \teff\ from \gspspec. This was obtained from the cross-match of the \apxp\ and \aprvs\ tables, restricted to 100\,000 stars randomly selected from the \gspspec MQ sample. The bulk of stars (80\%) have radii ranging from 0.9 to 20~\rsol\ and masses from 0.9 to 2~\msol. The agreement between the two methods is good for both parameters, although the scatter is larger (median absolute deviation of 5.7\% and 10.7\% for radii and masses, respectively) than in the previous comparison which involves more low-mass stars. For the radius, one can see two regimes which split around \linktoap{ap_rvs}{teff_gspspec_calib} = 5300~K. Although most of the cooler stars peak at zero, there is evidence of an additional linear trend of differences increasing from sligthly below zero for \teff\ = 4000~K to about 20\% for \teff\ = 5300~K. For hotter stars, the distribution is flat with an offset which suggests that \flame estimates smaller radii than \gspphot, by 3.8\% (median value), for those stars. For masses, the overall distribution is centred on 2\% (median value) along the \teff\ axis. A transition around \texttt{teff\_gspspec\_calib} = 5300~K is visible again, the cooler stars exhibiting a larger dispersion than the hotter stars. 

These comparisons of different values of radii and masses available in the \apxp\ and \aprvs\ tables show that they are in excellent agreement for main sequence stars, dominating the hotter part of the samples, and of lower precision for giant stars, dominating the cooler part of the samples. This is a common feature of Figs.~\ref{f:phot_flame_mass_radius} and \ref{f:phot_flamespec_mass_radius_mq} which probe different samples of stars.

More inter-comparisons of radius and mass estimates have been performed to evaluate their consistency and correlations with \logg\ and \mh\ \citep[see][]{LL:CS-023}. Luminosities and ages, also determined by both \gspphot and \flame, have also been assessed, as presented in the same document.

\subsection{Star Clusters}
\label{sec:xval_clusters}

In this cross-module validation effort we take advantage of the homogeneity of star clusters in terms of age and chemical abundances to validate stellar atmospheric parameters such as \logg, \teff, and \mh\ as derived by \gspphot and \gspspec, and stellar evolution parameters from \flame and \gspphot.
We selected a sample of star clusters from the \cite{cg2020} catalogue, and we refined the membership using \cite{2024A&A...686A..42H}. This resulted in about 230\,000 stars. On average we have $\sim$60 stars per cluster, but the member number varies significantly from 40 to more than 700. The majority of selected stars are on the main sequence, but evolved stars are also present, depending on the cluster age.
We approximated the stellar population of each cluster by an isochrone to obtain reference estimates for \logg, \teff, and age. Additionally, we assumed homogeneity throughout the colour-magnitude diagram for \mh. Concerning the extinction parameter \azero, regions where differential extinction is more likely to be present are avoided by excluding clusters younger than 0.1~Ga. We used the PARSEC isochrones \citep{chen14} associated with the clusters’ age, distance, extinction, and metallicity from our literature catalogue.

In the following, we summarize the statistical analysis of the accuracy of the relevant APs over the cluster members.
We compare the atmospheric and evolution APs from \gspphot, \gspspec, and \flame to the cluster isochrones.
Table~\ref{tab:cu8par_Clusters} presents the median and MAD of the residuals to the isochrones for \teff, \logg, \ag, \mass, and age \age\ derived by \gspphot, \gspspec, and \flame. We note that we compared \ag\ and \age\ with the literature values that are used as input for the determination of the residuals to the isochrones.

\begin{figure}
\centering
\includegraphics[width=1.0\linewidth]{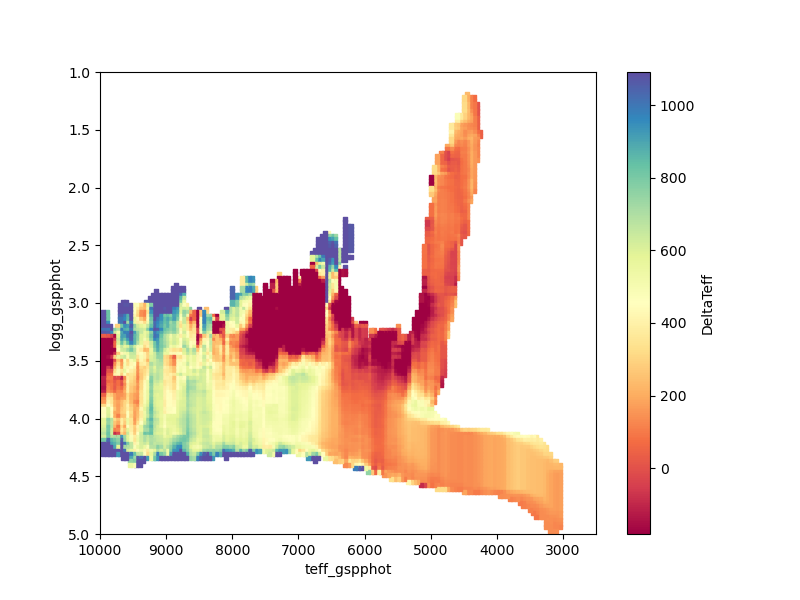}
\caption{Kiel diagram of the total sample of stars in clusters used for cross-module validation of stellar APs in Sect.~\ref{sec:xval_clusters}. Parameters from \gspphot in the \teff\ range of 2500 to 10000~K are shown (\teff\ in K on the horizontal axis, \logg\ in dex on the vertical axis). The colour scale indicates the \teff\ residual in K to the values derived from the corresponding cluster isochrones.}
\label{fig:GspphotClusters}
\end{figure}

\begin{figure}
\centering
\includegraphics[width=1.0\linewidth]{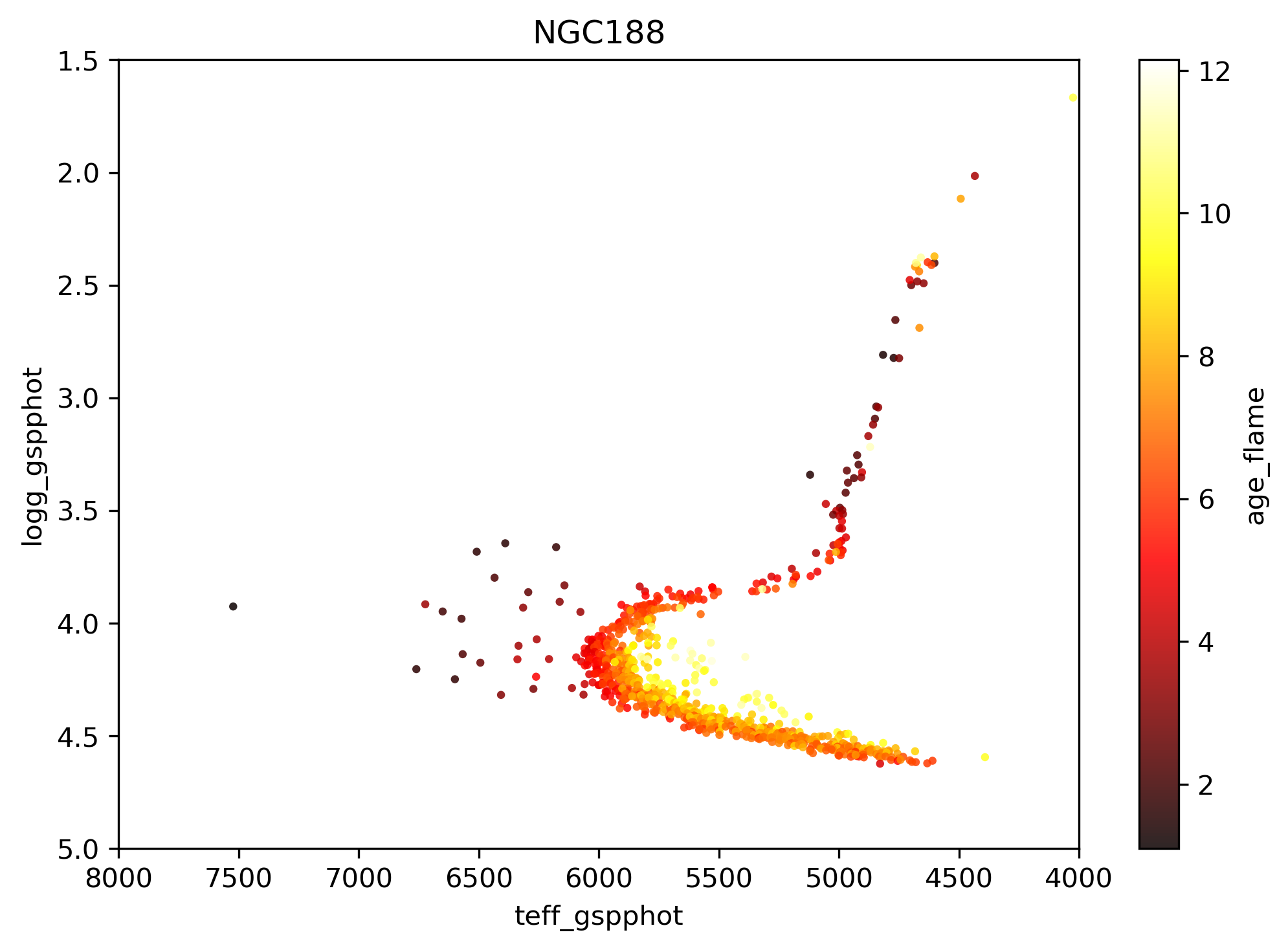}
\caption{Kiel diagram of the cluster NGC~188, using \teff\ in K on the horizontal axis and \logg\ in dex on the vertical axis, both from \gspphot. The colour scale indicates the age from \flame in Ga of the individual stars derived from \gspphot parameters.}
\label{fig:AgeFlameCluster}
\end{figure}

Overall, \gspphot \teff\ and \ag\ are in general agreement with expectations, albeit sometimes with large dispersion. In general, \gspphot overestimated \teff\, but underestimated it for giants and supergiants in the range 5000 to 8000~K (see Fig.~\ref{fig:GspphotClusters}). We find that the \gspphot \logg\ values have a good accuracy, although they are slightly underestimated for cool red giants.
\gspphot and \flame using \gspphot parameters as input provide consistent determinations of ages. Systematics are present depending on the stellar spectral type, as visible from Fig.~\ref{fig:AgeFlameCluster}. In the case of the cluster NGC~188, ages from \flame based on \gspphot parameters are younger for blue stragglers, and stars on the binary sequence are assigned older ages. However, the median value is 7.2~Ga (MAD = 0.8~Ga), in agreement with the age from the literature of 6.8~Ga \citep{cg2020}. Masses derived by \flame are in agreement with expectations (see Table~\ref{tab:cu8par_Clusters}).
Concerning \gspspec, \teff\ is underestimated for hot stars, and \logg\ is in general underestimated for giants, compared to the reference estimates from the cluster isochrones.

\begin{table}
    \caption{Residuals of atmospheric and evolution stellar parameters from Apsis modules to reference values derived from isochrones for sources in star clusters.}
    \label{tab:cu8par_Clusters}
    \begin{center}
        \begin{tabular}{ccccc}
            \hline
            Parameter   & Module   & Median$^{(1)}$     & MAD$^{(2)}$  & Units \\
            \hline\hline
            $\Delta$ \teff & \gspphot & 226    & 342  & K     \\
            $\Delta$ \teff & \gspspec &   6    & 160  & K     \\
            $\Delta$ \logg & \gspphot & $-$0.18  & 0.17 & dex   \\
            $\Delta$ \logg & \gspspec & $-$0.48  & 0.44 & dex   \\
            $\Delta$ \ag   & \gspphot &  0.31  & 0.22 & mag   \\
            $\Delta {\mass}$/\mass & \flame   & 0.01 & 0.11 &  \\
            $\Delta {\age}$/\age   & \flame   & 0.80  & 0.10 &  \\
            $\Delta {\age}$/\age   & \gspphot & 0.82& 0.15&  \\
            \hline
        \end{tabular}
    \end{center}
    \tablefoot{
    $^{(1)}$ median of the residuals;
    $^{(2)}$ mean absolute deviation (MAD) of the residuals
    }
\end{table}

\subsection{Hot Stars}
\label{sec:xval_hotstars}

\begin{figure}
    \centering
\includegraphics[width=1.0\linewidth]{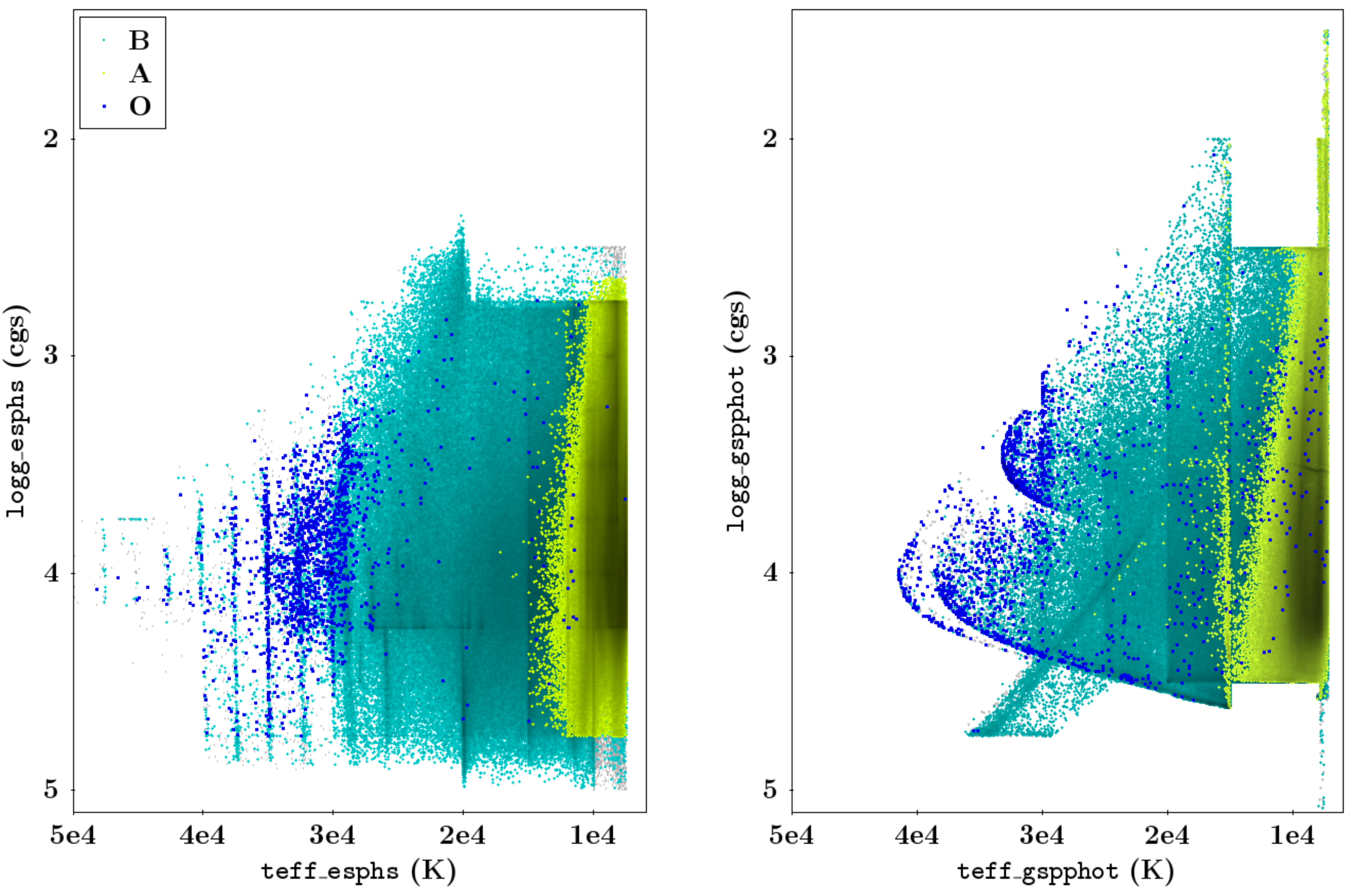}
\caption{Kiel diagrams of the hot stars cross-module validation sample.
    Left: \esphs parameters (\linktoap{ap_hot}{teff_esphs}, \linktoap{ap_hot}{logg_esphs});
    right: corresponding \gspphot parameters
    (\linktoap{ap_xp}{teff_gspphot}, \linktoap{ap_xp}{logg_gspphot}).
    A-type stars are shown in green, B-type stars in cyan, and O-type stars in blue.
    Both panels use the same quality selection (\linktoap{ap_hot}{flags_esphs} = 0 or 1). See discussion in
    Sect.~\ref{sec:xval_hotstars}.}
    \label{fig:kielplot}
\end{figure}

\begin{figure*}[t]
    \centering
\includegraphics[width=1.0\linewidth]{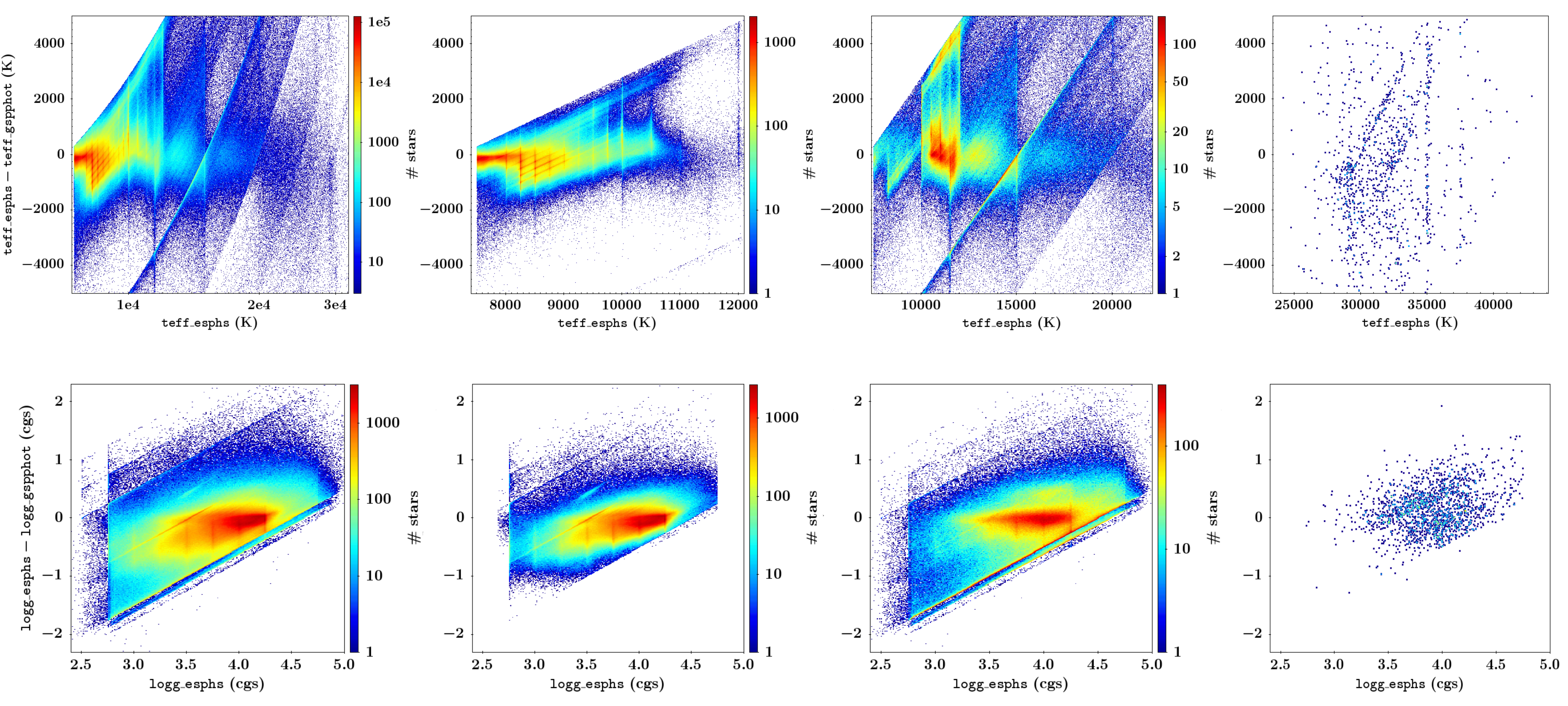}
\caption{Differences between \esphs and \gspphot APs for hot stars.
    Top row: $\Delta$\teff\ = \teff(\esphs) $-$ \teff(\gspphot);
    bottom row: $\Delta$\logg\ = \logg(\esphs) $-$ \logg(\gspphot).
    In each row, the left-hand panel displays the differences for the full OBA sample (O-, B-, and A-type stars combined). The middle and right-hand panels show the differences for the individual A-, B-, and O-star subsamples, respectively. The colour scale indicates the source density in logarithmic scale.
    See discussion in Sect.~\ref{sec:xval_hotstars}.}
    \label{fig:teffloggOBA}
\end{figure*}

\begin{figure}
    \centering
\includegraphics[width=1.0\linewidth]{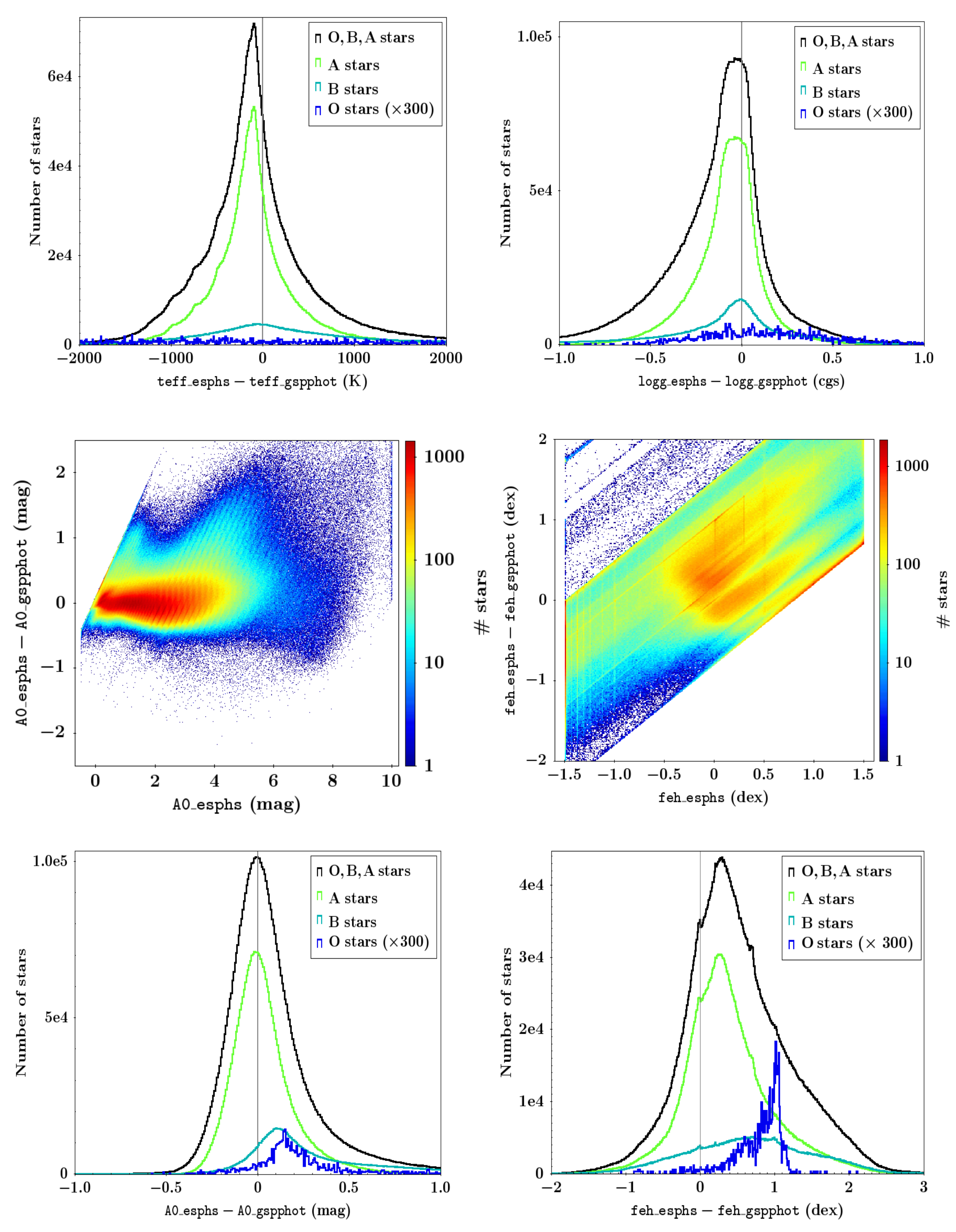}
    \caption{ Histograms and difference distributions of \teff, \logg, \azero, and \feh\ for the hot stars sample. The top row shows source-density histograms of the parameter differences: $\Delta$\teff\ (left-hand panel) and $\Delta$\logg\ (right-hand panel), with separate curves for OBA- (black), A- (green), B- (cyan), and O-type (blue) stars. The middle row displays the \azero\ difference distribution with \azero(\esphs) for the full OBA sample (left-hand panel), and the \feh\ difference distribution as a function of \feh(\esphs) for the same sample (right-hand panel). The bottom row shows the corresponding histograms of the \azero\ and \feh\ differences, also by spectral type.
    See discussion in Sect.~\ref{sec:xval_hotstars}.}
\label{fig:tefflogghisto}
\end{figure}

The \gdr{4} hot stars validation sample is constructed from the \gaia archive tables \aphot and \apxp, which contain the \esphs and \gspphot APs, respectively. The cross-match between these tables yields 8\,038\,721 A-type stars, 4\,598\,696 B-type stars, and 408\,282 O-type stars. A quality-restricted subset (\linktoap{ap_hot}{flags_esphs} = 0 or 1) of 4\,981\,478 A-stars, 1\,004\,500 B-stars, and 5434 O-stars is used for the hot star validation in Figs.~\ref{fig:kielplot}, \ref{fig:teffloggOBA}, and \ref{fig:tefflogghisto}. The sample is dominated by A-stars, with progressively smaller B- and O-star subsets, which must be kept in mind when interpreting the relative statistical weight of the different figure panels.

Figure~\ref{fig:kielplot} shows the Kiel diagrams for the \esphs sample and the corresponding \gspphot sample. The A-stars occupy the dense locus to the right, the B-stars extend to higher \teff\ and somewhat broader \logg\ ranges, and the O-stars are concentrated at the hottest end of the diagram with typically high gravities (3.5 $<$ \logg\ $<$ 4.5) compared to the bulk of the A- and B-star populations. The two modules probe slightly different \teff\, domains, with \esphs having a hard lower limit of 7500~K, and \gspphot extending somewhat lower (7200 K). Both pipelines place the large majority of hot stars in the same general region of the $(\teff, \logg)$-plane, but their detailed source-density patterns differ, with \esphs showing sharper library and processing boundaries, and \gspphot showing broader isochrone-fitting driven structures. For a more detailed discussion of these diagrams and the underlying sample selections, see Sect.~3.2 and Figs.~5 to 7 in \citet{LL:AJL-006}. 

The \teff\ comparison between \esphs and \gspphot is summarized in Fig.~\ref{fig:teffloggOBA} for the full OBA sample, and in the separate panels for A, B, and O-stars. The A-star residuals are nearly symmetric about zero and have a half-width at half maximum (HWHM) below about $\pm 500$~K, while the B-star residuals remain similarly centred, but with a somewhat broader internal scatter (see also below). For the O-star sample, the comparison is still broadly consistent but noisier, with residuals that can reach $\pm 2000$~K to $\pm 4000$~K, reflecting the much smaller O-star statistics and the greater intrinsic difficulty of modelling these hottest stars. The histograms in the top row of Fig.~\ref{fig:teffloggOBA} confirm that the A- and B-star distributions are well centred close to zero, with a small negative offset of less than about 100~K.

A notable feature in the \teff\ comparison is a small population of F- and A-type stars that enters the hot stars sample through the \esphs classification: $\sim$65\,000 sources, $\sim$1\% of the B-star sample, are actually variable F- and A-type stars with smaller \gspphot temperatures. \esphs overestimates their monochromatic extinction \azero, and therefore assigns them too high a \teff\, by $\sim$3000 to 5000~K. This contamination is visible as a secondary tail in the B-star residuals (top third panel in Fig.~\ref{fig:teffloggOBA}) and is discussed in further detail in Sect.~3.4.3 about the \teff--\azero\ relation and Fig.~16 of \citet{LL:AJL-006}. 

The Kiel-difference plots in \citet{LL:AJL-006} also show that the largest \teff\ discrepancies occur in a band of moderate gravity differences, roughly between \logg\ offsets of about $-1.5$ and $+1$~dex. In other words, the strongest \teff\ disagreements are not randomly distributed but are linked to systematic shifts in \logg\ estimates, especially for stars whose line profiles are difficult to constrain. The largest \teff\ differences for A-stars reach about $\pm 3$~kK, while for B-stars they can reach about $\pm 10$~kK in regions where the \logg\ comparison is also most disturbed. The surface gravity comparison itself is summarized in Fig.~\ref{fig:teffloggOBA} and the top-row histograms of Fig.~\ref{fig:tefflogghisto}. For A-stars the residuals are centred near zero with a small negative offset below 0.1~dex. For B-stars the distribution is nearly symmetric around zero with HWHM$\simeq$0.15~dex, while for O-stars the scatter is larger but still broadly centred. The slightly larger scatter at smaller \logg\ values is attributed to the weaker and narrower hydrogen line profiles, which are harder to fit robustly, whereas the best agreement is found at higher gravities where the line diagnostics are sharper. Overall, the \logg\ comparison passes validation at the level expected for publication in the \gaia archive, without strong global offset and only modest internal dispersion for the bulk of the sample; see also Sect.~3.3 and Figs.~9 and 10 in \citet{LL:AJL-006}. 

The monochromatic extinction \azero\ behaves similarly to \logg\ in that the bulk of these distributions are centred near zero, but there is slightly more structure at high extinction in Fig.~\ref{fig:tefflogghisto}. For A-stars the \azero\ residuals have a dispersion of about $\pm 0.12$~mag and remain well centred, whereas B-stars show a small positive offset of $\sim$0.1~mag toward larger \esphs \azero\ values above \azero\ $\gtrsim 2$~mag. O-stars show the same qualitative trend, with a slightly larger offset of $\sim$0.15~mag and a few individual outliers exceeding 2~mag; the corresponding histograms are shown in Fig.~\ref{fig:tefflogghisto}. The sharp difference distribution toward low \azero\ ($<$2~mag) is mainly due to the A-type stars, while the OB-stars cause the structure at larger \azero\ values. The extinction comparison is therefore generally good, but mild systematic shifts appear at the high-extinction end, especially for the hotter subsets. A consequence of the \azero\ behaviour is the weak contamination by variable F-type stars forming a tail in the \teff--\azero\ plane, with \esphs overestimating both \azero\ and \teff\ relative to \gspphot, in a way that depends on the extinction-curve parameter \rzero. More information about \azero\ in relation to \teff\ and \rzero\ can be found in Sect.~3.4 in \citet{LL:AJL-006}, with \teff--\azero\ plots in their Figs.~16 and 17. 

The metallicity comparison in the right-hand panels of Fig.~\ref{fig:tefflogghisto} is the least satisfactory of the four APs. The \feh\ residual histograms are shifted by about $+0.3$~dex for A stars, $+0.8$~dex for B stars, and $+1.1$~dex for O stars, together with significant asymmetries and spike-like structures. In the difference plot of Fig.~\ref{fig:tefflogghisto} (middle-right) and the histogram (bottom-right), the \gspphot metallicities are more jagged and more strongly displaced than the \esphs values, signalling that the two processing pipelines are not yet delivering mutually consistent \feh\ scales for hot stars. The problem persists even in a carefully selected astrometric wide-binary sample of A-stars, where a shift of $\sim$0.3~dex remains between the \esphs and \gspphot distribution maxima, so these \feh\ values should be used with considerable caution in chemical abundance studies of hot stars. Further discussion of the \feh\ histograms, the wide-binary test sample, and the role of priors and isochrones used for \gspphot can be found in Sect.~3.5 and Figs.~19 to 22 of \citet{LL:AJL-006}. 

\subsection{Cool Stars}
\label{sec:xval_coolstars}

\begin{figure*}
\centering
\includegraphics[width=0.8\textwidth]{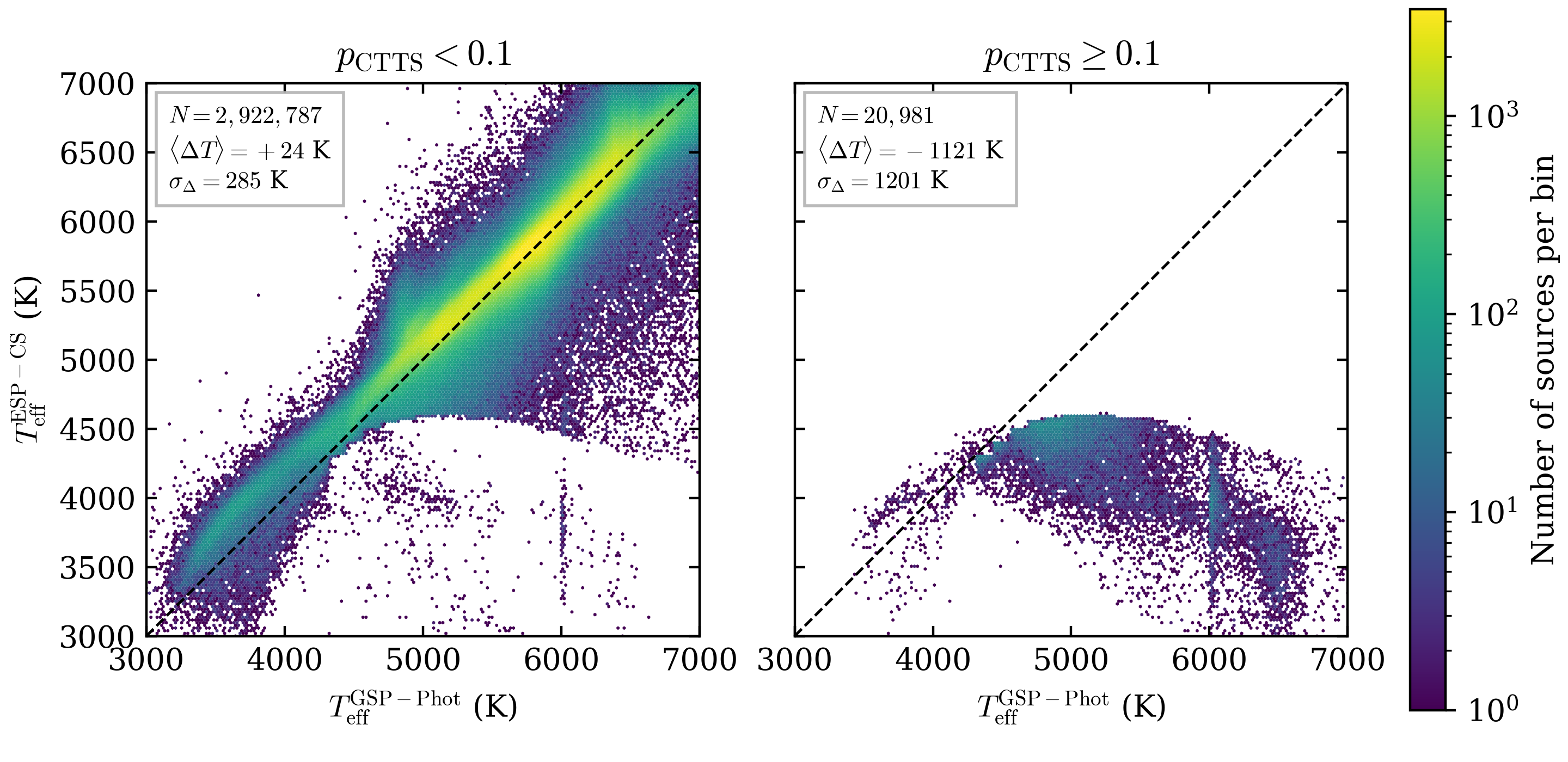}
    \caption{
    Cross-validation of the \espcs effective temperatures against \gspphot.
    \textit{Left:} Sources with $p_{\rm CTTS}<0.1$. \textit{Right:} Sources with $p_{\rm CTTS}\geq0.1$.
    The legend states the number of sources compared, the mean \teff\ difference and its standard deviation.
    The displayed temperature range is 3000 to 7000~K for both modules, while the statistical quantities are computed over the full range of the respective outputs.
    }
\label{fig:cu8par_qa_xval_coolstars_teff}
\end{figure*}

\begin{figure*}
\centering
\includegraphics[width=0.8\textwidth]{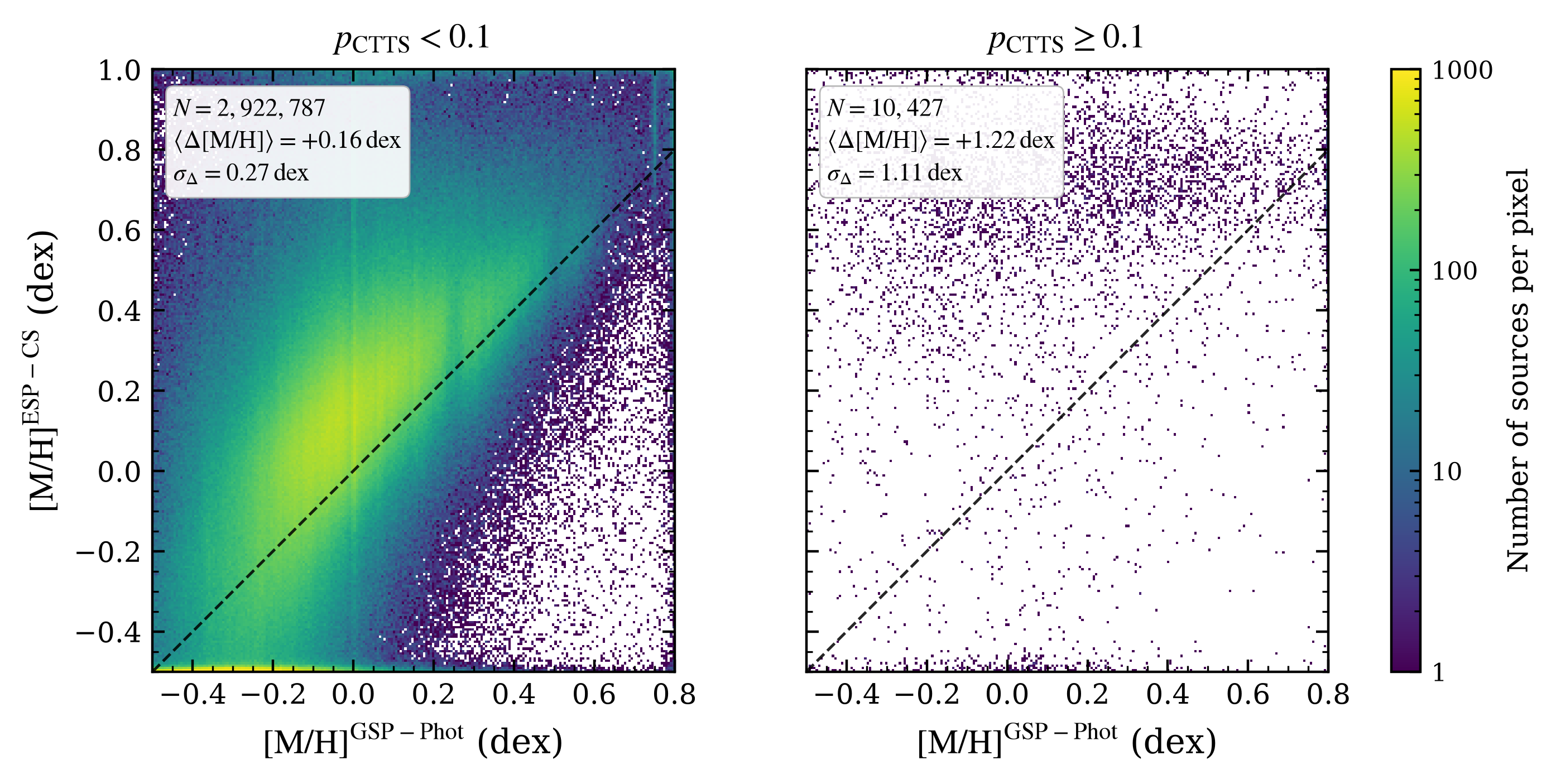}
    \caption{
    Cross-validation of \espcs metallicities, \mh, against \gspphot.
    \textit{Left:} Sources with $p_{\rm CTTS}<0.1$. \textit{Right:} Sources with $p_{\rm CTTS}\geq0.1$.
    The insets, $\langle \Delta \rangle$, indicate mean differences and standard deviations of the respective samples.
    The common logarithmic colour scale indicates the number of sources per (0.01$\times$0.01) dex$^2$ bin in both panels.
    }
\label{fig:cu8par_qa_xval_coolstars_mh}
\end{figure*}

An internal cross-validation was performed between the atmospheric parameters derived by \espcs and \gspphot from \gaia \bporrp spectrophotometry for cool stars. Although both modules analyse the same observations, they adopt different spectral models and inference methods. In particular, \espcs includes the continuum contribution from magnetospheric accretion, whereas \gspphot assumes a photospheric spectrum without an accretion component. The comparison therefore provides a useful consistency test for non-accreting stars and an assessment of the differences introduced by accretion-related emission.

As in the comparisons of the interstellar extinction parameter \azero\ (Sect.~\ref{sec:xval_ism}), the sources in common between \espcs and \gspphot are divided according to their estimated probability of being classical T~Tauri stars, using $p_{\rm CTTS}=0.1$ as a threshold for this validation exercise.

\paragraph{Effective temperature.}

Figure~\ref{fig:cu8par_qa_xval_coolstars_teff} compares the effective temperatures derived by \espcs and \gspphot. For sources with $p_{\rm CTTS}<0.1$, the two estimates closely follow the one-to-one relation, with a mean difference of approximately $+24$~K (\espcs minus \gspphot) and a standard deviation of 285~K. This agreement indicates that the two inference methods provide mutually consistent temperature estimates for sources without significant accretion signatures.

For sources with $p_{\rm CTTS}\geq0.1$, the agreement deteriorates substantially. The temperature differences exhibit a mean offset of approximately $-1121$~K and a standard deviation of 1201~K, with \espcs generally yielding lower temperatures than \gspphot. The distribution also departs markedly from the one-to-one relation, indicating that the discrepancies are not simply attributable to increased random uncertainties.

As in the case of the extinction parameter, this behaviour is consistent with the modified \bporrp spectral energy distribution by the additional continuum contribution accounted for in the \espcs treatment.
The comparison therefore demonstrates good internal consistency where the physical assumptions of the two modules are similar, while revealing substantial systematic differences for candidate accreting stars. These differences do not, by themselves, establish which temperature estimate is more accurate; independent measurements are required for that assessment.

\paragraph{Metallicity.}

The comparison of metallicity estimates is shown in Fig.~\ref{fig:cu8par_qa_xval_coolstars_mh}. For sources with $p_{\rm CTTS}<0.1$, the \espcs\ and \gspphot\ metallicities are correlated, with a mean difference of approximately $+0.16$~dex and a standard deviation of 0.27~dex. Although the distribution broadly follows the one-to-one relation, it exhibits considerable scatter and a systematic positive offset. This level of agreement is consistent with the limited metallicity sensitivity of the low-resolution \bporrp\ spectra and the different spectral models and inference methods adopted by the two modules.

For sources with $p_{\rm CTTS}\geq0.1$, the correlation becomes substantially weaker, with a mean difference of approximately $+1.22$~dex and a standard deviation of 1.11~dex. The distribution is highly dispersed and exhibits concentrations near the boundaries of the displayed metallicity range. Such structures may reflect limitations of the parameter inference, including boundary effects and degeneracies between metallicity and other model parameters. In addition, the continuum emission associated with accretion modifies the spectral energy distribution and can alter the apparent strengths of photospheric features, further complicating metallicity determination.

Unlike effective temperature, metallicity is only weakly constrained by \bporrp\ spectrophotometry, even for non-accreting stars. The agreement between \espcs\ and \gspphot\ should therefore be interpreted primarily as evidence of internal consistency rather than absolute accuracy. The substantially larger systematic offset and dispersion among candidate accretors indicate that their metallicity estimates are particularly sensitive to the assumptions adopted in the spectral models and should be treated with caution.

%

\section{Conclusions}
\label{sec:conclusions}

%
%

%
%
\gaia DR4 provides a rich data set of astrophysical parameters derived through the Apsis processing from the \gaia BP, RP, and RVS spectra, integrated photometry, and parallaxes, as detailed in \citet{DR4-DPACP-237}. 
The quality of all of the Apsis products has been assessed internally through numerous validation tests, as described in the \gdr{4} on-line documentation \citep{2026gdr4.reptE..16U} as well as in \citet{LL:RC-006} for quasars, 
in \citet{LL:CS-023} for stellar metallicity and evolution parameters, 
and in \citet{LL:AJL-006} for hot stars. 
The present article focuses on presenting highlights of the quality assessment for new and improved products from each of the Apsis modules and from cross-validation between modules.

%
%
As in \gdr{3}, the baseline approach is to use mean (time-averaged) data from \gaia only, and to flag and document any discrepancies of our results compared to external catalogues.
However, in \gdr{4} we made several exceptions to this baseline in order to improve the performance or accessibility of the APs and enable value-added science.
First, two of the Apsis modules analysed time series of epoch spectra for selected sets of sources -- \gspspec for Cepheids and RR~Lyrae stars, and \espucd for ultracool dwarfs.
Second, the \dsc module used external infrared data for improved classifications.
Third, the \gspspec module provides both raw and calibrated atmospheric parameters and abundances for increased consistency with selected data from the literature.
New Apsis products introduced in \gdr{4} include classifications using self-organised maps by the \uca module, spectroscopic interstellar extinction measurements by \dibspec, \tge maps at high spatial resolution, metallicities for hot stars, accretion measures for pre-main-sequence stars, and youth indicators for ultracool dwarfs. All of these show scientifically meaningful performance and provide valuable new diagnostic capabilities for Galactic and extragalactic studies.

%
%
More details on the inner workings and performances of Apsis modules in \gdr{4} can be found in 
\citet{DR4-DPACP-273} for \dsc, 
\citet{DR4-DPACP-265} for \gspspec, 
\citet{DR4-DPACP-238} for \flame, 
\citet{DR4-DPACP-239} for \espels, 
and \citet{DR4-DPACP-246,DR4-DPACP-278} for \espcs, 
and in the broader context of the \gaia DPAC in \citet{DR4-DPACP-215}. 
%
%
Furthermore, astrophysical parameters are used in several performance verification papers published with \gdr{4}.
%
%
\citet{DR4-DPACP-211} construct a catalogue of sources at the faint end of the main sequence and explore features and trends of their properties with \teff, and across the Kiel- and colour-magnitude diagrams, using \teff, \logg, and \alphafe\ from \espucd, \gspphot, and \gspspec, as well as the chromospheric activity index from \espcs.
%
%
\citet{DR4-DPACP-277} use APs from \gspphot and \flame to derive an empirical period-luminosity relation for $\delta$~Scuti stars.
%
%
\citet{DR4-DPACP-212} show that the Galactic radial metallicity gradient based on open clusters can be more tightly constrained using \mh\ from \gspspec than with data available in \gdr{3}.
%
%
In their study of the multiplicity of massive and intermediate-mass stars based on \gdr{4} astrometry, \citet{DR4-DPACP-280} use spectral types from \espels, \teff\ from \esphs, as well as \teff\ and \azero\ from \gspphot to characterize the distribution of their sample in the HR-diagram.
%
%
\citet{DR4-DPACP-248} explore the brown-dwarf desert between the giant-planet and stellar-companion populations based on astrometric solutions for multiple systems, where \gspspec metallicities for K-type stars are used to clearly identify and filter out equal-flux unresolved binaries.
%
%
\citet{DR4-DPACP-203} attempt to complement their dynamical investigation of the Magellanic Clouds and the Andromeda system with stellar metallicities and \alphafe\ determined from \bporrp spectra, but do not succeed, which demonstrates the limitations of chemodynamical studies with \gaia in the very faint regime.

%
%
Key results from the validation efforts done within the CU8-Apsis team can be summarized as follows.
%
%
Regarding extragalactic products, quasar and galaxy classifications from \dsc exhibit higher purity than in \gdr{3}, while redshift determinations from \qsoc and \ugc show substantially improved accuracy and extended coverage to fainter magnitudes and larger samples.
Validation tests using the DESI DR1 catalogue as an external reference show that the \qsoc redshifts are reliable and complete across a broad redshift range, in particular when filtering on \qsoc quality parameters in combination with \dsc quasar probabilities. The low catastrophic-outlier rate achieved even without filtering demonstrates that \gdr{4} provides reliable low-resolution spectroscopic redshifts for large quasar samples.
The outlier analysis by the \oa module identified tens of millions of sources with high chances of belonging to known astrophysical categories, while around ten million sources could not be associated with any known object type. The latter represent an example for \gaia's potential for identifying rare or previously unrecognised populations.

%
%
Extinction estimates from the \esphs and \espcs modules were compared with the general-purpose \gspphot module for several million sources corresponding to hot stars and to cool stars without evidence of accretion, respectively. They show excellent agreement, with mean differences of less than a tenth of a magnitude.
In contrast, candidate classical T~Tauri stars exhibit large systematic discrepancies between \espcs and \gspphot extinction estimates, which demonstrates the importance of specialised modelling for young stars, taking into account the accretion-related continuum emission.

%
%
In addition to the new products from stellar modules mentioned above, \gspphot yields notably improved metallicities relative to \gdr{3}, accurate surface gravities, and strong agreement with external spectroscopic and asteroseismic reference data.
\flame ages and masses are broadly consistent with expectations from wide binaries and external catalogues, supporting the applicability of \flame evolutionary parameters for large-scale stellar population studies.
Spectral types from \espels show good overall performance, reaching purities of about 90\% for white dwarfs and high completeness for UCDs, M~stars, and AGB stars.
Validation of the classifications of emission-line objects shows that the expected populations of hot main-sequence emission-line stars or young stellar objects are largely recovered.
Validation of the spectroscopic time series of UCDs by \espucd revealed a source with previously unknown extreme variability in H$\alpha$ emission.

%
%
Atmospheric parameters derived independently from XP and RVS spectra are globally consistent.
\teff\ values from \gspphot are on average about 100~K larger than those from \gspspec, and the mean difference for \logg\ is less than 0.1~dex. This holds for both the uncalibrated and the calibrated \gspspec values. However, the calibration improves the dispersion of the differences, in particular for \logg.
For metallicity an offset of about 0.1~dex towards larger values is found for \gspphot, for two test samples differing in size by two orders of magnitude.
The metallicities provided by both modules independently recover key signatures of Galactic formation history, including the ``Poor Old Heart'' of the Milky Way and the ``Three Phases'' evolutionary picture.
Cross-validation of radii and masses from different AP tables support the overall robustness of the evolutionary parameters from Apsis in \gdr{4}, in particular for main-sequence stars, while discrepancies are somewhat larger for evolved stars.
\gspphot and \gspspec parameters also reproduce expected stellar-population behaviour across a large sample of open clusters.
Stellar ages determined by \gspphot and \flame are largely consistent with each other and with cluster ages, although systematics depending on the stellar spectral type were found for individual clusters.

%
%
For the cross-validation of \esphs and \gspphot for O, B, and A-type stars the overall conclusion is that the \gdr{4} APs are reliable for \teff\ and \logg.
In general, a larger scatter in the AP differences is found for O~stars, reflecting their smaller sample sizes and greater modelling challenges.
Metallicities for hot stars remain problematic, with systematic offsets of \esphs compared to \gspphot increasing from roughly +0.3~dex for A~stars to +1~dex for O~stars, indicating that the \feh\ values are not yet on a comparably robust footing as other APs.
Similar cross-validation tests between \espcs and \gspphot for cool stars find highly consistent \teff\ values for non-accreting stars, while metallicities for the same sample show a systematic offset of \espcs compared to \gspphot of roughly +0.2~dex with a considerable dispersion. This is consistent with the limited metallicity sensitivity of \bporrp spectra.
As in the case of the extinction parameter, for candidate accreting stars, both \teff\ and metallicity comparisons reveal large systematic differences, reflecting the impact of the differing physical assumptions adopted by the two modules.

%
%
In general, the internal and external comparisons outlined in this article indicate that the consistency of APs determined across Apsis modules is very high.
Nevertheless, several systematic effects remain and should be considered by users. These include extinction-related biases, reduced reliability in specific regions of parameter space (e.g. very hot stars, highly extincted sources, crowded fields, or certain cool-star regimes), and differences that arise from distinct modelling assumptions adopted by different modules.
The validation effort also highlights the importance of using module-specific quality indicators, flags, recommended parameter selections, and calibrated products when constructing scientific samples from \gdr{4} AP tables.

%
%
In conclusion, the scientific validation of \gdr{4} APs shows that the Apsis system delivers significantly improved classifications, extragalactic products, extinction estimates, and stellar atmospheric and evolutionary parameters.
Comparisons with benchmark data and external surveys demonstrate good accuracy and precision across a broad parameter space, while identifying well-defined limitations and quality regimes.
Cross-validation reveals a high degree of consistency among independent Apsis modules, with stellar parameters agreeing at the level expected from their underlying data and methodologies.
Specialised modules such as ESP-CS offer clear benefits in certain cases where general-purpose stellar models are inadequate.
Through its expanded source coverage, new astrophysical products, and extensive validation the \gdr{4} AP catalogue constitutes a valuable resource for stellar, Galactic, and extragalactic studies when recommended quality filters and usage guidelines are applied.

\begin{acknowledgements}
This work presents results from the European Space Agency (ESA) space mission {\it Gaia}. {\it Gaia} data are being processed by the {\it Gaia} Data Processing and Analysis Consortium (DPAC). Funding for the DPAC is provided by national institutions, in particular the institutions participating in the {\it Gaia} Multilateral Agreement (MLA). The {\it Gaia} mission website is \url{https://www.cosmos.esa.int/gaia}. The {\it Gaia} archive website is \url{https://archives.esac.esa.int/gaia}. The detailed list of acknowledgements for the {\it Gaia} mission and data processing can be found in \citet{DR4-DPACP-297} and at \url{https://gea.esac.esa.int/archive/documentation/GDR4/Miscellaneous/sec_acknowl}. Instructions for how to acknowledge the use of {\it Gaia} data are given at \url{https://www.cosmos.esa.int/web/gaia-users/credits}.\\
This research has used NASA's Astrophysics Data System, and the VizieR catalogue access tool (CDS, Strasbourg, France).
The data processing and analysis made use of
    matplotlib \citep{Hunter:2007},
    NumPy \citep{harris2020array},
    the IPython package \citep{PER-GRA:2007},
    Vaex \citep{Breddels2018},
    TOPCAT \citep{Taylor2005},
    pyphot (\url{http://github.com/mfouesneau/pyphot}),
    R \citep{RManual},
    Astropy \citep{astropy:2013,astropy:2018},
    CmdStanPy (\url{https://github.com/stan-dev/cmdstanpy}),
    and ArviZ \citep{arviz_2019}.\\
R.A.\ thanks the German Space Agency DLR for support (grants 50QG1403, 50QG2102, and 50QG2605) and gratefully acknowledges the financial support provided by the German Federal Ministry of Research, Technology and Space (BMFTR) in the framework of the Knowledge creates perspectives for the region!, for the project StStG – DZA – Aufbauphase: Deutsches Zentrum f\"ur Astrophysik, Gro\ss{}forschungszentrum in der s\"achsischen Lausitz: Aufbauphase 2026, grant number 03WSP1746.
AJL acknowledges in part funding by BELSPO - Policy for Science Program Contract No. P4S/251/Gaia-BRASS.
AJL, LD and YF acknowledge the BELgian Federal Science Policy Office (BELSPO) for the provision of financial support in the framework of the PRODEX Programme of the European Space Agency (ESA) under contract numbers 4000150963, 4000150965, 4000150989, 4000151081. 
AJK and UH acknowledge support by the Swedish National Space Agency (SNSA).
PAP acknowledges financial support from the Agencia Estatal de Investigación (AEI) through the Severo Ochoa Centre of Excellence accreditation awarded to the Instituto de Astrofísica de Canarias, grant CEX2025-001609-S, funded by MICIU/AEI/10.13039/501100011033. Part of this work is supported by the ERC Grant (ERC Advanced Grant ChronoGal, GA 101201412). Funded by the European Union. Views and opinions expressed are however those of the author(s) only and do not necessarily reflect those of the European Union or the European Research Council Executive Agency (ERCEA). Neither the European Union nor the granting authority can be held responsible for them.
MMO, CDV, DGM, MAG, AUM, RC, AG, LPQ, XPC acknowledge support by MCIN/AEI/10.13039/501100011033 and the European Union FEDER under coordinated grant PID2024-157964OB-C22 and PRE2022-104959 fellowship, and by the Xunta de Galicia and the EU (FEDER Galicia 2021-2027) under grants ED431B 2024/21, ED431B 2026/45 (CIM), and ED431G 2023/01 (CITIC).
TTG and JBH acknowledge support from the Australian Research Council (ARC) through grant "Galactic seismology: a new window on Milky Way's evolution” (ID: DP220103384; CI: Bland-Hawthorn)
CBJ, SJ, and RA acknowledge support from the DLR (German space agency) via grant 50 QG 2102.
LSB acknowledges support from the Ministerio de Ciencia, Innovación y Universidades (MCIN/AEI/10.13039/501100011033) through grant PID2023-146210NB-I00.\\
\emph{Author contributions}: 
All authors of this paper are or have been an active member of the \gaia\ DPAC/CU8 since September 2022 and have thus contributed to the production and validation of the AP tables in \gdr{4}.
The following authors provide validated software code or data models within the \apsis\ framework: OLC, LD, SJ, LS, LC, RA, IBV, RD, MF, YF, DG, DH, ACL, EL, CO, IOS, CPM, YL. \\
The following authors contribute to the scientific validation and cross-checking of results from \apsis:
OLC, UH, LD, ALo, AJK, RC, NBr, CS, HZ, UH, GK, SzM, CBJ, SJ, LS, LC, MM, CDV, DGM, MAG, AUM, RC, AG, LPQ, XPC, NCC. \\
The following authors provide models, simulations, training data, outreach material: LD, RS, AL, AJK, JBH, TTG, SJ, LS, MM, CD, DM, MAG, AUM, RC, AG, LPQ, XPC, GC, YL. \\
The following authors are part of the data processing center: AB, FP, NB, CR. \\
The following authors are part of the management team: OLC, RS, UH, RA, FP, YF, MF.
\end{acknowledgements}
\bibliographystyle{aa}
\bibliography{apsis_two_dr4,dpac,dr4-papers,dr4_ref_complete_link}

\begin{appendix}

\section{Acronyms}
\label{sec:acronyms}

Table~\ref{tab:acronyms} contains a list of acronyms used in this article.

\begin{table}[h]
    \caption{List of acronyms.}
    \label{tab:acronyms}
    {\centering
    \begin{tabular}{ll}
    \hline\hline
    Acronym & Description \\
    \hline
    AGB&Asymptotic Giant Branch (star) \\
AP&Astrophysical Parameter \\
BD&Brown Dwarf (star) \\
BMU&Best-Matching Unit \\
BP&Blue Photometer \\
CTTS&Classical T Tauri Star \\
DIB&Diffuse Interstellar Band \\
DPAC&Data Processing and Analysis Consortium \\
DSC&Discrete Source Classifier \\
FLAME&Final Luminosity, Age, and Mass Estimator \\
FPR&Focused Product Release \\
GBS&\gaia FGK Benchmark Stars \\
GS&General Sample (catalogue of GSP-Spec parameters) \\
GSP&General Stellar Parametrizer \\
GSPPhot&Generalised Stellar Parametrizer PHOTometry \\
GSPSpec&Generalised Stellar Parametrizer SPECtroscopy \\
HEALPix&Hierarchical Equal-Area iso-Latitude Pixelisation \\
HQ&High-Quality sample (of GSP-Spec parameters) \\
HWHM&Half-Width at Half Maximum \\
IR&InfraRed \\
IRT&InfraRed Triplet \\
ISM&InterStellar Medium \\
LMC&Large Magellanic Cloud (special, high-density area on the sky) \\
MAD&Median Absolute Deviation \\
MQ&Medium-Quality sample (of GSP-Spec parameters) \\
MWM&Milky Way Mapper (an SDSS survey) \\
NMAD&Normalized Median Absolute Deviation \\
PARSEC&PAdova and TRieste Stellar Evolution Code \\
QSO&Quasi-Stellar Object \\
QSOC&QSO Classifier \\
RC&Red Clump \\
RP&Red Photometer \\
RUWE&Re-normalised UWE \\
RVS&Radial Velocity Spectrometer \\
SDSS&Sloan Digital Sky Survey \\
SED&Spectral Energy Distribution \\
SMC&Small Magellanic Cloud (special, high-density area on the sky) \\
SOM&Self-Organising Map \\
SVM&Support Vector Machine \\
TGE&Total Galactic Extinction \\
UCA&Unsupervised Classification Analysis \\
UCD&UltraCool Dwarf \\
UGC&Unresolved-Galaxy Classifier \\
WD&White Dwarf (star) \\
XP&Shortcut for BP and/or RP (generic name for Blue or Red Photometer) \\
\hline
    \end{tabular}}
\end{table} 

\end{appendix}

\end{document}